\documentclass[11pt,superscriptaddress]{article}
\usepackage{tikz}
\usetikzlibrary{arrows.meta}

\definecolor{qpblue}{HTML}{2B3A67}
\definecolor{qpred}{HTML}{C44E52}
\definecolor{axisgray}{HTML}{444444}
\definecolor{regionA}{HTML}{E9C46A}

\usepackage[a4paper, total={5.8in, 9in}]{geometry}
\usepackage[indent,skip=4pt]{parskip}
\usepackage{amsmath,amssymb,amsfonts,amsthm,mathrsfs,mathtools,cases}
\usepackage{dsfont}
\usepackage{authblk}
\usepackage[colorlinks=true,linkcolor=blue, citecolor=blue, bookmarks]{hyperref}
\usepackage{cleveref}
\usepackage{microtype}
\usepackage{comment}
\usepackage{graphicx,adjustbox} 
\usepackage{subfig}
\usepackage{wrapfig}
\usepackage[font=small,labelfont=bf]{caption}
\usepackage[usenames,dvipsnames]{xcolor}  
\usepackage{booktabs}
\usepackage{braket}
\usepackage[table, svgnames, dvipsnames]{xcolor}
\usepackage[nottoc]{tocbibind}
\usepackage{nicematrix}
\usepackage{tikz}
\usepackage{pgfplots}
\usepackage{cite}
\pgfplotsset{compat=1.18}
\usepackage{enumitem}

\usetikzlibrary{matrix}
\usetikzlibrary{decorations.markings}
\usetikzlibrary{patterns}
\usetikzlibrary{arrows.meta}
\usepackage{color,ifthen,amsthm,amsmath,amsxtra,amsfonts,dsfont,graphicx,bm,tikz,scalerel,wasysym,bbm,graphicx,amsthm,braket,physics,empheq,CircuitTikz,float}

\numberwithin{equation}{section}

\crefname{figure}{Fig.}{Figs.}
\crefname{equation}{Eq.}{Eqs.}
\crefname{section}{Sec.}{Secs.}
\crefname{appendix}{Appendix}{Appendices}
  
\colorlet{darkerblue}{blue!80!black}
\colorlet{lightblue}{blue!70!white}
\usepackage{braket}
\hypersetup{
    colorlinks,
    linkcolor={darkerblue},
    citecolor={darkerblue},
    urlcolor={darkerblue},
    backref=true
    }

\newcommand{\R}{{\mathbb{R}}}

\usepackage{CircuitTikz,braket}
\newcommand{\be}{\begin{equation}}
\newcommand{\ee}{\end{equation}}
\newcommand{\bea}{\begin{eqnarray}}
\newcommand{\eea}{\end{eqnarray}}
\newcommand{\bse}{\begin{subequations}}
\newcommand{\ese}{\end{subequations}}

\usepackage{amsmath}
\newcommand{\sign}{\text{sign}}

\title{\bf Entanglement evolution from bosonic crosscap states }
\author{Konstantinos Chalas$^{1,2}$, Pasquale Calabrese$^{1}$ and  Spyros Sotiriadis$^3$}

\date{}

\begin{document}
\maketitle
{\small
\vspace{-5mm}  \ \\
{$^{1}$}  SISSA and INFN, via Bonomea 265, 34136 Trieste, Italy\\[0.1cm]
\medskip
{$^{2}$} Dipartimento di Fisica e Astronomia, Università di Bologna and INFN, Bologna, Italy\\ 
{$^{3}$} University of Crete, Department of Physics, 71003 Heraklion, Greece
}

\maketitle

\begin{abstract}

The non-equilibrium dynamics of isolated quantum many-body systems can be characterized through the spreading of entanglement and correlations. For quenches from weakly entangled states in integrable systems, entanglement growth is successfully described by the quasiparticle picture, whereas much less is known about highly entangled initial states. Here we investigate quenches from bosonic crosscap states in the strongly massive harmonic chain. We construct these states as Gaussian squeezed states with long-range antipodal correlations, accounting for the generally nonlocal relation between bosonic ladder operators and the physical canonical variables. They provide a bosonic counterpart of fermionic crosscap states, but their entanglement content, controlled by the squeezing parameter, can become arbitrarily large. We develop an antipodal quasiparticle picture for the dynamics of entanglement entropy, mutual information, and logarithmic negativity, finding excellent agreement with exact covariance-matrix calculations. The evolution depends sensitively on subsystem geometry: correlations between antipodal intervals initially decrease, whereas those between nearby intervals may develop only after a finite delay. At later times, all three measures exhibit oscillations around time-averaged values, for which we derive analytical quasiparticle predictions. These results extend the quasiparticle picture of entanglement entropy dynamics to highly entangled bosonic initial states.

\end{abstract}

\newpage 

\tableofcontents

\section{Introduction}
\label{sec:crossbos:intro}

Understanding the spreading of quantum correlations in isolated many-body systems is a central problem in non-equilibrium quantum physics
\cite{polkovnikov2011nonequilibirum,ge-16,cem-16,calabrese2020entanglement,bastianello_bertini_doyon_vasseur_2022}.
A paradigmatic framework for investigating these dynamics is provided by quantum quenches \cite{calabrese2005evolution}, in which a system initially prepared in a pure state $\ket{\Psi_0}$ evolves under a Hamiltonian $H$ for which it is not an eigenstate,
\begin{equation}
    \label{eq:intro:quench}
    \ket{\Psi(t)}=e^{-itH}\ket{\Psi_0};\qquad[\ket{\Psi_0}\bra{\Psi_0},H]\neq0.
\end{equation}
Although the global state remains pure under unitary evolution, local observables can relax to stationary values described by statistical ensembles \cite{ef-16}.
Entanglement measures \cite{amico2008entanglement,arealaws,Calabrese_2009_1,Laflorencie_2016} provide a natural framework for characterizing the resulting redistribution of quantum correlations.
For a bipartition of the system into a subsystem $A$ and its complement $\bar A$, with $\mathcal{H}=\mathcal{H}_A\otimes\mathcal{H}_{\bar A}$, the local state is described by the reduced density matrix
\begin{equation}
    \label{eq:crossbos:intro:RDM}
    \rho_{A}(t)=\operatorname{Tr}_{\bar{A}}\rho(t),\qquad\rho(t)=\ket{\Psi(t)}\bra{\Psi(t)},
\end{equation}
which determines all expectation values of observables supported in $A$.
The entanglement between $A$ and $\bar A$ is quantified by the von Neumann entropy
\begin{equation}
    \label{eq:crossbos:intro:vNEE}
    S_A(t)=-\operatorname{Tr}\left[\rho_A(t)\log{\rho_A(t)}\right].
\end{equation}
For quenches from weakly entangled initial states under local Hamiltonians, the entanglement entropy typically grows linearly in time before saturating to a volume-law value.
In the long-time limit, its extensive contribution is determined by the thermodynamic entropy of the ensemble describing local relaxation
\cite{kaufman_therm_2016,alba2017entanglement}.
In free and interacting integrable systems, this behavior is successfully explained by the quasiparticle picture, in which entangled quasiparticle pairs originating from the initial state propagate ballistically and spread entanglement throughout the system
\cite{calabrese2005evolution,fagotti2008evolution,alba2017entanglement,alba2018entanglement,rottoli2024entanglement}.
In chaotic systems, entanglement entropy also typically exhibits linear growth followed by saturation, although the underlying physical mechanism differs from that in integrable systems (see, e.g., Refs.~\cite{Kim_2013,Mezei_2017,nahum_2017,Piroli_2020,zhou_2020,bertini2022growth,senese2026}).
This universal behavior has also been observed experimentally in recent quantum simulator platforms \cite{kaufman_therm_2016,Brydges_renyi_entropy_randomized_meas_science_2019,rath2023entnaglement}.

To characterize correlations between spatially separated regions, one must go beyond the entanglement entropy of a single interval.
We therefore consider two disjoint subsystems $A_1$ and $A_2$, with $A=A_1\cup A_2$, whose reduced density matrix $\rho_{A_1\cup A_2}(t)$ is generally mixed even when the global state is pure.
Two complementary probes of their correlations are the mutual information, which measures both classical and quantum correlations,
\begin{equation}
    \label{eq:crossbos:intro:mutinfo_def}
    I_{A_1:A_2}(t)=S_{A_1}(t)+S_{A_2}(t)-S_{A_1\bigcup A_2}(t),
\end{equation}
and the logarithmic negativity, which quantifies quantum entanglement in mixed states~\cite{vidal_werner_2002},
\begin{equation}
    \label{eq:crossbos:intro:logneg_def}
    \mathcal{E}_{A_1:A_2}(t)=\log\left\|\rho_A^{T_2}(t)\right\|_1,
\end{equation}
where $T_2$ denotes the partial transpose with respect to $A_2$ and $\|\cdot\|_1$ is the trace norm.

Both quantities have been extensively employed to investigate quantum correlations in many-body systems, in and out of equilibrium.
In particular, they have proved useful in a broad range of non-equilibrium settings~\cite{neg_harm_ch_eisler_zimboras_2014,neg_ft_ryu_2015,HOOGEVEEN201578,elben2020,neg_chains_ruggiero_2022,Bertini_2022,Caceffo_2023,Murciano_2023,Alba_2023,Parez_2022,SREE17_vitale_sree_det,neg_ff_eisler_2023,Joshi2026,Caceffo_2026} and their quench dynamics in free fermionic and bosonic systems can be understood within extensions of the quasiparticle picture \cite{coser2014entanglement,alba2019quantum,alba2019scrambling,neg_qpp_murciano_2022,neg_hamilt_travaglino_2025}.
In this framework, correlations between $A_1$ and $A_2$ are determined by entangled quasiparticle pairs shared between the two regions, with each pair contributing a weight that depends on the correlation measure considered
\cite{alba2019quantum,alba2019scrambling}.

A much less explored direction concerns quantum quenches from highly entangled initial states, which can exhibit correlation dynamics qualitatively different from those arising from weakly entangled states. Several works have investigated quenches from states with nontrivial initial entanglement structures \cite{bucciantini2014quantum,kormos2014stationary,Chapman_2019,Lagnese_2022,santalla2023entanglement,sierra_exotic_correlation_spread_2022,sierra2018_book_breakingarealawrainbow,sabadini2026}. 
A particularly interesting challenge is to understand whether the resulting dynamics can still be captured by effective descriptions, such as the quasiparticle picture, and how the initial entanglement structure influences the subsequent spreading of correlations. 
In this context, fermionic crosscap states and their generalizations to entangled multipodal states have recently attracted attention~\cite{chalas2024quenchdynamicsentanglementcrosscap,chalas2025entanglementevolutionentangledmultipodal}. These states are characterized by highly structured, long-range entanglement between spatially separated regions, which leads to unconventional correlation dynamics that can nevertheless be understood within a suitably generalized quasiparticle picture.
Crosscap states were originally introduced in the context of conformal field theory  \cite{ishibashi1988crosscap,fioravanti199sewing} and have been extensively employed to investigate partition functions on non-orientable manifolds, such as the Klein bottle \cite{zhang2024crosscap,tan2024extracting,tang2018klein,tang2017universal,zhang2022universal}. More recently, lattice realizations of crosscap states have been introduced in quantum spin chains \cite{caetano2022crosscap}, where several of them have been shown to be integrable, with overlaps with Bethe eigenstates that can be computed analytically \cite{caetano2022crosscap,he2023integrable,ekman2022crosscap,gombor2021exact,gombor2022integrable1,gombor2022integrables2}.
Their integrability, in the sense of Ref.~\cite{piroli2017integrable}, is associated with a characteristic pair structure that makes them amenable to analytical approaches to non-equilibrium dynamics \cite{ce-13,Caux_quench_action_2016}.
Moreover, the crosscap states have also been identified as mid-spectrum eigenstates of local Hamiltonians and also used in the context of pure thermal states~\cite{yoneta_eap_PhysRevLett.133.170404,yoneta_eap_PhysRevResearch.6.L042062,mestyan2025crosscapstatestunableentanglement,hokkyo2026exactthermalstabilizereigenstates}, while crosscap-like volume-law scar states have been studied as well~\cite{ivanov_2025_scar_PRL,mougdalya_volume_law_2025}.
The entanglement dynamics following quenches from crosscap states has subsequently been investigated in free fermionic systems, interacting integrable models, and quantum circuits \cite{chalas2024quenchdynamicsentanglementcrosscap,chen2027}, as well as in field-theoretical settings \cite{wei2025crosscapquenchesentanglementevolution,chen2025exact,bai2025spatially}. In particular, for free fermionic systems, the unconventional spreading of entanglement and correlations can be understood through a generalized quasiparticle picture that accounts for the antipodal structure of the initial entanglement. The same correlation structure was recently used to investigate the dynamics of local symmetry breaking following quenches from charge-deformed fermionic crosscap states~\cite{chalas2026nonlocalcorrelationslocalsymmetry}. Related investigations have also extended this approach to more general entangled multipodal states \cite{chalas2025entanglementevolutionentangledmultipodal}, demonstrating how the spatial organization of initial correlations can profoundly influence their subsequent dynamics.

In this work, we extend the investigation of crosscap quenches to bosonic systems, whose infinite-dimensional local Hilbert spaces allow for arbitrarily large entanglement entropy. 
Unlike in fermionic systems, this implies that no normalizable maximally entangled crosscap state exists on the bosonic lattice. 
Instead, we introduce a family of squeezed bosonic crosscap states characterized by antipodal correlations, whose excitation content differs substantially from that of their fermionic counterparts due to the distinct algebraic properties of bosonic degrees of freedom. 
An important difference from the fermionic case is that bosonic crosscap states are not universal, as their construction depends on the specific Hamiltonian under consideration. Indeed, the real-space bosonic creation and annihilation operators are generally nonlocal combinations of the canonical lattice variables, with coefficients determined by the Hamiltonian.
Bosonic systems also provide a particularly suitable setting for investigating the dynamics of correlations between disjoint regions, since quantities such as the mutual information and logarithmic negativity are well defined and can be efficiently computed within the Gaussian formalism, both on the lattice and in the continuum \cite{coser2014entanglement,alba2019quantum,alba2019scrambling}.
In particular, the Gaussian structure allows for efficient numerical calculations while also providing access to analytical treatments. We exploit these features to investigate the entanglement and correlation dynamics of squeezed bosonic crosscap states for both single and disjoint intervals, developing a generalized quasiparticle picture that accurately reproduces the exact numerical results.

The manuscript is structured as follows: In Section \ref{sec2:crossbos:boson_crosscap_eq} we define the bosonic crosscap state and discuss its correlations as an initial state viewed from bipartite entanglement and correlation measures.
In Section \ref{sec3:crossbos:boson_crosscap_noneq} we study the strongly massive harmonic chain quench of the bosonic crosscap state.
We use the bipartite measures of entanglement entropy, mutual information and logarithmic negativity and find the appropriate quasiparticle picture for them.
In Section \ref{sec:TA} we derive and discuss time-averaged entanglement measures.
In Section \ref{sec4:crossbos:conclusions} we summarize and conclude, giving some outlook on further interesting directions.

\begin{figure}[t]
\centering

\definecolor{suborange}{HTML}{F57C00}
\definecolor{guidegray}{HTML}{777777}
\definecolor{ringblack}{HTML}{252525}

\begin{tikzpicture}[
    line cap=round,
    line join=round,
    scale=1.0,
    guide/.style={guidegray, line width=0.8pt,
                  dash pattern=on 3pt off 2.5pt},
    site/.style={fill=ringblack, draw=white, line width=0.6pt},
    endpoint/.style={fill=suborange, draw=white, line width=0.7pt}
]

\def\R{2.40}
\def\Astart{35}
\def\Aend{145}
\pgfmathsetmacro{\Bstart}{\Astart+180}
\pgfmathsetmacro{\Bend}{\Aend+180}

\fill[suborange!12]
    (0,0) -- (\Astart:\R) arc (\Astart:\Aend:\R) -- cycle;
\fill[suborange!5]
    (0,0) -- (\Bstart:\R) arc (\Bstart:\Bend:\R) -- cycle;

\foreach \ang in {\Astart,90,\Aend}{
    \draw[guide] (\ang:\R) -- ({\ang+180}:\R);
}

\draw[ringblack,line width=1.15pt] (0,0) circle (\R);
\foreach \ang in {0,15,...,345}{
    \fill[ringblack] (\ang:\R) circle (0.95pt);
}

\draw[suborange!23,line width=8pt]
    (\Astart:\R) arc (\Astart:\Aend:\R);
\draw[suborange,line width=4.5pt]
    (\Astart:\R) arc (\Astart:\Aend:\R);

\draw[white,line width=3.5pt]
    (\Bstart:\R) arc (\Bstart:\Bend:\R);
\draw[suborange!85!black,line width=2.0pt,
      dash pattern=on 5pt off 3pt]
    (\Bstart:\R) arc (\Bstart:\Bend:\R);

\foreach \ang in {45,60,75,105,120,135}{
    \fill[white] (\ang:\R) circle (0.8pt);
}
\foreach \ang in {225,240,255,285,300,315}{
    \fill[ringblack!65] (\ang:\R) circle (0.8pt);
}

\foreach \ang in {\Astart,\Aend}{
    \filldraw[endpoint] (\ang:\R) circle (2.5pt);
}
\foreach \ang in {\Bstart,\Bend}{
    \filldraw[fill=white,draw=suborange,line width=0.9pt]
        (\ang:\R) circle (2.3pt);
}

\foreach \ang in {90,270}{
    \filldraw[site] (\ang:\R) circle (3pt);
}

\node[text=suborange!85!black,font=\large] at (125:{\R+0.48}) {$A$};
\node[anchor=south west,inner sep=1pt] at (0.10,{\R+0.12}) {$x$};
\node[anchor=north west,inner sep=1pt] at (0.10,{-\R-0.12}) {$x+L$};
\node[font=\large,text=suborange!85!black]
    at (235:{\R+0.52}) {$A^M$};

\begin{scope}[yshift=-3.35cm]
    \draw[suborange,line width=3pt] (-2.35,0) -- (-1.95,0);
    \node[anchor=west,font=\footnotesize,inner sep=2pt]
        at (-1.87,0) {Subsystem};
    \draw[suborange!85!black,line width=1.6pt,
          dash pattern=on 4pt off 2pt] (0.12,0) -- (0.52,0);
    \node[anchor=west,font=\footnotesize,inner sep=2pt]
        at (0.60,0) {Antipodal image};
\end{scope}

\end{tikzpicture}

\caption{
Schematic representation of the antipodal correlations in a crosscap state
on a periodic chain of length $\mathcal{L}=2L$.
Distinct sites are correlated only if they are separated by a distance $L$.
The subsystem $A$ is highlighted by the solid orange arc, while its
antipodal image $A^M$ (modulo $\mathcal{L}$) is indicated by the dashed
orange arc. The dashed diameters connect antipodal points.
}
\label{fig:crossbos:sketch_antipodal_correlations}
\end{figure}
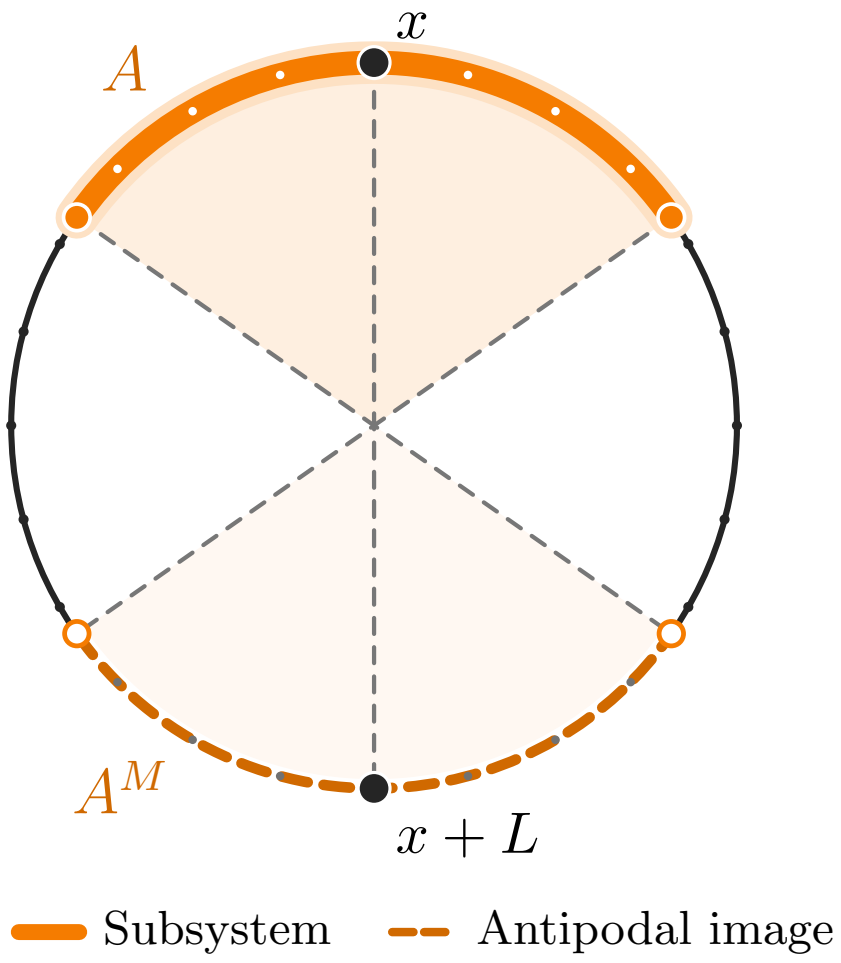

\section{Bosonic crosscap state: Definition and static properties}
\label{sec2:crossbos:boson_crosscap_eq}

As anticipated, the construction of bosonic crosscap states requires particular care due to the nonlocal nature of real-space bosonic ladder operators. 
Although such states can be consistently defined, their construction is necessarily tied to a specific Hamiltonian, which we choose to coincide with the one governing the subsequent time evolution. Other choices are in principle possible, but we leave their investigation for future work.

In this section, we first briefly review fermionic crosscap states, highlighting the essential features that we aim to reproduce in their bosonic counterparts. 
We then introduce bosonic crosscap states and characterize their entanglement and correlation properties for both contiguous and disjoint subsystems. 
For a subsystem $A$ consisting of $\ell$ contiguous lattice sites, we quantify its entanglement with the rest of the system through the entanglement entropy $S_A$. 
To investigate correlations between spatially separated regions, we consider two disjoint intervals $A_1$ and $A_2$ of equal length, $|A_1|=|A_2|=\ell$, separated by a distance $d$, measured from the right edge of $A_1$ to the left edge of $A_2$. Their correlations are characterized by the mutual information $I_{A_1:A_2}$ and the logarithmic negativity $\mathcal{E}_{A_1:A_2}$. As we shall see, the peculiar antipodal structure of the initial state leaves a distinctive signature in all these quantities.

\subsection{Recap of fermionic crosscap states}
\label{subsec:crossbos:freefermions}
We begin by reviewing the structure of fermionic crosscap states \cite{zhang2024crosscap,chalas2024quenchdynamicsentanglementcrosscap}. In particular, we follow the formulation of Ref.~\cite{chalas2025entanglementevolutionentangledmultipodal}, where the fermionic crosscap states introduced in Refs.~\cite{zhang2024crosscap,chalas2024quenchdynamicsentanglementcrosscap} are expressed as squeezed states with a specific choice of squeezing function. 
This representation provides a natural starting point for constructing their bosonic counterparts, which we will define as squeezed states exhibiting antipodal correlations. 
It also allows us to highlight the similarities and fundamental differences between the fermionic and bosonic constructions. Interestingly, the resulting bosonic crosscap states closely resemble those previously introduced in the context of free bosonic field theory~\cite{ishibashi1988crosscap,blumenhagen2012introduction}.

We consider fermionic operators satisfying the canonical anti-commutation relations $\{c_x,c^{\dagger}_y\}=\delta_{x,y}$ and $c_x\ket{0_f}=0$, with $\ket{0_f}$ being the fermionic vacuum state. 
The fermionic crosscap states \cite{chalas2024quenchdynamicsentanglementcrosscap} are translationally invariant states, defined in a finite chain of length $\mathcal{L}=2L$, as
\begin{equation}
\label{sec2:crossbos:fermion-crosscap1}
    \ket{\mathcal{C}_f}=\frac{1}{(1+\beta^2)^{L/2}}{\prod_{x=1}^{L}\left(1+\beta c^{\dagger}_xc^{\dagger}_{x+L}\right)}\ket{0_f}=\frac{1}{(1+\beta^2)^{L/2}}e^{\sum_{x=1}^{L}\beta\left(c^{\dagger}_xc^{\dagger}_{x+L}\right)}\ket{0_f},
\end{equation}
with $\beta\geq0$ and  the second equality simply follows from the fermionic algebra.
This is the real-space representation of the fermionic crosscap state as in Refs. \cite{caetano2022crosscap,zhang2024crosscap,chalas2024quenchdynamicsentanglementcrosscap,chalas2025entanglementevolutionentangledmultipodal}.
The fermionic crosscap state $\ket{\mathcal{C}_f}$ can be expressed as a squeezed state in momentum space by Fourier transforming the fermionic operators $c_x$ \cite{chalas2025entanglementevolutionentangledmultipodal}. 
A subtlety arises from the fact that the sum in the exponent extends over only half of the chain, so that a direct Fourier transformation does not immediately yield a Kronecker delta enforcing momentum conservation. 
To examine this issue more carefully, we introduce the Fourier-transformed fermionic modes as
\begin{equation}
    \label{eq:crossbos:sec2:Fourier-transform-fermions}
    c_{x}=\frac{1}{\sqrt{\mathcal{L}}}\sum_{n=-L}^{L-1}d_{q_n} e^{iq_nx};\qquad d_{q_n}=\frac{1}{\sqrt{\mathcal{L}}}\sum_{x=1}^{2L}c_{x} e^{-iq_nx}.
\end{equation}
We choose anti-periodic boundary conditions, i.e. $\forall n$ we have $e^{iq_n\mathcal{L}}=-1$, so that the momentum quantization is  
\begin{equation}
    \label{eq:crossbos:sec2:APBC-fermions}
    q_n=\frac{2\pi}{\mathcal{L}}\left(n+\frac{1}{2}\right), \qquad n=-\frac{\mathcal{L}}{2},\ldots,\frac{\mathcal{L}}{2}-1.
\end{equation}
Consequently, we have a resulting squeezed-state form \cite{chalas2025entanglementevolutionentangledmultipodal}
\begin{equation}
\label{eq:crossbos:fermionic_crosscap_squeezed}
\ket{\mathcal{C}_f}=\frac{1}{(1+\beta^2)^{L/2}}e^{\frac{1}{2}\sum_{x=1}^{2L}\beta c^{\dagger}_xc^{\dagger}_{x+L}}\ket{0_f}=\frac{1}{(1+\beta^2)^{L/2}}e^{\sum_{q>0}\beta e^{iqL}d^{\dagger}_qd^{\dagger}_{-q}}\ket{0_f},
\end{equation}
where in the first equality  the sum runs over the full chain $\mathcal{L}$ and in the second one we have implemented the Fourier transform and then cast it in squeezed form in momentum space, by summing only over $q>0$ operators.

The entanglement entropy  of $\ket{\mathcal{C}_f}$ is tuned by the parameter $\beta$ as studied in~\cite{chalas2026nonlocalcorrelationslocalsymmetry}.
To calculate the entanglement entropy, since this is a Gaussian fermionic state, we utilize the methods of \cite{peschel2003calculation} in which one can use the correlation matrix eigenvalues to compute the entanglement entropy.
In particular, for the crosscap state the correlation function reads
\begin{multline}
    \label{eq:crossbos:sec2:fermionic-corrmatr-eq}
    \Gamma_{x,y}(0)=2\left\langle \begin{pmatrix}
     c^{\dagger}_{x} c_{y} &  c_{x} c_{y}\\
c^{\dagger}_{x} c^{\dagger}_{y}  & c_{x} c^{\dagger}_{y}
     \end{pmatrix}\right\rangle-\delta_{x,y}\mathbf{I}_{2\times2}
     =\\ \begin{pmatrix}
  \frac{\beta^2-1}{\beta^2+1}\delta_{x,y}  & \frac{2\beta}{\beta^2+1} \delta_{|x-y|,L}\sign{(x-y)}\\
 \frac{2\beta}{\beta^2+1}   \delta_{|x-y|,L}\sign{(y-x  )}& \frac{1-\beta^2}{\beta^2+1}\delta_{x,y}  
 \end{pmatrix} 
\end{multline}
which upon restriction to a subsystem $A$ of $\ell$ sites becomes $(\Gamma_A)_{x,y\in A}$ and is a $2\ell\times2\ell$ matrix and its eigenvalues are denoted by $\lambda_{n};n=1,\cdots ,2\ell$.
The antipodal correlations manifest themselves in the off-diagonal symmetry breaking correlators.
The entanglement entropy is equal to \cite{peschel2003calculation}
\begin{equation}
\label{eq:crossbos:sec2:entanglemnet-fermions-gaussian}
    S[\rho_A]
  = -\frac{1}{2}\sum_{m=1}^{2\ell} \Big[\Big(\frac{1-\lambda_m}{2}\Big)\log \Big(\frac{1-\lambda_m}{2}\Big)+\Big(\frac{1+\lambda_m}{2}\Big)\log \Big(\frac{1+\lambda_m}{2}\Big)\Big]~,
\end{equation}
where $\lambda_m$ are the eigenvalues of the restricted correlation  matrix $\Gamma_{x,y\in A}(0)$.
The fermionic crosscap states therefore exhibit volume-law entanglement, with the entanglement entropy proportional to the number of entangled pairs shared between the subsystem and its complement, each contributing the entropy of a two-mode fermionic squeezed state. 
The dependence of this contribution on the squeezing parameter $\beta$ is illustrated in the bottom right panel of Fig.~\ref{fig:crossbos:entanglement-bosons-vs-fermions-eq}. The entropy increases monotonically for $0\leq\beta\leq1$, reaching its maximum value of $\log 2$ at $\beta=1$, and decreases for $\beta>1$. For a crosscap state consisting of $L$ antipodally entangled pairs, the entanglement entropy of a contiguous subsystem of length $\ell$ is therefore given by $\min(\ell,\mathcal{L}-\ell)$ times the entropy of a single two-mode pair. 
Consequently, as $\beta$ increases from zero to one, the subsystem entanglement entropy grows monotonically until it reaches the maximal value $\min(\ell,\mathcal{L}-\ell)\log 2$, corresponding to the maximally entangled crosscap state studied in Refs.~\cite{zhang2024crosscap,chalas2024quenchdynamicsentanglementcrosscap}. 
This state is particularly interesting from the perspective of non-equilibrium dynamics, since its entanglement entropy cannot increase further under unitary time evolution, being already at the maximum allowed by the finite-dimensional local Hilbert space. The same upper bound applies to spin-$\frac{1}{2}$ systems, in sharp contrast with the bosonic case discussed below.


\subsection{Bosonic crosscap   squeezed state}

We now turn to the construction of bosonic crosscap states, with the ultimate goal of investigating their entanglement dynamics following a quench in the harmonic chain. To this end, we first diagonalize the harmonic-chain Hamiltonian in terms of momentum-space bosonic operators, whose time evolution is particularly simple. 
We then use these operators to construct bosonic crosscap states as squeezed states, following a procedure analogous to the fermionic construction discussed above.
The Hamiltonian of the nearest neighbor harmonic chain is
\begin{equation}
    H
    =
    \sum_{j=1}^{\mathcal{L}}
    \left[
        \frac{\pi_j^2}{2m}
        +
        \frac{m\omega_0^2}{2}\phi_j^2
        +
        \frac{\kappa}{2}
        \left(
            \phi_{j+1}-\phi_j
        \right)^2
    \right],
\end{equation}
where $m$ is the mass, $\omega_0$ controls the gap, and $\kappa$ is the coupling of the oscillators.
The physics is controlled by the dimensionless ratio
\begin{equation}
\frac{\omega_0^2}{\kappa/m}.
\end{equation}
For $\omega_0^2\gg\kappa/m$,  we are operating in the strongly massive regime in which we will be mainly interested. 
The canonical  harmonic oscillator variables satisfy $[\phi_j,\phi_l]=0,~ [\pi_j,\pi_l]=0,$ $[\phi_j,\pi_l]=i\delta_{jl}$ with periodic boundary conditions \(\phi_{\mathcal{L}+1}=\phi_1\).

The Fourier operators are
\begin{equation}
    \phi_j
    =
    \frac{1}{\sqrt{\mathcal{L}}}
    \sum_{n=-L}^{L-1}
    e^{ik_nj}\phi_{k_n}, \qquad
    \pi_j
    =
    \frac{1}{\sqrt{\mathcal{L}}}
    \sum_{n=-L}^{L-1}
    e^{ik_nj}\pi_{k_n}.
\end{equation}
satisfying  canonical bosonic commutation relations $[\phi_k,\phi_{k'}]=0,~ [\pi_k,\pi_{k'}]=0,$ and $[\phi_k,\pi_{k'}]=i\delta_{k,-k'}$. 
The last step for diagonalization is to introduce the ladder operators $b_k,b^\dagger_k$ as 
\begin{equation}
\label{eq:crossbos:b_op_phi_pi}
    \phi_k
    =
    \frac{1}{\sqrt{2m\epsilon_k}}
    \left(
        b_k+b_{-k}^{\dagger}
    \right), \qquad    \pi_k
    =
    -i\sqrt{\frac{m\epsilon_k}{2}}
    \left(
        b_k-b_{-k}^{\dagger}
    \right)
\end{equation}
satisfying canonical bosonic commutation relations $[b_k,b_{k'}]=0,~ [b_k^\dagger,b_{k'}^\dagger]=0,~$ $[b_k,b_{k'}^\dagger]=\delta_{k,k'}$ and the operators $b_k$ annihilate the vacuum state $\ket{0_B}$.
Up to an additive constant the Hamiltonian is 
\begin{equation}
    \label{eq:crossbos:sec3:free-boson-hamiltonian-quench-momspace}
    H=\sum_{n=-L}^{L-1}\epsilon(k_n) b^{\dagger}_{k_n}b_{k_n};\qquad {k_n}=\frac{2\pi}{\mathcal{L}}n;\quad n=-\frac{\mathcal{L}}{2},\ldots,\frac{\mathcal{L}}{2}-1
\end{equation}
where $\epsilon(k)$ is the dispersion relation that also determines the group velocity $v(k)$ given by
\begin{equation}
\label{eq:crossbos:sec3:disprel-bosonic-harmonic-oscillator}\epsilon(k)= \sqrt{\omega_0^2+4\frac{\kappa}{m}\sin^{2}\left({\frac{k}{2}}\right)};\qquad v(k)= \frac{\frac{\kappa}{m}\sin(k)}{\sqrt{\omega_0^2+4\frac{\kappa}{m}\sin^{2}\left(\frac{k}{2}\right)}},
\end{equation}
and the evolution of momentum space  operators in the Heisenberg picture is given by
\begin{equation}
\label{eq:crossbos:sec3:evolution-of-boson-momentum-optrs}
    b^{\dagger}_{k}(t)=e^{i\epsilon(k)t}b^{\dagger}_{k}(0).
\end{equation}

Drawing inspiration from the squeezed-state representation of fermionic crosscap states in Eq.~\eqref{eq:crossbos:fermionic_crosscap_squeezed}, we define their bosonic counterparts as the squeezed states of the form
\begin{equation}
\label{eq:crossbos:bosonic_crosscap_momentum_squeezed}
\ket{\mathcal{C}_B}
=
(1-\gamma^2)^{L/2}
\exp\left[
\frac{1}{2}\sum_k
\gamma e^{ikL}
b_k^\dagger b_{-k}^\dagger
\right]
\ket{0_B},
\qquad 0\leq\gamma<1.
\end{equation}
This is a Gaussian state with pairing between modes $k$ and $-k$, characterized by the squeezing factor $M_c(k)=\gamma e^{ikL}$.
Due to the periodic boundary conditions, the quantization of $k_n$ is $e^{ik_n\mathcal{L}}=1$ resulting in $M_c(k)=\gamma e^{ik_nL}=\gamma(-1)^n$ (similarly to the definition of the crosscap states in free bosonic field theory \cite{ishibashi1988crosscap,blumenhagen2012introduction}).
Moving to real-space operators $b_j$ 
\begin{equation}
    \label{eq:bj_from_bk}
    b_{k}=\frac{1}{\sqrt{\mathcal{L}}}\sum_{j=1}^{\mathcal{L}}e^{-ikj}b_j
\end{equation} 
the exponent in Eq.~\eqref{eq:crossbos:bosonic_crosscap_momentum_squeezed} becomes
\begin{align}
\frac{\gamma}{2}\sum_k e^{ikL}b_k^\dagger b_{-k}^\dagger
&=
\frac{\gamma}{4L}\sum_{x,y=1}^{2L}
b_x^\dagger b_y^\dagger
\sum_k e^{ik(x-y+L)}
=
\frac{\gamma}{2}\sum_{x=1}^{2L}
b_x^\dagger b_{x+L}^\dagger
=
\gamma\sum_{x=1}^{L}
b_x^\dagger b_{x+L}^\dagger .
\end{align}
In the last equality, we used periodicity and the bosonic commutation
relations, which imply that the sum over \(2L\) sites counts every
antipodal pair twice. Since the different pair-creation operators
commute, the exponential factorizes, yielding 
the real-space representation of the crosscap state 
\begin{equation}
\label{eq:crossbos:FT_of_crosscap_realspace}
\ket{\mathcal{C}_B}
=
\prod_{x=1}^{L}
(1-\gamma^2)^{1/2}
e^{\gamma b_x^\dagger b_{x+L}^\dagger}
\ket{0_B}.
\end{equation}

The entanglement properties of the bosonic crosscap state depend crucially on the choice of local degrees of freedom defining the spatial bipartition. In the harmonic chain, the physical bipartition is naturally defined in terms of the canonical variables $(\phi_j,\pi_j)$. The corresponding entanglement entropy can be computed using the covariance-matrix formalism and depends explicitly on the dispersion relation $\epsilon(k)$, which enters the transformation between the physical variables and the bosonic modes $b_k$.
A considerably simpler picture emerges if, instead, we regard the Fourier-transformed operators $b_j$ as defining the local degrees of freedom. In this basis, the state~\eqref{eq:crossbos:FT_of_crosscap_realspace} factorizes exactly into a product of two-mode squeezed states connecting antipodal sites. Its entanglement entropy can therefore be obtained analytically by counting the number of entangled pairs shared between a subsystem and its complement, with each pair contributing the same amount. Importantly, the resulting expression is independent of the dispersion relation.
In general, however, the $b_j$ modes are nonlocal combinations of the physical harmonic-chain variables, so the two definitions of spatial entanglement do not coincide. This distinction becomes negligible in the strongly massive regime, where the dispersion relation is nearly flat and the transformation between the $b_j$ modes and the canonical lattice variables becomes approximately local. As a consequence, the physical entanglement entropy approaches the simple pair-counting result obtained in the $b_j$ basis. 

More explicitly, the relation between the real-space operators $b_j$ and the canonical variables $(\phi_x,\pi_x)$ can be obtained by inverting Eq.~\eqref{eq:crossbos:b_op_phi_pi} and Fourier transforming back to real space. This yields
\begin{equation}
b_j
=
\sum_x\left[
\sqrt{\frac{m}{2}}\,K_+(j-x)\phi_x
+
\frac{i}{\sqrt{2m}}\,K_-(j-x)\pi_x
\right],
\qquad
K_\pm(r)
=
\frac{1}{\mathcal L}\sum_k
e^{ikr}\epsilon(k)^{\pm 1/2}.
\label{eq:crossbos:bj_phipi}
\end{equation}
For the massive harmonic-chain dispersion relation~\eqref{eq:crossbos:sec3:disprel-bosonic-harmonic-oscillator}, these kernels decay exponentially at large distances, up to algebraic prefactors. The exponential decay is governed by the singularities of $\epsilon(k)^{\pm1/2}$ closest to the real momentum axis, located at $k=\pm i\xi^{-1}$. The corresponding localization length is
\begin{equation}
\xi^{-1}
=
2\operatorname{arcsinh}
\left(
\frac{\omega_0}{2}\sqrt{\frac{m}{\kappa}}
\right),
\qquad
K_\pm(r)\propto e^{-|r|/\xi}
\quad (|r|\gg1),
\label{eq:crossbos:localisation_length}
\end{equation}
where the last expression specifies only the leading exponential dependence, omitting the algebraic prefactors. In the strongly massive regime, $\omega_0^2\gg\kappa/m$, the localization length behaves as
\begin{equation}
\xi
\simeq
\frac{1}{
2\log\left(\omega_0\sqrt{m/\kappa}\right)
}
\longrightarrow 0.
\end{equation}
Thus, as the gap $\omega_0$ increases, the kernels become increasingly localized around $r=0$, and the operators $b_j$ approach local combinations of $\phi_j$ and $\pi_j$. In this limit, the bipartition defined by the $b_j$ modes becomes equivalent to that defined by the physical lattice variables, providing a justification for using the simple antipodal pair-counting picture to describe the entanglement properties of the harmonic chain.

\subsection{Static entanglement entropy}
We now turn to the entanglement properties of bosonic crosscap states, which we investigate using the covariance-matrix techniques developed in Refs.~\cite{neg_harm_chain_eisert_2002,neg_harm_ch_eisert_cramer_plenio_2006,neg_ft_caputa_2017,neg_ft_cotler_2016,Weedbrook,Plenio_2004,aimet2026}. Importantly, we consider spatial bipartitions defined in terms of the physical canonical variables $(\phi_j,\pi_j)$, which are generally related nonlocally to the bosonic operators $b_j$ used to construct the crosscap states. Consequently, the entanglement properties depend explicitly on the parameters of the underlying harmonic-chain Hamiltonian. This Hamiltonian dependence represents a fundamental difference from the standard fermionic crosscap construction, where the entanglement structure is determined directly by the antipodal pairing of local fermionic degrees of freedom.

To find the bipartite entanglement entropy between $A$ and its complement $\bar{A}$, we work with the canonical harmonic-chain variables and evaluate their covariance matrix, which is 
\begin{equation}
    \label{eq:crossbos:sec2:bosonic-crosscap-corrmatr-eq}
    C_{x,y}=
\begin{pmatrix}
Q & R\\
R^{T} & P
\end{pmatrix};\quad Q_{mn}=\langle \phi_m \phi_n\rangle;\;P_{mn}=\langle \pi_m\pi_n\rangle;\quad R_{mn}=\frac{1}{2}\langle \{\phi_m,\pi_n\}\rangle
\end{equation}
which is  a $2\mathcal{L}\times2\mathcal{L}$ matrix having the correlations of the full system.
Then we define the symplectic matrix, denoted by $\Omega$ and its restriction to $A$ by $\Omega_A$ given by
\begin{equation}
    \label{eq:crossbos:sec4:symplectic-matrix-boson}
\Omega =
\begin{pmatrix}
0_{\mathcal{L}} & \mathbf{I}_{\mathcal{L}} \\
- \mathbf{I}_{\mathcal{L}} & 0_{\mathcal{L}}
\end{pmatrix}
\end{equation}
and with this we construct the matrix $\mathcal{F}=  i\Omega C$, which for a subsystem $A$ is a $2\ell\times2\ell$ matrix denoted as $\mathcal{F}_A$ and its eigenvalues are $\pm \lambda_n$, $n=1,\ldots,\ell$.
The entanglement entropy between $A$ and $\bar{A}$ is then given by the positive  eigenvalues $\lambda_{n}$ of $\mathcal{F}_{A}$  as 
\begin{equation}
\label{eq:crossbos:entanglement-bosons-gaussian}
S_A=
\sum_{n=1}^{\ell}
\left[
\left(\lambda_n+\frac{1}{2}\right)
\log\left(\lambda_n+\frac{1}{2}\right)
-
\left(\lambda_n-\frac{1}{2}\right)
\log\left(\lambda_n-\frac{1}{2}\right)
\right].
\end{equation}
This relation remains valid at all times for a Gaussian bosonic state evolving under a quadratic Hamiltonian, since the dynamics preserves its Gaussian character. In particular, it applies to the harmonic chain considered in the next section, where the time-dependent covariance matrix $C(t)$ determines the matrix $\mathcal{F}(t)$ and its eigenvalues $\lambda_n(t)$.

\begin{figure}
    \centering
    \includegraphics[width=0.95\linewidth]{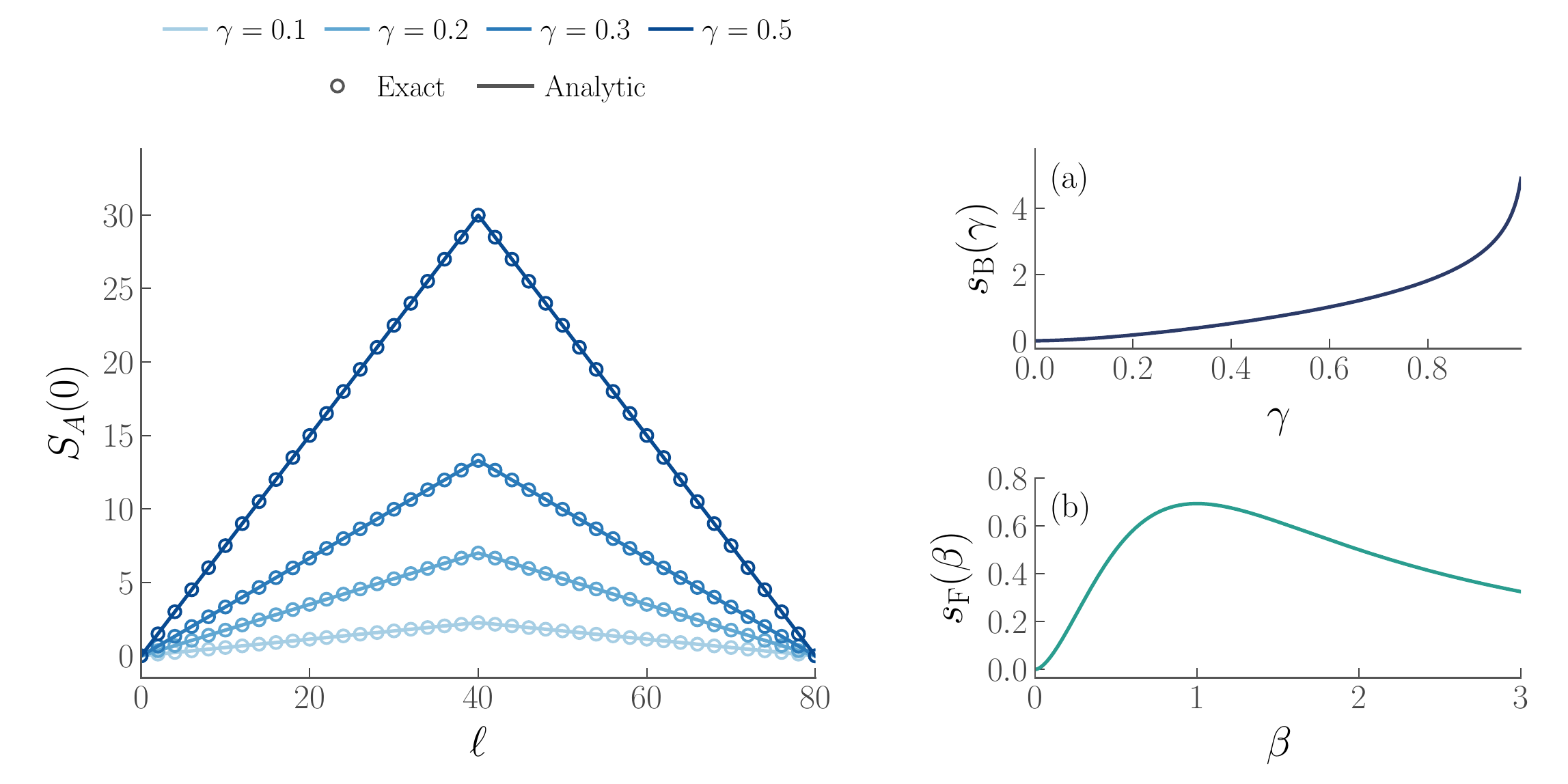}
    \caption{Left: Initial entanglement entropy $S_A(0)$ as a function 
of subsystem size $\ell$ for $\gamma=0.1,\,0.2,\,0.3,\,0.5$. 
Open circles denote numerical results for ${\cal L}=80$, 
$\kappa=m=1$ and $\omega_0=8$, in the strongly massive 
regime, while solid lines show the analytical 
expression~\eqref{eq:crossbos:sec2_entropy_initial_boson_crosscap}.
Right: Entanglement entropy between two modes in a squeezed 
state. Top panel: bosonic case, where $S_A\to\infty$ as 
$\gamma\to1^-$. Bottom panel: fermionic case, where the 
entanglement entropy is bounded by $\log 2$, attained 
at $\beta=1$.}
    \label{fig:crossbos:entanglement-bosons-vs-fermions-eq}
\end{figure}

In the left panel of Fig.~\ref{fig:crossbos:entanglement-bosons-vs-fermions-eq}, we show the entanglement entropy of bosonic crosscap states in the massive harmonic chain, computed numerically for $\kappa=m=1$ and $\omega_0=8$, and for several values of the squeezing parameter $\gamma$. These parameters place the system deep in the strongly massive regime, where the nearly flat dispersion relation makes the transformation between the physical real-space variables and the $b_j$ modes approximately local. As a result, the entanglement entropy computed from the physical covariance matrix is in excellent agreement with the analytical prediction obtained by counting antipodally entangled pairs in the $b_j$ basis, as confirmed by the numerical results.

In the $b_j$ operators, the state $\ket{\mathcal{C}_B}$ is antipodal and is a product of two-mode states\ of the form
\begin{equation}
\ket{\psi_{j,j+L}(\gamma)}=\sqrt{1-|\gamma|^2}~~e^{\gamma b^{\dagger}_j b^{\dagger}_{j+L}}\ket{0_B}
\end{equation}
involving the antipodal modes $j$ and $j+L$. The corresponding entanglement entropy is~\cite{bombelli_86}
\begin{equation}
\label{eq:crossbos:sec2:2mode-entropy-bosons}
S_{j|j+L}(\gamma)
=
-\log\!\bigl(1-|\gamma|^2\bigr)
-
\frac{|\gamma|^2}{1-|\gamma|^2}\,
\log\!\bigl(|\gamma|^2\bigr)
\end{equation}
which diverges in the limit $\gamma\rightarrow1$.
This result is reported in the right-top panel of Figure~\ref{fig:crossbos:entanglement-bosons-vs-fermions-eq}. 
Consequently, unlike in the fermionic case, the entanglement entropy (reported in the right panel on the top) can become arbitrarily large, reflecting the infinite-dimensional local Hilbert space of bosonic lattice systems.
Since $\ket{\mathcal{C}_B}$ is a product of such states, the entanglement entropy between $A$ and its complement $\bar{A}$ is found simply by counting the number of antipodal pairs cut by bipartition.
Hence, the analytical expression of the initial state entanglement in the $b_j$ operators is 
\begin{equation}
\label{eq:crossbos:sec2_entropy_initial_boson_crosscap} S_A(\ell)=\min(\ell,\mathcal{L}-\ell)s_b(\gamma),\qquad s_b(\gamma)=
-\log\!\bigl(1-|\gamma|^2\bigr)
-
\frac{|\gamma|^2}{1-|\gamma|^2}\,
\log\!\bigl(|\gamma|^2\bigr),
\end{equation}
which shows that each antipodal pair cut by the bipartition contributes $s_b(\gamma)$ to the entanglement.

The entanglement entropy of bosonic crosscap states for different values of the squeezing parameter $\gamma$ is shown in the top panel of Fig.~\ref{fig:crossbos:entanglement-bosons-vs-fermions-eq}. In the strongly massive regime of the harmonic chain, the numerical results agree remarkably well with the analytical prediction based on antipodal pair counting, confirming that the entanglement structure is dominated by correlations between antipodal sites. Unlike in the fermionic case, where the entanglement entropy is bounded by $\min(\ell,\mathcal{L}-\ell)\log 2$, the bosonic entropy grows without bound as $\gamma\to1$. Moreover, its growth becomes increasingly rapid as this limit is approached, in sharp contrast with the fermionic case, where the entropy grows at a decreasing rate before reaching its maximum at $\beta=1$. This qualitative difference is illustrated by comparing the single-pair entanglement contributions $s_f(\beta)$ and $s_b(\gamma)$ in Fig.~\ref{fig:crossbos:entanglement-bosons-vs-fermions-eq}. An important consequence is that bosonic crosscap quenches can start from arbitrarily large entanglement entropy, far exceeding the maximum allowed in their fermionic counterparts \cite{chalas2024quenchdynamicsentanglementcrosscap}, while still allowing, in principle, for further entanglement growth during the subsequent evolution.

These results establish that the bosonic crosscap state defined in Eq.~\eqref{eq:crossbos:bosonic_crosscap_momentum_squeezed} exhibits a highly structured volume-law entanglement, originating from its translationally invariant antipodal correlations. In the $b_j$ basis, correlations are confined exactly to pairs of sites separated by half the system size, whereas in the physical harmonic-chain variables this structure becomes approximate, approaching the ideal antipodal pairing in the strongly massive regime. The resulting volume law has a simple geometric interpretation: as the subsystem size increases up to half the chain, an increasing number of antipodally entangled pairs are shared between the subsystem and its complement, each contributing an amount $s_b(\gamma)$ that diverges as $\gamma\to1$.

\subsection{Mutual information and logarithmic negativity  in the bosonic crosscap state}

\begin{figure}
    \centering
    \includegraphics[width=0.95\linewidth]{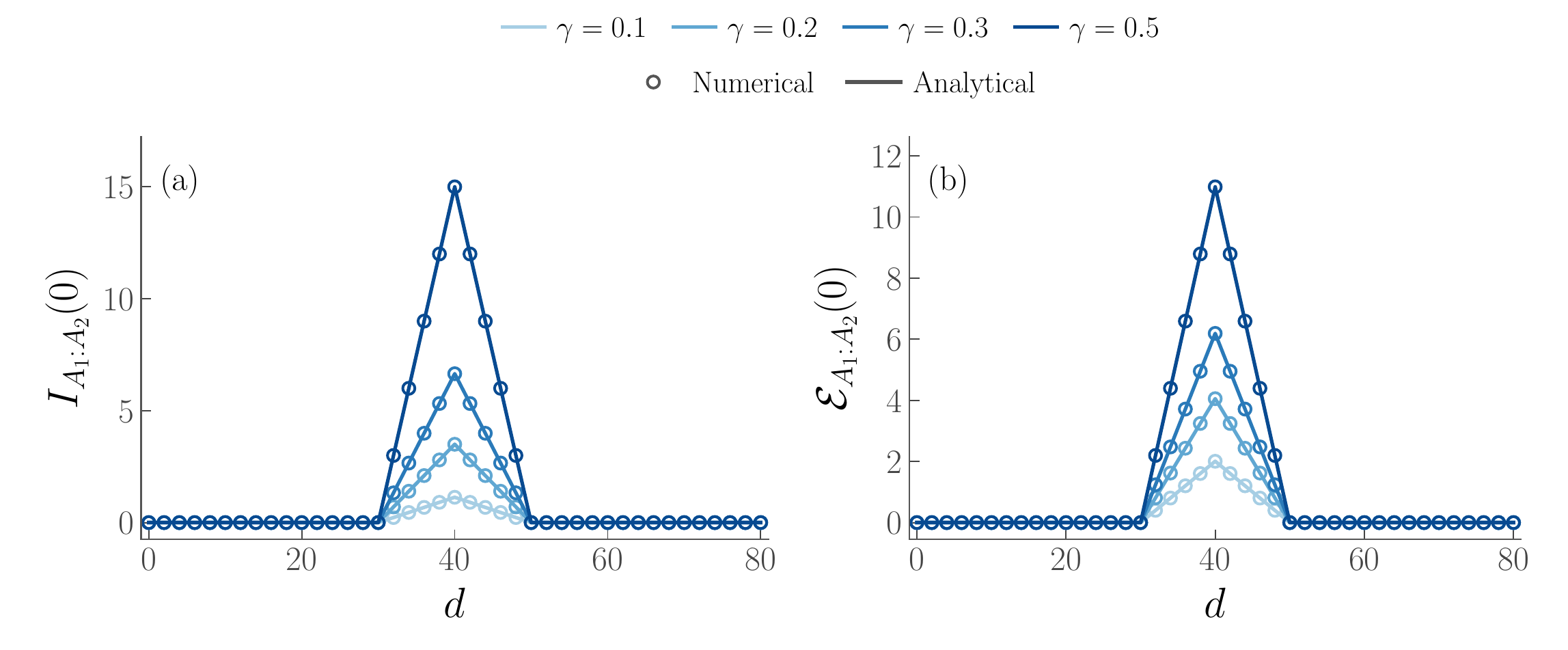} 
    \caption{Initial mutual information $I_{A_1:A_2}(0)$ (left) and 
logarithmic negativity $\mathcal{E}_{A_1:A_2}(0)$ (right) 
of bosonic crosscap states for squeezing parameters 
$\gamma=0.1,\,0.2,\,0.3,\,0.5$, as a function of the 
distance $d$ between two intervals of equal length $\ell=10$ 
in a periodic chain of length $\mathcal{L}=100$.
Both quantities attain their maximum at the fully antipodal 
configuration, $d=\mathcal{L}/2-\ell=40$.
Solid lines show the analytical results obtained from the 
two-mode state~\eqref{eq:2modestate}, 
while open circles denote the exact numerical results for 
the strongly massive harmonic chain with $\kappa=m=1$ 
and $\omega_0=8$.}
    \label{fig:crossbos:mutinfo_logneg_eq}
\end{figure}

Having characterized the bipartite entanglement entropy, we now turn to the correlations between two disjoint regions $A_1$ and $A_2$, which provide a more detailed picture of the spatial structure of entanglement. In Fig.~\ref{fig:crossbos:mutinfo_logneg_eq}, we show the mutual information $I_{A_1:A_2}$ and logarithmic negativity $\mathcal{E}_{A_1:A_2}$ as functions of the separation $d$ between two intervals of equal length, $|A_1|=|A_2|=\ell$. For the subsystem sizes considered, adjacent intervals share no antipodally entangled pairs, whereas correlations are maximal when the two intervals are antipodal to each other. The behavior of both quantities can be understood geometrically by counting the number of sites in $A_1$ whose antipodal partners belong to $A_2$, as illustrated in Fig.~\ref{fig:crossbos:mutinfo_logneg_eq}. As the separation varies, this number first vanishes, then increases linearly, reaches its maximum when the intervals are antipodal, and then decreases linearly, until vanishing again giving rise to the characteristic triangular profiles observed in the numerical results. Each shared antipodal pair contributes to the correlations between the two regions, which are therefore maximal for antipodal intervals and vanish when no such pairs are shared.

As expected, in the strongly massive regime of the harmonic chain, the antipodal structure of the initial state dominates the correlations, as consistently revealed by all the measures considered. Consequently, the analytical expressions derived in the $b_j$ basis accurately reproduce the correlations computed in terms of the physical harmonic-chain variables.

The number of antipodally entangled pairs shared between $A_1$ and $A_2$ is given by
\begin{equation}
N_{\rm pairs}
=
\max\left[
0,
\ell-\left|
\ell+d-\frac{\mathcal{L}}{2}
\right|
\right].
\end{equation}
Since the state factorizes into independent two-mode squeezed states in the $b_j$ basis, the mutual information and logarithmic negativity are obtained by multiplying the number of shared pairs by their respective single-pair contributions. This yields
\begin{equation}
\label{eq:crossbos:eq_mutinfo_logneg_analytics}
\begin{aligned}
I_{A_1:A_2}
&=
2s_b(\gamma)
\max\left[
0,
\ell-\left|
\ell+d-\frac{\mathcal{L}}{2}
\right|
\right],
\\[2mm]
\mathcal{E}_{A_1:A_2}
&=
2\operatorname{arctanh}(\gamma)
\max\left[
0,
\ell-\left|
\ell+d-\frac{\mathcal{L}}{2}
\right|
\right],
\end{aligned}
\end{equation}
where $0\leq d\leq\mathcal{L}-2\ell$. 
Each shared antipodal pair contributes $2s_b(\gamma)$ to the mutual information and $2\operatorname{arctanh}(\gamma)$ to the logarithmic negativity. These expressions explain the triangular dependence on the interval separation observed in Fig.~\ref{fig:crossbos:mutinfo_logneg_eq}. Moreover, in the strongly massive regime, they agree remarkably well with the numerical results obtained from the physical covariance matrix of the harmonic chain, confirming the validity of the antipodal pair-counting picture.
Here, the contribution $2s_b(\gamma)$ to $I_{A_1:A_2}$ is obvious.
The contribution of each antipodally entangled pair to the logarithmic negativity can be obtained directly from the two-mode squeezed state
\begin{equation}
|\psi_\gamma\rangle
=
\sqrt{1-\gamma^2}
\sum_{n=0}^{\infty}\gamma^n |n,n\rangle,
\qquad 0\leq\gamma<1.
\label{eq:2modestate}
\end{equation}
For a pure bipartite state, the trace norm of the partially transposed density matrix is the square of the sum of its Schmidt coefficients. Therefore,
\begin{equation}
\|\rho^{T_2}\|_1
=
\left(
\sqrt{1-\gamma^2}
\sum_{n=0}^{\infty}\gamma^n
\right)^2
=
\frac{1+\gamma}{1-\gamma}.
\end{equation}
The logarithmic negativity of a single pair is thus
\begin{equation}
\mathcal{E}_{\rm pair}
=
\log\|\rho^{T_2}\|_1
=
\log\frac{1+\gamma}{1-\gamma}
=
2\operatorname{arctanh}(\gamma).
\end{equation}

\section{Entanglement evolution  from bosonic crosscap states}
\label{sec3:crossbos:boson_crosscap_noneq}

In this section, we investigate the time evolution of the entanglement entropy $S_A(t)$, mutual information $I_{A_1:A_2}(t)$, and logarithmic negativity $\mathcal{E}_{A_1:A_2}(t)$ following a quantum quench from a bosonic crosscap state to the nearest-neighbor harmonic-chain Hamiltonian introduced in the previous section. Remarkably, in the strongly massive regime considered here, we find that in the scaling limit the entanglement entropy never exceeds its initial value, despite the unbounded local Hilbert space of bosonic systems. Moreover, we show that its dynamics is accurately captured by a quasiparticle picture \cite{alba2017entanglement} analogous to that developed for fermionic crosscap quenches \cite{chalas2024quenchdynamicsentanglementcrosscap}. In particular, the entanglement dynamics retains the characteristic antipodal pair structure previously identified in integrable crosscap quenches \cite{chalas2024quenchdynamicsentanglementcrosscap,wei2025crosscapquenchesentanglementevolution,bai2025spatially,chen2025exact}.

The correlations between disjoint subsystems exhibit an even richer dynamics, with qualitative features that differ substantially from those predicted by the conventional quasiparticle picture for weakly entangled, locally correlated initial states. Nevertheless, we show that both the mutual information and logarithmic negativity can be understood within a generalized quasiparticle framework similar to that of lowly entangled initial states \cite{alba2019quantum,alba2019scrambling}, but in which entangled quasiparticle pairs originate from antipodal positions rather than being emitted locally. Finally, we determine the long-time averages of all three quantities \cite{ef-16,calabrese_2018_physica_A} and show that they also admit a natural interpretation within the antipodal quasiparticle picture.

\subsection{Entanglement entropy evolution in a free bosonic chain quench}
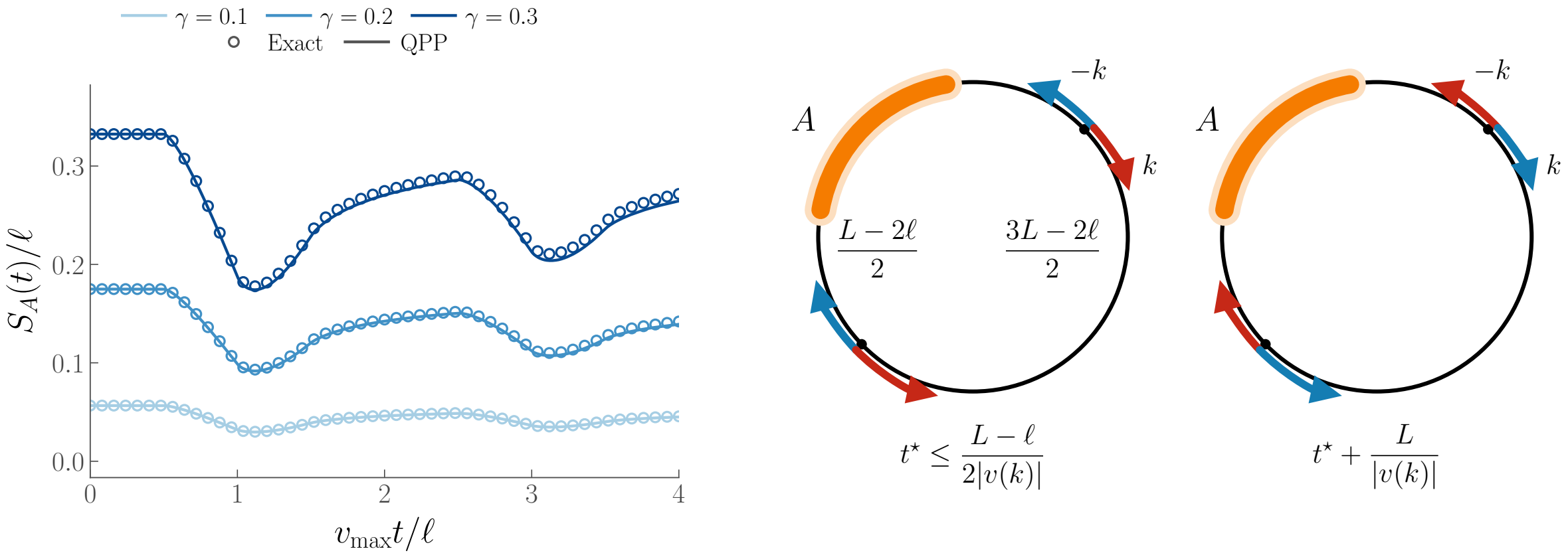
\begin{figure}
    \centering

   \begin{minipage}[c]{0.47\linewidth}
        \centering
    \includegraphics[width=\linewidth]{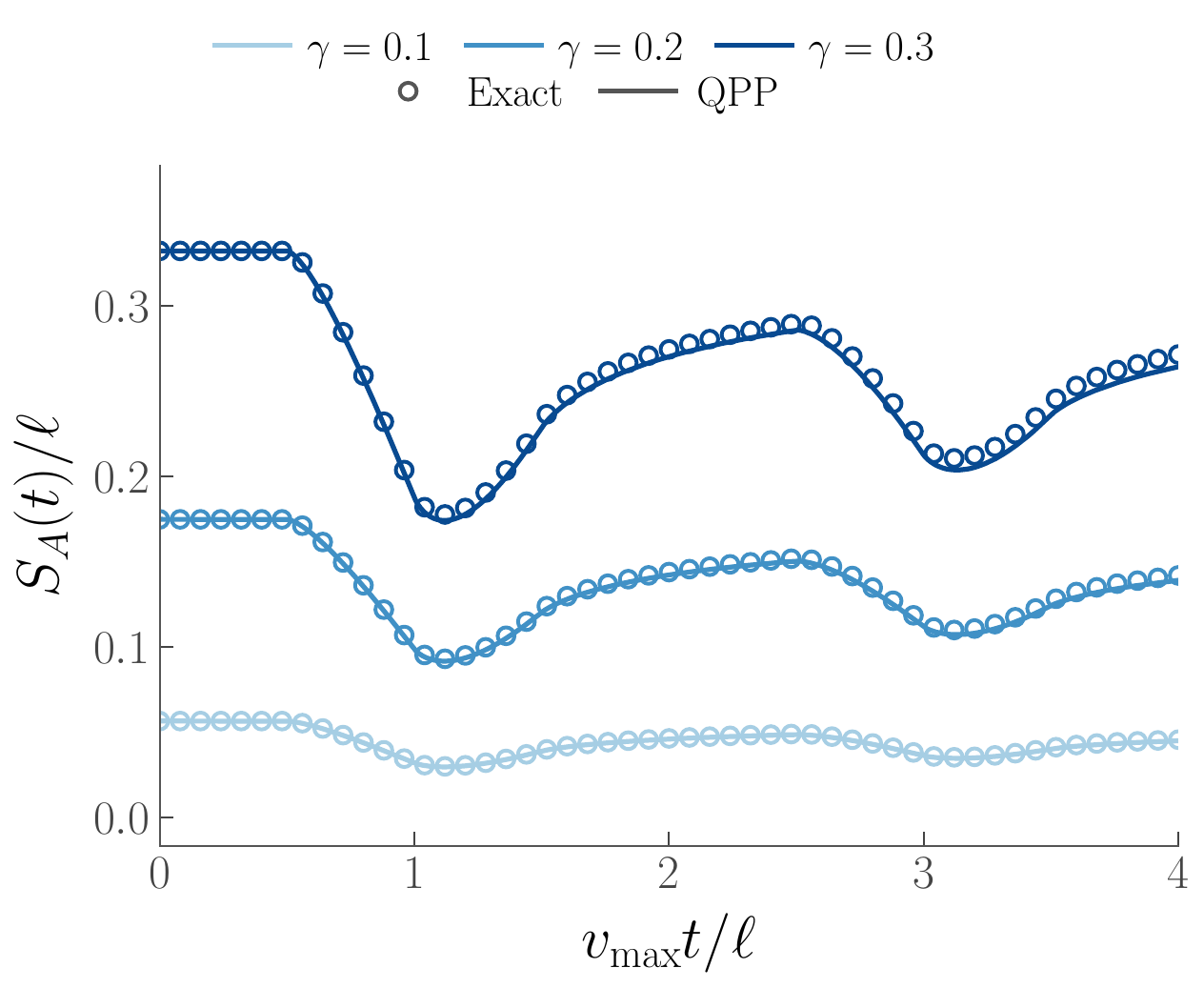}
    \end{minipage}
    \hfill
    \begin{minipage}[c]{0.47\linewidth}
        \centering

        \definecolor{qpblue}{HTML}{147DB3}
        \definecolor{qpred}{HTML}{C62817}
        \definecolor{suborange}{HTML}{F57C00}
        \definecolor{guidegray}{HTML}{666666}

        \begin{tikzpicture}[
            line cap=round,
            line join=round,
            scale=0.67,
            every node/.style={transform shape}
        ]


        \def\R{2.30}
        \def\Router{2.42}
        \def\Rinner{2.14}

        \def\Astart{100}
        \def\Aend{170}

        \def\QPa{44}
        \def\QPb{224}


        \begin{scope}[shift={(0,0)}]

        \draw[
            black,
            line width=1.15pt
        ]
        (0,0) circle (\R);


        \draw[
            suborange!25,
            line width=9pt
        ]
        (\Astart:\R)
        arc[
            start angle=\Astart,
            end angle=\Aend,
            radius=\R
        ];

        \draw[
            suborange,
            line width=5.2pt
        ]
        (\Astart:\R)
        arc[
            start angle=\Astart,
            end angle=\Aend,
            radius=\R
        ];

        \node[
            font=\Large,
            anchor=east
        ]
        at (-2.20,1.75)
        {$A$};






        \node[font=\large]
        at (-1.42,-0.17)
        {
            $\displaystyle
            \frac{L-2\ell}{2}
            $
        };

        \node[font=\large]
        at (1.18,-0.17)
        {
            $\displaystyle
            \frac{3L-2\ell}{2}
            $
        };


        \fill (\QPa:\R) circle (2.2pt);
        \fill (\QPb:\R) circle (2.2pt);


        \draw[
            qpblue,
            line width=2.2pt,
            -{Triangle[length=3.2mm,width=2.6mm]}
        ]
        (42:\Router)
        arc[
            start angle=42,
            end angle=71,
            radius=\Router
        ];

        \draw[
            qpred,
            line width=2.2pt,
            -{Triangle[length=3.2mm,width=2.6mm]}
        ]
        (42:\Router)
        arc[
            start angle=42,
            end angle=16,
            radius=\Router
        ];

        \node[
            font=\large,
            anchor=south west
        ]
        at (1.30,2.18)
        {$-k$};

        \node[
            font=\large,
            anchor=west
        ]
        at (2.38,1.08)
        {$k$};


        \draw[
            qpblue,
            line width=2.2pt,
            -{Triangle[length=3.2mm,width=2.6mm]}
        ]
        (224:\Router)
        arc[
            start angle=224,
            end angle=195,
            radius=\Router
        ];

        \draw[
            qpred,
            line width=2.2pt,
            -{Triangle[length=3.2mm,width=2.6mm]}
        ]
        (224:\Router)
        arc[
            start angle=224,
            end angle=258,
            radius=\Router
        ];


        \node[
            font=\large,
            anchor=north
        ]
        at (0,-2.65)
        {
            $\displaystyle
            t^\star
            \leq
            \frac{L-\ell}{2|v(k)|
            }
            $
        };

        \end{scope}


        \begin{scope}[shift={(6.0,0)}]

        \draw[
            black,
            line width=1.15pt
        ]
        (0,0) circle (\R);


        \draw[
            suborange!25,
            line width=9pt
        ]
        (\Astart:\R)
        arc[
            start angle=\Astart,
            end angle=\Aend,
            radius=\R
        ];

        \draw[
            suborange,
            line width=5.2pt
        ]
        (\Astart:\R)
        arc[
            start angle=\Astart,
            end angle=\Aend,
            radius=\R
        ];

        \node[
            font=\Large,
            anchor=east
        ]
        at (-2.20,1.75)
        {$A$};


        \fill (\QPa:\R) circle (2.2pt);
        \fill (\QPb:\R) circle (2.2pt);


        \draw[
            qpred,
            line width=2.2pt,
            -{Triangle[length=3.2mm,width=2.6mm]}
        ]
        (42:\Router)
        arc[
            start angle=42,
            end angle=71,
            radius=\Router
        ];

        \draw[
            qpblue,
            line width=2.2pt,
            -{Triangle[length=3.2mm,width=2.6mm]}
        ]
        (42:\Router)
        arc[
            start angle=42,
            end angle=16,
            radius=\Router
        ];

        \node[
            font=\large,
            anchor=south west
        ]
        at (1.30,2.18)
        {$-k$};

        \node[
            font=\large,
            anchor=west
        ]
        at (2.38,1.08)
        {$k$};


        \draw[
            qpred,
            line width=2.2pt,
            -{Triangle[length=3.2mm,width=2.6mm]}
        ]
        (224:\Router)
        arc[
            start angle=224,
            end angle=195,
            radius=\Router
        ];

        \draw[
            qpblue,
            line width=2.2pt,
            -{Triangle[length=3.2mm,width=2.6mm]}
        ]
        (224:\Router)
        arc[
            start angle=224,
            end angle=258,
            radius=\Router
        ];


        \node[
            font=\large,
            anchor=north
        ]
        at (0,-2.65)
        {
            $\displaystyle
            t^\star
            +
            \frac{L}{|v(k)|}
            $
        };

        \end{scope}

        \end{tikzpicture}

    \end{minipage}
    
\caption{Dynamics of the entanglement entropy following a quench 
from bosonic crosscap states with squeezing parameters 
$\gamma=0.1,\,0.2,\,0.3$. We consider a periodic chain 
of length $\mathcal{L}=320$ and a subsystem of length 
$\ell=80$, and plot the rescaled entropy $S_A(t)/\ell$ 
as a function of the rescaled time $v_{\rm max}t/\ell$, 
where $v_{\rm max}=\max_k|\partial_k\epsilon(k)|$ is the 
maximum quasiparticle velocity.
The post-quench dynamics is generated by the harmonic-chain 
Hamiltonian with dispersion
$\epsilon(k)=\sqrt{\omega_0^2+4\sin^2(k/2)}$,
with $\omega_0=8$.
Open circles denote the exact covariance-matrix results, 
while solid lines show the quasiparticle-picture predictions.
Increasing $\gamma$ enhances the entanglement carried by 
the initially antipodally correlated bosonic pairs, without 
affecting their dispersion relation or propagation velocities. }
    \label{fig:crossbos:boson_crosscap_entanglement_dynamics_qpp}
\end{figure}

We consider a quantum quench starting from the bosonic crosscap state $\ket{\mathcal{C}_B}$ and evolved with the nearest-neighbor harmonic-chain Hamiltonian introduced in the previous section. We focus on the strongly massive regime $\omega_0^2\gg\kappa/m$. 
In this and next section we fix $\kappa=m=1$. 
In this regime, the transformation between the $b_j$ modes and the physical real-space degrees of freedom becomes approximately local, so that the antipodal pair structure of the state in the $b_j$ basis is accurately reflected in the physical spatial entanglement.

Importantly, during the evolution we retain the full momentum dependence of the harmonic-chain
dispersion. Although the dispersion is nearly flat in
the strongly massive regime, its residual momentum dependence gives rise to
the group velocities $v(k)$ and therefore controls the propagation,
dephasing, and revivals of the quasiparticles. The strongly massive regime thus allows us to approximate the physical correlations by the antipodal $b_j$-pair structure, while the remaining dispersion determines their subsequent dynamics.

We begin by investigating the time evolution of the entanglement entropy between a subsystem $A$ and its complement $\bar{A}$, comparing the exact numerical results with the predictions of the quasiparticle picture.
Since the initial state is Gaussian and the harmonic-chain Hamiltonian is quadratic, the state remains Gaussian throughout the evolution.
The entanglement entropy can therefore be computed exactly from the time-dependent covariance matrix $C_{x,y\in A}(t)$, by determining its associated eigenvalues and using the same expression as for the initial state, Eq.~\eqref{eq:crossbos:entanglement-bosons-gaussian}.
The explicit form of the time-dependent covariance matrix is reported in Appendix \ref{AppA}.

The numerical results, shown by open circles in Fig.~\ref{fig:crossbos:boson_crosscap_entanglement_dynamics_qpp}, reveal a characteristic evolution that closely resembles that of fermionic crosscap quenches \cite{chalas2024quenchdynamicsentanglementcrosscap}, as well as the corresponding dynamics in conformal field theories \cite{wei2025crosscapquenchesentanglementevolution,bai2025spatially,chen2025exact}.
In particular, the entanglement entropy initially remains constant at its volume-law value, giving rise to a plateau whose duration depends on the subsystem size and the quasiparticle propagation velocities. This is followed by a decrease of the entropy and subsequent oscillations around a stationary time-averaged value, which we determine below.

\subsubsection{Quasiparticle picture of entanglement entropy for the bosonic crosscap state}
\label{subsec:crossbos:qpp_boson}

\begin{figure}[t]
\centering


\definecolor{qpblue}{HTML}{2B3A67}
\definecolor{qpred}{HTML}{C44E52}
\definecolor{axisgray}{HTML}{3F3F3F}
\definecolor{regionA}{HTML}{E9C46A}


\def\Lsys{12}
\def\HalfL{6}
\def\tmax{4.5}
\def\tprop{3.4}
\def\dx{1.2}
\def\ystart{0.05}

\def\Aleft{5.0}
\def\Aright{8.0}


\tikzset{
    axis/.style={
        ->,
        line width=1.1pt,
        axisgray
    },
    countedblue/.style={
        ->,
        qpblue,
        line width=2.2pt
    },
    countedblueseg/.style={
        qpblue,
        line width=2.2pt
    },
    countedred/.style={
        ->,
        qpred,
        line width=2.2pt
    },
    countedredseg/.style={
        qpred,
        line width=2.2pt
    },
    uncountedblue/.style={
        ->,
        qpblue,
        dashed,
        dash pattern=on 5pt off 3pt,
        line width=1.8pt
    },
    uncountedblueseg/.style={
        qpblue,
        dashed,
        dash pattern=on 5pt off 3pt,
        line width=1.8pt
    },
    uncountedred/.style={
        ->,
        qpred,
        dashed,
        dash pattern=on 5pt off 3pt,
        line width=1.8pt
    },
    uncountedredseg/.style={
        qpred,
        dashed,
        dash pattern=on 5pt off 3pt,
        line width=1.8pt
    },
    source/.style={
        circle,
        draw=axisgray,
        fill=white,
        line width=1.1pt,
        minimum size=7pt,
        inner sep=0pt
    },
    midpoint/.style={
        circle,
        fill=axisgray,
        draw=axisgray,
        minimum size=8pt,
        inner sep=0pt
    }
}


\resizebox{0.98\textwidth}{!}{%
\begin{tikzpicture}[
    >=Latex,
    line cap=round,
    line join=round,
    every node/.style={font=\large}
]

\path[use as bounding box]
    (-0.8,-1.0) rectangle (13.2,4.8);


\node[font=\Large,anchor=west]
    at (0.3,4.3) {(a)};


\fill[regionA!28]
    (\Aleft,0) rectangle (\Aright,\tmax);

\draw[regionA!75!black,dashed,thin]
    (\Aleft,0) -- (\Aleft,\tmax);

\draw[regionA!75!black,dashed,thin]
    (\Aright,0) -- (\Aright,\tmax);

\node[
    font=\LARGE,
    text=regionA!55!black
]
at ({(\Aleft+\Aright)/2},4.1)
{$A$};


\draw[axis]
    (-0.3,0) -- (\Lsys+0.8,0)
    node[right=3pt,font=\Large] {$x$};

\draw[axis]
    (-0.3,0) -- (-0.3,\tmax)
    node[above=3pt,font=\Large] {$t$};

\node[below left=2pt] at (0,0) {$0$};


\node[midpoint] at (\HalfL,0) {};

\node[below=6pt,font=\Large]
    at (\HalfL,0)
    {$\dfrac{\mathcal{L}}{2}$};


\pgfmathsetmacro{\xr}{1+\HalfL}

\node[source] at (1,0) {};
\node[source] at (\xr,0) {};

\node[below=5pt] at (1,0) {$X_{L,1}$};
\node[below=5pt] at (\xr,0) {$X_{R,1}$};


\draw[uncountedred]
    (1,\ystart)
    --
    ({1+\dx},\tprop);

\draw[uncountedred]
    (1,\ystart)
    --
    ({1-\dx},\tprop);


\draw[uncountedblue]
    (\xr,\ystart)
    --
    ({\xr-\dx},\tprop);

\draw[uncountedblue]
    (\xr,\ystart)
    --
    ({\xr+\dx},\tprop);


\pgfmathsetmacro{\xLtwo}{1.8}
\pgfmathsetmacro{\xRtwo}{\xLtwo+\HalfL}

\node[source] at (\xLtwo,0) {};
\node[source] at (\xRtwo,0) {};

\node[below=5pt] at (\xLtwo,0) {$X_{L,2}$};
\node[below=5pt] at (\xRtwo,0) {$X_{R,2}$};


\draw[uncountedred]
    (\xLtwo,\ystart)
    --
    ({\xLtwo+\dx},\tprop);

\draw[uncountedred]
    (\xLtwo,\ystart)
    --
    ({\xLtwo-\dx},\tprop);


\pgfmathsetmacro{\xendBlueTwoRight}{
    \xRtwo+\dx
}

\pgfmathsetmacro{\ycutBlueTwo}{
    \ystart
    +
    (\tprop-\ystart)
    *
    (\Aright-\xRtwo)
    /
    (\xendBlueTwoRight-\xRtwo)
}

\pgfmathsetmacro{\xcutBlueTwoLeft}{
    \xRtwo
    -
    \dx*(\ycutBlueTwo-\ystart)/
    (\tprop-\ystart)
}


\draw[uncountedblueseg]
    (\xRtwo,\ystart)
    --
    (\xcutBlueTwoLeft,\ycutBlueTwo);

\draw[countedblue]
    (\xcutBlueTwoLeft,\ycutBlueTwo)
    --
    ({\xRtwo-\dx},\tprop);


\draw[uncountedblueseg]
    (\xRtwo,\ystart)
    --
    (\Aright,\ycutBlueTwo);

\draw[countedblue]
    (\Aright,\ycutBlueTwo)
    --
    (\xendBlueTwoRight,\tprop);


\pgfmathsetmacro{\xr}{3+\HalfL}

\node[source] at (3,0) {};
\node[source] at (\xr,0) {};

\node[below=5pt] at (3,0) {$X_{L,3}$};
\node[below=5pt] at (\xr,0) {$X_{R,3}$};


\pgfmathsetmacro{\xendBlueThreeLeft}{
    \xr-\dx
}

\pgfmathsetmacro{\ycutBlueThree}{
    \ystart
    +
    (\tprop-\ystart)
    *
    (\Aright-\xr)
    /
    (\xendBlueThreeLeft-\xr)
}

\pgfmathsetmacro{\xcutBlueThreeLeft}{
    3
    +
    \dx*(\ycutBlueThree-\ystart)/
    (\tprop-\ystart)
}

\draw[uncountedredseg]
    (3,\ystart)
    --
    (\xcutBlueThreeLeft,\ycutBlueThree);

\draw[countedred]
    (\xcutBlueThreeLeft,\ycutBlueThree)
    --
    ({3+\dx},\tprop);

\draw[uncountedred]
    (3,\ystart)
    --
    ({3-\dx},\tprop);


\pgfmathsetmacro{\xcutBlueThreeRight}{
    \xr
    +
    \dx*(\ycutBlueThree-\ystart)/
    (\tprop-\ystart)
}


\draw[uncountedblueseg]
    (\xr,\ystart)
    --
    (\Aright,\ycutBlueThree);

\draw[countedblue]
    (\Aright,\ycutBlueThree)
    --
    (\xendBlueThreeLeft,\tprop);


\draw[uncountedblueseg]
    (\xr,\ystart)
    --
    (\xcutBlueThreeRight,\ycutBlueThree);

\draw[countedblue]
    (\xcutBlueThreeRight,\ycutBlueThree)
    --
    ({\xr+\dx},\tprop);

\end{tikzpicture}%
}


\par\vspace{0.8em}


\resizebox{0.98\textwidth}{!}{%
\begin{tikzpicture}[
    >=Latex,
    line cap=round,
    line join=round,
    every node/.style={font=\large}
]

\path[use as bounding box]
    (-0.8,-1.0) rectangle (13.2,4.8);


\node[font=\Large,anchor=west]
    at (0.3,4.3) {(b)};


\fill[regionA!28]
    (\Aleft,0) rectangle (\Aright,\tmax);

\draw[regionA!75!black,dashed,thin]
    (\Aleft,0) -- (\Aleft,\tmax);

\draw[regionA!75!black,dashed,thin]
    (\Aright,0) -- (\Aright,\tmax);

\node[
    font=\LARGE,
    text=regionA!55!black
]
at ({(\Aleft+\Aright)/2},4.1)
{$A$};


\draw[axis]
    (-0.3,0) -- (\Lsys+0.8,0)
    node[right=3pt,font=\Large] {$x$};

\draw[axis]
    (-0.3,0) -- (-0.3,\tmax)
    node[above=3pt,font=\Large] {$t$};

\node[below left=2pt] at (0,0) {$0$};


\node[midpoint] at (\HalfL,0) {};

\node[below=6pt,font=\Large]
    at (\HalfL,0)
    {$\dfrac{\mathcal{L}}{2}$};


\pgfmathsetmacro{\xr}{1+\HalfL}

\node[source] at (1,0) {};
\node[source] at (\xr,0) {};

\node[below=5pt] at (1,0) {$X_{L,1}$};
\node[below=5pt] at (\xr,0) {$X_{R,1}$};


\draw[countedblue]
    (1,\ystart)
    --
    ({1+\dx},\tprop);

\draw[countedblue]
    (\xr,\ystart)
    --
    ({\xr-\dx},\tprop);


\pgfmathsetmacro{\xendRedOne}{
    \xr+\dx
}

\pgfmathsetmacro{\ycutRedOne}{
    \ystart
    +
    (\tprop-\ystart)
    *
    (\Aright-\xr)
    /
    (\xendRedOne-\xr)
}

\pgfmathsetmacro{\xcutRedOneLeft}{
    1
    -
    \dx*(\ycutRedOne-\ystart)/
    (\tprop-\ystart)
}

\draw[countedredseg]
    (1,\ystart)
    --
    (\xcutRedOneLeft,\ycutRedOne);

\draw[uncountedred]
    (\xcutRedOneLeft,\ycutRedOne)
    --
    ({1-\dx},\tprop);

\draw[countedredseg]
    (\xr,\ystart)
    --
    (\Aright,\ycutRedOne);

\draw[uncountedred]
    (\Aright,\ycutRedOne)
    --
    (\xendRedOne,\tprop);


\pgfmathsetmacro{\xLtwo}{1.8}
\pgfmathsetmacro{\xRtwo}{\xLtwo+\HalfL}

\node[source] at (\xLtwo,0) {};
\node[source] at (\xRtwo,0) {};

\node[below=5pt] at (\xLtwo,0) {$X_{L,2}$};
\node[below=5pt] at (\xRtwo,0) {$X_{R,2}$};


\draw[countedblue]
    (\xLtwo,\ystart)
    --
    ({\xLtwo+\dx},\tprop);

\draw[countedblue]
    (\xRtwo,\ystart)
    --
    ({\xRtwo-\dx},\tprop);


\pgfmathsetmacro{\xendRedTwo}{
    \xRtwo+\dx
}

\pgfmathsetmacro{\ycutRedTwo}{
    \ystart
    +
    (\tprop-\ystart)
    *
    (\Aright-\xRtwo)
    /
    (\xendRedTwo-\xRtwo)
}

\pgfmathsetmacro{\xcutRedTwoLeft}{
    \xLtwo
    -
    \dx*(\ycutRedTwo-\ystart)/
    (\tprop-\ystart)
}

\draw[countedredseg]
    (\xLtwo,\ystart)
    --
    (\xcutRedTwoLeft,\ycutRedTwo);

\draw[uncountedred]
    (\xcutRedTwoLeft,\ycutRedTwo)
    --
    ({\xLtwo-\dx},\tprop);

\draw[countedredseg]
    (\xRtwo,\ystart)
    --
    (\Aright,\ycutRedTwo);

\draw[uncountedred]
    (\Aright,\ycutRedTwo)
    --
    (\xendRedTwo,\tprop);


\pgfmathsetmacro{\xr}{3+\HalfL}

\node[source] at (3,0) {};
\node[source] at (\xr,0) {};

\node[below=5pt] at (3,0) {$X_{L,3}$};
\node[below=5pt] at (\xr,0) {$X_{R,3}$};


\pgfmathsetmacro{\xendBlueThree}{
    \xr-\dx
}

\pgfmathsetmacro{\ycutBlueThree}{
    \ystart
    +
    (\tprop-\ystart)
    *
    (\Aright-\xr)
    /
    (\xendBlueThree-\xr)
}

\pgfmathsetmacro{\xcutBlueThreeLeft}{
    3
    +
    \dx*(\ycutBlueThree-\ystart)/
    (\tprop-\ystart)
}

\draw[uncountedblueseg]
    (3,\ystart)
    --
    (\xcutBlueThreeLeft,\ycutBlueThree);

\draw[countedblue]
    (\xcutBlueThreeLeft,\ycutBlueThree)
    --
    ({3+\dx},\tprop);

\draw[uncountedblueseg]
    (\xr,\ystart)
    --
    (\Aright,\ycutBlueThree);

\draw[countedblue]
    (\Aright,\ycutBlueThree)
    --
    (\xendBlueThree,\tprop);


\draw[uncountedred]
    (3,\ystart)
    --
    ({3-\dx},\tprop);

\draw[uncountedred]
    (\xr,\ystart)
    --
    ({\xr+\dx},\tprop);

\end{tikzpicture}%
}


\caption{
Schematic illustration of the quasiparticle picture for
the entanglement entropy between a subsystem $A$ and its
complement $\bar{A}$.
(a) Conventional quasiparticle picture for weakly
entangled initial states, where entangled quasiparticle
pairs are emitted from the same position.
(b) Antipodal quasiparticle picture for crosscap initial
states, where the two members of each entangled pair
originate from positions separated by half the system
size. This difference is illustrated by the relative
shift of the blue and red arrows.
}
\label{fig:crossbos:particles-n-antipodal-particles}

\end{figure}
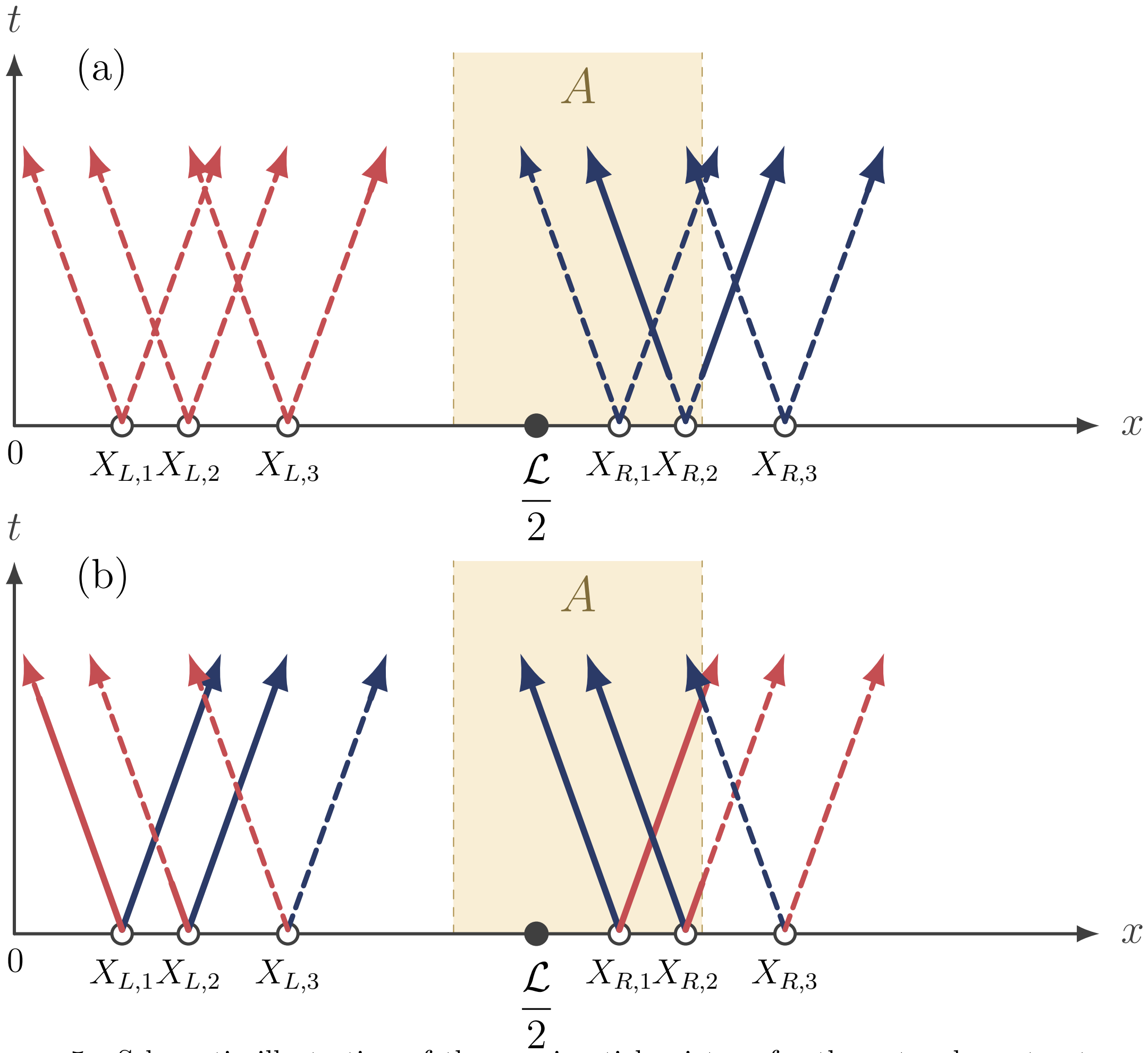

To understand the observed entanglement dynamics, we begin by recalling
the conventional quasiparticle picture of entanglement spreading
\cite{calabrese2005evolution,alba2017entanglement,alba2018entanglement} (generalized to finite systems in Refs. \cite{modak2020entanglement,Lagnese_2022}).
This provides an effective description of entanglement growth in the
ballistic scaling limit, where $t,\ell,\mathcal{L}\to\infty$ with
$t/\ell$ and $\ell/\mathcal{L}$ kept fixed.

For quenches from weakly entangled initial states with short-range
correlations, the initial state can be regarded as a source of
entangled quasiparticle pairs, which are created at the same spatial
position and subsequently propagate ballistically through the system.
As illustrated in the left panel of
Fig.~\ref{fig:crossbos:particles-n-antipodal-particles}, the two
members of each pair move with opposite velocities while preserving
their mutual entanglement. The entanglement entropy of a subsystem
$A$ is then obtained by counting the pairs whose members are
shared between $A$ and its complement $\bar{A}$, weighted by the
entanglement contribution carried by each pair
\cite{calabrese2005evolution,alba2017entanglement}.

We now extend the conventional quasiparticle picture to quenches from bosonic crosscap states, whose characteristic feature is the presence of long-range antipodal correlations. The corresponding quasiparticle
dynamics is illustrated in the right panel of Figs.~\ref{fig:crossbos:boson_crosscap_entanglement_dynamics_qpp} and bottom panel of Fig.~\ref{fig:crossbos:particles-n-antipodal-particles}.
The bosonic crosscap state~\eqref{eq:crossbos:bosonic_crosscap_momentum_squeezed} is a Gaussian squeezed state with the characteristic $(k,-k)$ pair structure of integrable initial states \cite{piroli2017integrable}, analogous to the fermionic construction of Ref.~\cite{chalas2025entanglementevolutionentangledmultipodal}.
Its momentum occupation function is
\begin{equation}
n_k=\langle b_k^\dagger b_k\rangle
=\frac{\gamma^2}{1-\gamma^2},
\end{equation}
which is independent of momentum and is conserved throughout the evolution.

To describe the entanglement dynamics, we combine the quasiparticle ansatz for bosonic systems \cite{alba2017entanglement} with the antipodal quasiparticle picture introduced for fermionic crosscap quenches \cite{chalas2024quenchdynamicsentanglementcrosscap}.
In the strongly massive regime, the entanglement contribution of each quasiparticle pair is accurately approximated by that of a two-mode squeezed state in the $b_j$ basis. The initial antipodal pairing therefore determines the spatial structure of the entanglement, while the quasiparticle trajectories are governed by the full harmonic-chain dispersion relation through
the group velocities $v(k)$.
We thus assume that each entangled pair consists of quasiparticles originating from antipodal positions, separated by half the system size, and propagating ballistically in opposite directions with velocities $\pm v(k)$. The entanglement entropy is then obtained by counting the pairs shared between $A$ and its complement $\bar{A}$, weighted by their entanglement contribution.
This construction is illustrated on the ring in the right panel of Fig.~\ref{fig:crossbos:boson_crosscap_entanglement_dynamics_qpp} and in the unfolded representation shown in the bottom panel of Fig.~\ref{fig:crossbos:particles-n-antipodal-particles}.
The resulting quasiparticle expression is
\begin{equation}
    \label{eq:crossbos:crosscap-boson-qpp}
    S_A(t)=\int_{-\pi}^{\pi}\frac{\mathrm dk}{2\pi}s_b(\gamma)\left[\ell-
    \max\left(0,\ell-\left|2|v(k)|\tau_k-\frac{\mathcal{L}}{2}\right|\right)\right],\quad \tau_k=t\, {\rm mod} (\mathcal{L}/(2|v(k)|)),
\end{equation}
where the term in square brackets is the antipodal counting function, which we discuss below. 
The expression is written for $\ell\leq\mathcal L/2$; for larger subsystems, the entanglement entropy follows from the purity relation $S_A(t)=S_{\bar A}(t)$.
The quasiparticle entanglement contribution is
\[
s_b(\gamma)=
-\log(1-\gamma^2)
-\frac{\gamma^2}{1-\gamma^2}\log(\gamma^2),
\]
which follows from the bosonic entropy function
\[
s_b=(1+n_k)\log(1+n_k)-n_k\log n_k,
\qquad
n_k=\frac{\gamma^2}{1-\gamma^2}.
\]

To understand the origin of Eq.~\eqref{eq:crossbos:crosscap-boson-qpp}, we recall the antipodal quasiparticle picture introduced for fermionic crosscap quenches in Ref.~\cite{chalas2024quenchdynamicsentanglementcrosscap}.
While quasiparticle pairs are emitted from the same position in quenches from weakly entangled states, the two members of each entangled pair in a crosscap state originate from antipodal positions, separated by half the system size, $\mathcal{L}/2$.
This distinction is illustrated in Fig.~\ref{fig:crossbos:particles-n-antipodal-particles}.
In the conventional picture, shown in the top panel, two independent entangled quasiparticle pairs are emitted from two antipodal positions, represented in red and blue.
The crosscap picture, shown in the bottom panel, can be obtained schematically by exchanging one member of each pair, thereby connecting quasiparticles originating from opposite points of the ring.
The resulting red and blue pairs are independently entangled, with each quasiparticle correlated only with its antipodal partner of the same color.
The two members of each pair subsequently propagate ballistically in opposite directions with velocities $\pm v(k)$.
Since the quasiparticles move on a finite ring, their relative positions evolve periodically.
Introducing the mode-dependent periodic time $\tau_k=t\mod(L/|v(k)|)$, the relative separation between initially antipodal quasiparticles is
\begin{equation}
\label{eq:crossbos:sec3:crosscap-particles-distance}
r(k,t)=
\left|
\frac{\mathcal{L}}{2}-2|v(k)|\tau_k
\right|.
\end{equation}
The entanglement entropy is determined by the number of pairs whose members lie on opposite sides of the bipartition between $A$ and $\bar{A}$.
For a subsystem of length $\ell$, this geometric counting leads to
\begin{equation}
\label{eq:crossbos:sec3:crosscap-entropy-counting}
x(k,t)=
\ell-
\max\left[
0,
\ell-\left|2|v(k)|\tau_k-\frac{\mathcal{L}}{2}\right|
\right].
\end{equation}
The counting function $x(k,t)$ therefore encodes the time-dependent number of antipodally entangled pairs shared between the subsystem and its complement.
In particular, it explains the initial plateau of the entanglement entropy, followed by its decrease and subsequent oscillations as the quasiparticles repeatedly propagate around the ring.

Eq.~\eqref{eq:crossbos:crosscap-boson-qpp} provides an excellent description of the exact numerical results shown in Fig.~\ref{fig:crossbos:boson_crosscap_entanglement_dynamics_qpp}. 
The agreement is already very good for relatively small systems at weak squeezing.
As the squeezing parameter $\gamma$ increases, however, larger system sizes are required to observe the scaling behavior predicted by the quasiparticle picture, indicating that finite-size corrections become more pronounced as the initial entanglement increases.
Within the quasiparticle description, the roles of the squeezing parameter and the harmonic-chain Hamiltonian are clearly separated: $\gamma$ determines the entanglement contribution $s_b(\gamma)$ carried by each pair, whereas the Hamiltonian parameters enter through the dispersion relation and the quasiparticle velocities $v(k)$.
In particular, changing $\gamma$ modifies the magnitude of the entanglement entropy without affecting the quasiparticle trajectories.

This separation is also consistent with the ab initio analysis of bosonic Gaussian states in Ref.~\cite{Yamashika_2025}.
The dynamical part of the multidimensional stationary-phase approximation has the same structure as in the fermionic case
\cite{chalas2024quenchdynamicsentanglementcrosscap,chalas2025entanglementevolutionentangledmultipodal},
leading to the same geometric counting function.
The difference between bosonic and fermionic crosscap quenches is therefore encoded in the entanglement contribution of each quasiparticle pair, rather than in the structure of their propagation.

\begin{figure}[t]
\centering

\definecolor{qpblue}{HTML}{2B3A67}
\definecolor{qpred}{HTML}{C44E52}
\definecolor{axisgray}{HTML}{3F3F3F}
\definecolor{regionA}{HTML}{E9C46A}

\begin{tikzpicture}[
    >=Latex,
    line cap=round,
    line join=round
]

\def\Lsys{12}
\def\HalfL{6}
\def\tmax{4.5}
\def\tprop{3.4}
\def\ystart{0.05}
\def\dx{1.2}

\def\Aoneleft{3.8}
\def\Aoneright{5.1}

\def\Atwoleft{6.9}
\def\Atworight{8.2}

\tikzset{
    axis/.style={
        ->,
        line width=1.1pt,
        axisgray
    },
    countedblue/.style={
        ->,
        qpblue,
        line width=2.2pt
    },
    countedblueseg/.style={
        qpblue,
        line width=2.2pt
    },
    countedred/.style={
        ->,
        qpred,
        line width=2.2pt
    },
    countedredseg/.style={
        qpred,
        line width=2.2pt
    },
    uncountedblue/.style={
        ->,
        qpblue,
        dashed,
        dash pattern=on 5pt off 3pt,
        line width=1.8pt
    },
    uncountedblueseg/.style={
        qpblue,
        dashed,
        dash pattern=on 5pt off 3pt,
        line width=1.8pt
    },
    uncountedred/.style={
        ->,
        qpred,
        dashed,
        dash pattern=on 5pt off 3pt,
        line width=1.8pt
    },
    uncountedredseg/.style={
        qpred,
        dashed,
        dash pattern=on 5pt off 3pt,
        line width=1.8pt
    },
    source/.style={
        circle,
        draw=axisgray,
        fill=white,
        line width=1.1pt,
        minimum size=7pt,
        inner sep=0pt
    },
    midpoint/.style={
        circle,
        fill=axisgray,
        draw=axisgray,
        minimum size=8pt,
        inner sep=0pt
    }
}

\fill[regionA!28]
    (\Aoneleft,0) rectangle (\Aoneright,\tmax);

\draw[regionA!75!black,dashed,thin]
    (\Aoneleft,0) -- (\Aoneleft,\tmax);

\draw[regionA!75!black,dashed,thin]
    (\Aoneright,0) -- (\Aoneright,\tmax);

\node[
    font=\large,
    text=regionA!55!black
]
at ({(\Aoneleft+\Aoneright)/2},4.08)
{$A_1$};

\fill[regionA!28]
    (\Atwoleft,0) rectangle (\Atworight,\tmax);

\draw[regionA!75!black,dashed,thin]
    (\Atwoleft,0) -- (\Atwoleft,\tmax);

\draw[regionA!75!black,dashed,thin]
    (\Atworight,0) -- (\Atworight,\tmax);

\node[
    font=\large,
    text=regionA!55!black
]
at ({(\Atwoleft+\Atworight)/2},4.08)
{$A_2$};

\draw[
    <->,
    line width=1pt,
    axisgray
]
    (\Aoneright,3.72) -- (\Atwoleft,3.72);

\node[
    fill=white,
    inner sep=2pt
]
at ({(\Aoneright+\Atwoleft)/2},3.72)
{$d$};

\draw[axis]
    (-0.3,0) -- (\Lsys+0.8,0)
    node[right=3pt] {$x$};

\draw[axis]
    (-0.3,0) -- (-0.3,\tmax)
    node[above=3pt] {$t$};

\node[below left=2pt] at (0,0) {$0$};

\node[midpoint] at (\HalfL,0) {};
\node[below=6pt] at (\HalfL,0) {$\dfrac{\mathcal{L}}{2}$};

\pgfmathsetmacro{\xL}{1}
\pgfmathsetmacro{\xR}{1+\HalfL}

\node[source] at (\xL,0) {};
\node[source] at (\xR,0) {};

\node[below=5pt] at (\xL,0) {$X_{L,1}$};
\node[below=5pt] at (\xR,0) {$X_{R,1}$};

\pgfmathsetmacro{\xendR}{\xR-\dx}

\pgfmathsetmacro{\ycutBlueOne}{
    \ystart
    +
    (\tprop-\ystart)
    *
    (\Atwoleft-\xR)
    /
    (\xendR-\xR)
}

\draw[uncountedblue]
    (\xR,\ystart)
    --
    (\xendR,\tprop);

\pgfmathsetmacro{\xcutBlueOneL}{
    \xL
    +
    \dx*(\ycutBlueOne-\ystart)/(\tprop-\ystart)
}

\draw[countedblueseg]
    (\xL,\ystart)
    --
    (\xcutBlueOneL,\ycutBlueOne);

\draw[uncountedblue]
    (\xcutBlueOneL,\ycutBlueOne)
    --
    ({\xL+\dx},\tprop);

\draw[uncountedred]
    (\xL,\ystart)
    --
    ({\xL-\dx},\tprop);

\draw[uncountedred]
    (\xR,\ystart)
    --
    ({\xR+\dx},\tprop);

\pgfmathsetmacro{\xL}{2}
\pgfmathsetmacro{\xR}{2+\HalfL}

\node[source] at (\xL,0) {};
\node[source] at (\xR,0) {};

\node[below=5pt] at (\xL,0) {$X_{L,2}$};
\node[below=5pt] at (\xR,0) {$X_{R,2}$};

\draw[uncountedblue]
    (\xL,\ystart)
    --
    ({\xL+\dx},\tprop);

\draw[uncountedblue]
    (\xR,\ystart)
    --
    ({\xR-\dx},\tprop);

\draw[uncountedred]
    (\xL,\ystart)
    --
    ({\xL-\dx},\tprop);

\draw[uncountedred]
    (\xR,\ystart)
    --
    ({\xR+\dx},\tprop);

\pgfmathsetmacro{\xL}{3}
\pgfmathsetmacro{\xR}{3+\HalfL}

\node[source] at (\xL,0) {};
\node[source] at (\xR,0) {};

\node[below=5pt] at (\xL,0) {$X_{L,3}$};
\node[below=5pt] at (\xR,0) {$X_{R,3}$};

\pgfmathsetmacro{\xendR}{\xR-\dx}

\pgfmathsetmacro{\ycutBlueThree}{
    \ystart
    +
    (\tprop-\ystart)
    *
    (\Atworight-\xR)
    /
    (\xendR-\xR)
}

\draw[uncountedblueseg]
    (\xR,\ystart)
    --
    (\Atworight,\ycutBlueThree);

\draw[countedblue]
    (\Atworight,\ycutBlueThree)
    --
    (\xendR,\tprop);

\pgfmathsetmacro{\xcutBlueThreeL}{
    \xL
    +
    \dx*(\ycutBlueThree-\ystart)/(\tprop-\ystart)
}

\draw[uncountedblueseg]
    (\xL,\ystart)
    --
    (\xcutBlueThreeL,\ycutBlueThree);

\draw[countedblue]
    (\xcutBlueThreeL,\ycutBlueThree)
    --
    ({\xL+\dx},\tprop);

\draw[uncountedred]
    (\xL,\ystart)
    --
    ({\xL-\dx},\tprop);

\draw[uncountedred]
    (\xR,\ystart)
    --
    ({\xR+\dx},\tprop);

\end{tikzpicture}

\caption{
Schematic illustration of the antipodal quasiparticle picture for the correlations between two disjoint subsystems $A_1$ and $A_2$, as quantified by the mutual information $I_{A_1:A_2}(t)$ and logarithmic negativity $\mathcal{E}_{A_1:A_2}(t)$. Quasiparticles of the same color form entangled pairs, initially separated by half the system size, and propagate in opposite directions. Solid segments indicate configurations in which the two members of an entangled pair lie in $A_1$ and $A_2$, respectively, and therefore contribute to their correlations. Dashed segments represent configurations that do not contribute. The antipodal emission points are denoted by $X_{L,j}$ and $X_{R,j}$.
}
\label{fig:crossbos:disjoint_region_qpp}

\end{figure}
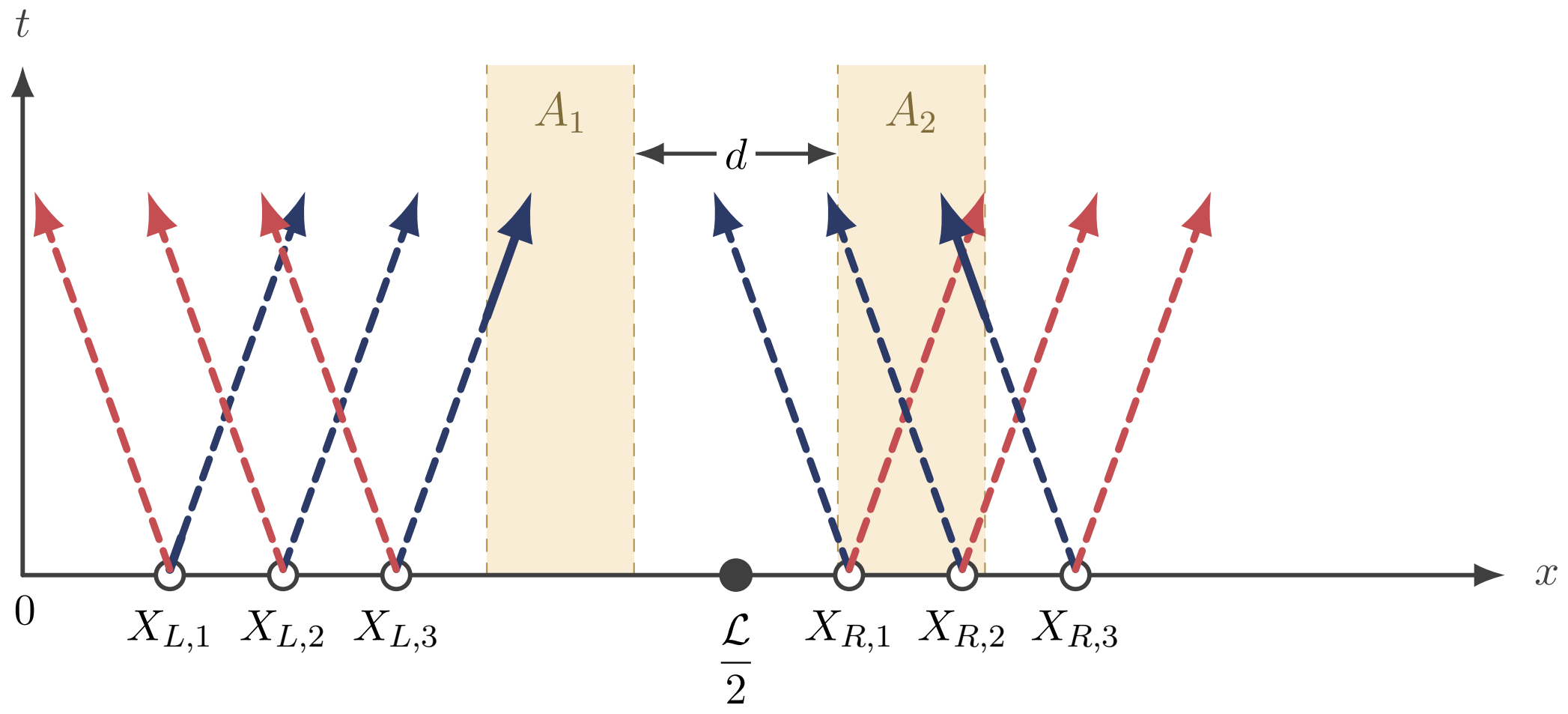

Finally, we recall that the squeezed bosonic crosscap states introduced in
Eq.~\eqref{eq:crossbos:bosonic_crosscap_momentum_squeezed}
closely resemble the crosscap states of free-boson field theory
\cite{ishibashi1988crosscap,blumenhagen2012introduction},
whose quench dynamics has recently been investigated in
Refs.~\cite{wei2025crosscapquenchesentanglementevolution,bai2025spatially}.
Despite the differences between the lattice and continuum constructions, the same antipodal quasiparticle mechanism emerges, explaining in particular why the entanglement entropy does not exceed its initial value.
This suggests that the unconventional entanglement dynamics of crosscap quenches is a robust consequence of their antipodal correlation structure, shared by a broad class of integrable systems.

\subsection{ Mutual information and logarithmic negativity out of equilibrium}
\label{sec4:crossbos:mutinfo_logneg_measures}

Having characterized the entanglement entropy dynamics, we now investigate the spreading of correlations between two disjoint intervals $A_1$ and $A_2$, each of length $\ell$ and separated by a distance $d$, using the mutual information and logarithmic negativity \cite{alba2019quantum}.
We distinguish three configurations according to their initial antipodal overlap: fully antipodal intervals, previously studied in fermionic crosscap quenches \cite{chalas2024quenchdynamicsentanglementcrosscap}; partially overlapping intervals; and intervals with no antipodal overlap.
As we shall show, these configurations exhibit qualitatively different dynamics, all captured by a unified antipodal quasiparticle picture.

\subsubsection{Quasiparticle picture for mutual information and negativity}
\label{subsec:crossbos:qpp_of_mutinfo_logneg}

The quasiparticle picture of mutual information and logarithmic negativity
is based on counting entangled quasiparticle pairs whose members belong
to two distinct subsystems \cite{coser2014entanglement,alba2019quantum,alba2019scrambling}.
For bosonic crosscap quenches, we extend this approach by considering
pairs initially located at antipodal positions and subsequently propagating
with opposite velocities, as in the quasiparticle description of the
entanglement entropy developed above.
The correlations between $A_1$ and $A_2$ are then determined by the
number of pairs shared between the two intervals, weighted by their
contributions to the mutual information and logarithmic negativity.

To determine this number, we consider the relative separation $r(k,t)$
between the two members of a pair and the distance $\ell+d$ between
the left endpoints of $A_1$ and $A_2$.
Since the quasiparticles propagate on a ring of circumference
$\mathcal{L}$, we introduce the shortest distance on the ring,
\begin{equation}
D_{\mathcal{L}}(x)
=
\min\left(
[x]_{\mathcal{L}},
\mathcal{L}-[x]_{\mathcal{L}}
\right),
\label{eq:crossbos:periodic_distance}
\end{equation}
where $[x]_{\mathcal{L}}=x\bmod\mathcal{L}$ denotes the
representative of $x$ in $[0,\mathcal{L})$.
For a given separation $r(k,t)$, the two possible orientations
of a quasiparticle pair correspond to relative displacements
$\pm r(k,t)$.
The mismatch between these displacements and the relative position
of the intervals is therefore
\begin{equation}
J_{\pm}(k,t)
=
D_{\mathcal{L}}\left(\ell+d\pm r(k,t)\right).
\end{equation}
Each orientation contributes an overlap length
$\max[0,\ell-J_{\pm}(k,t)]$.
Summing the two contributions yields the geometric counting function
\begin{equation}
\label{eq:crossbos:disjoint-counting}
c(k,t)
=
\max\left[
0,\,
\ell-D_{\mathcal{L}}\left(\ell+d-r(k,t)\right)
\right]
+
\max\left[
0,\,
\ell-D_{\mathcal{L}}\left(\ell+d+r(k,t)\right)
\right].
\end{equation}
This expression applies to arbitrary separations between the two
intervals, encompassing fully antipodal, partially antipodal,
and initially uncorrelated configurations.

Following Refs.~\cite{alba2019quantum,alba2019scrambling},
the mutual information is obtained by weighting the shared pairs
with their von Neumann entropy contribution, whereas the logarithmic
negativity is related to one half of the R\'enyi-$1/2$ mutual information.
We thus obtain
\begin{align}
I_{A_1:A_2}^{\mathrm{QPP}}(t)
&=
\int_{-\pi}^{\pi}\frac{\mathrm{d}k}{2\pi}\,
s_k\,c(k,t),
\\[2mm]
\mathcal{E}_{A_1:A_2}^{\mathrm{QPP}}(t)
&=
\int_{-\pi}^{\pi}\frac{\mathrm{d}k}{2\pi}\,
\eta_k\,c(k,t),
\end{align}
where the quasiparticle contributions are
\begin{align}
s_k
&=
(n_k+1)\log(n_k+1)-n_k\log n_k,
\\
\eta_k
&=
-\log\left(
\sqrt{n_k+1}-\sqrt{n_k}
\right)
=
\operatorname{arcsinh}\sqrt{n_k}
=
\operatorname{arctanh}(\gamma).
\end{align}
Here $n_k=\gamma^2/(1-\gamma^2)$ is the conserved quasiparticle
occupation.
As for the entanglement entropy, the squeezing parameter $\gamma$
determines the correlation content of each pair, while the
dispersion relation governs its propagation through $r(k,t)$.

\begin{figure}
    \centering
    \includegraphics[width=0.95\linewidth]{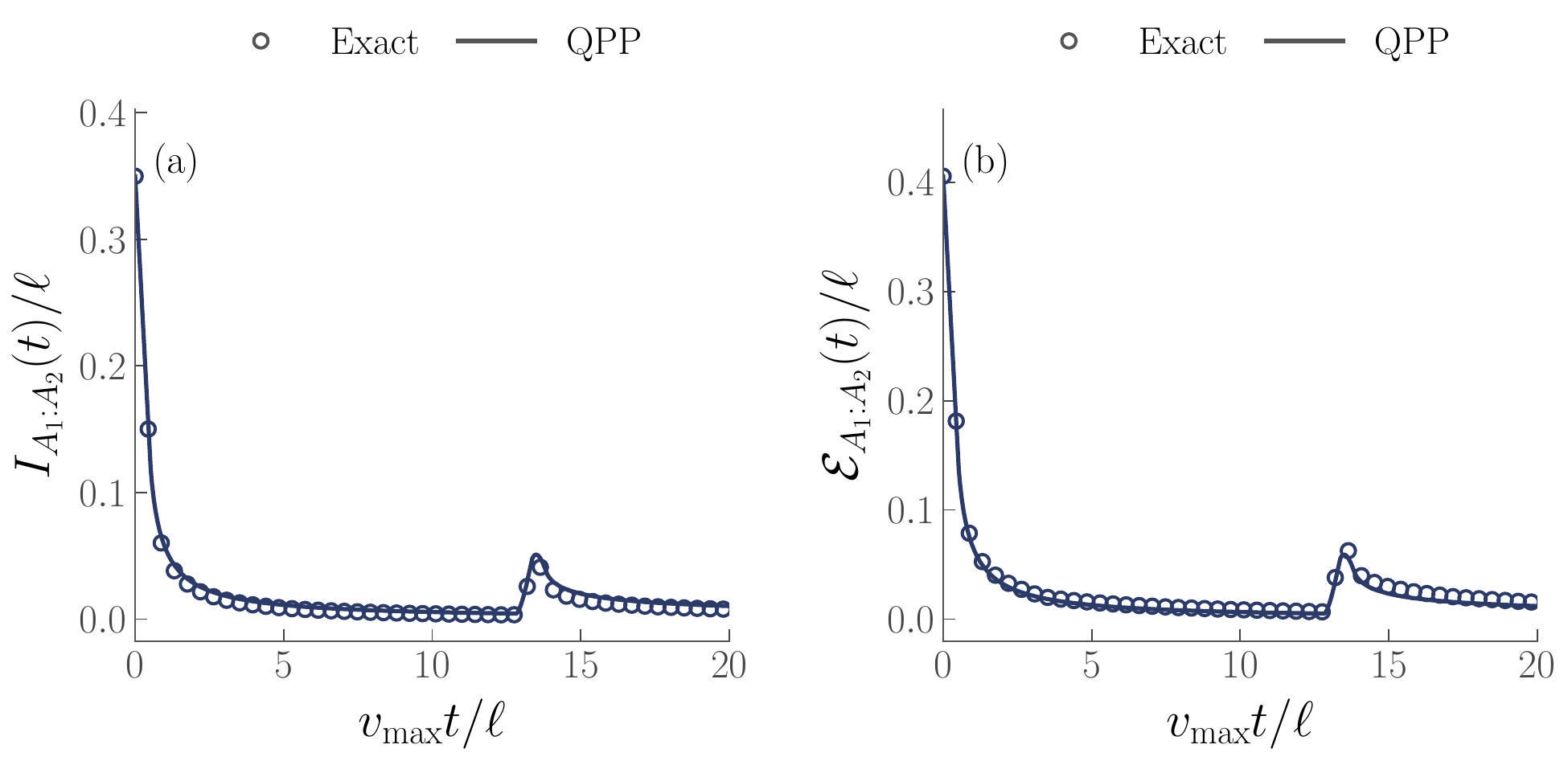}
    \caption{
Time evolution of the rescaled mutual information 
$I_{A_1:A_2}(t)/\ell$ (left) and logarithmic negativity 
$\mathcal{E}_{A_1:A_2}(t)/\ell$ (right) between two 
antipodal intervals of length $\ell=24$, separated by 
$d=\mathcal{L}/2-\ell$, in a periodic chain of length 
$\mathcal{L}=640$. The squeezing parameter is $\gamma=0.2$, 
and the harmonic-chain parameters are $\omega_0=8$ and 
$\kappa=m=1$. Both quantities are plotted as functions 
of the rescaled time $v_{\rm max}t/\ell$.
Open circles denote the exact covariance-matrix results, 
while solid lines represent the predictions of the 
antipodal quasiparticle picture, showing very good agreement.
}  \label{fig:crossbos:antipodal_regions}
\end{figure}

These equations provide a unified quasiparticle description of
the correlation dynamics for arbitrary interval separations.
In the following, we compare these predictions with exact
covariance-matrix calculations for the three geometrical configurations,
shown in
Figs.~\ref{fig:crossbos:antipodal_regions},
\ref{fig:crossbos:non_maximally_antipodal_regions},
and~\ref{fig:crossbos:non_overlaping_antipodes}.

\subsubsection{Correlation dynamics for different subsystem geometries}
\label{subsec:crossbos:correlation_geometries}

We now compare the predictions of the antipodal quasiparticle picture with the exact numerical results obtained from the time-evolved covariance matrices.
The mutual information is readily obtained by combining the entanglement entropies of $A_1$, $A_2$, and their union $A_1\cup A_2$, whereas the calculation of the logarithmic negativity requires a different procedure, detailed in Appendix~\ref{AppB}.
As anticipated, the dynamics of mutual information and logarithmic negativity depends strongly on the relative positions of the two intervals.
We discuss three representative configurations, corresponding to fully antipodal, partially antipodal, and initially uncorrelated intervals.

\paragraph{Antipodal intervals.}
We first consider two intervals $A_1$ and $A_2$ located at antipodal positions, corresponding to $d=\mathcal{L}/2-\ell$.
In this configuration, every site in $A_1$ is initially entangled with its antipodal partner in $A_2$, so that the correlations between the two regions are maximal.
Moreover, in the ideal antipodal-pair description, the union $A_1\cup A_2$ is disentangled from the rest of the system, and its reduced density matrix is pure.
This special property, which does not hold for generic interval separations, considerably simplifies the correlation structure and makes the dynamics resemble that following a conventional quench from a weakly entangled state.
The corresponding mutual information was previously investigated for fermionic crosscap quenches in Ref.~\cite{chalas2024quenchdynamicsentanglementcrosscap}, with related results obtained in field theory.

The time evolution of the mutual information $I_{A_1:A_2}(t)$ and logarithmic negativity $\mathcal{E}_{A_1:A_2}(t)$ is shown in Fig.~\ref{fig:crossbos:antipodal_regions}.
Both quantities start from their maximal values and initially decrease as the quasiparticles propagate in opposite directions, progressively reducing the number of entangled pairs shared between the two intervals.
At later times, the periodic geometry allows the quasiparticles to return to configurations in which their partners again occupy $A_1$ and $A_2$, giving rise to partial revivals.
Since different momentum modes propagate with different velocities, these revivals occur at different times, producing dephasing and
oscillations around the stationary time-averaged values discussed in Sec.~\ref{sec:TA}.
The numerical results are in excellent agreement with the quasiparticle predictions, confirming that the initial antipodal correlations and their subsequent ballistic propagation account for the observed dynamics.

\begin{figure}
    \centering
\includegraphics[width=0.85\linewidth]{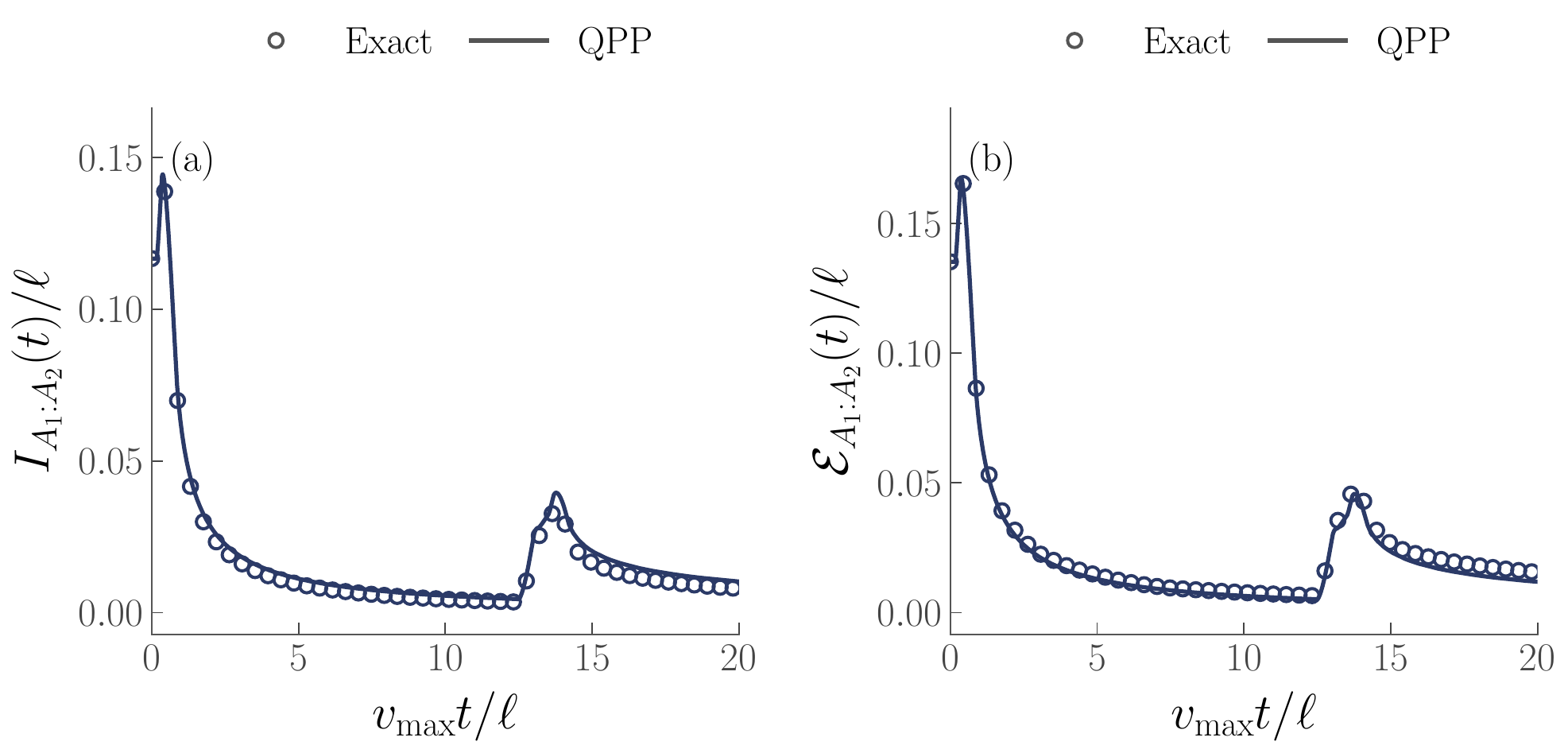}
      
\caption{
Time evolution of the rescaled mutual information 
$I_{A_1:A_2}(t)/\ell$ (left) and logarithmic negativity 
$\mathcal{E}_{A_1:A_2}(t)/\ell$ (right) between two partially 
antipodal intervals of length $\ell=48$, separated by 
$d=\mathcal{L}/2-\ell/3$, in a periodic chain of length 
$\mathcal{L}=1280$. The intervals have an initial 
antipodal overlap of $\ell/3$. The squeezing parameter 
is $\gamma=0.2$, and the harmonic-chain parameters are 
$\omega_0=8$ and $\kappa=m=1$. Both quantities are plotted 
as functions of the rescaled time $v_{\rm max}t/\ell$.
Open circles denote the exact covariance-matrix results, 
while solid lines represent the predictions of the 
antipodal quasiparticle picture, showing very good agreement.
}
    \label{fig:crossbos:non_maximally_antipodal_regions}
\end{figure}

\paragraph{Partially antipodal intervals.}
We next consider intervals whose antipodal images overlap only partially, so that a fraction of the initially entangled pairs is shared between $A_1$ and $A_2$.
Unlike the fully antipodal case, the union $A_1\cup A_2$ is generally entangled with its complement, and its reduced density matrix is mixed.
Nevertheless, the same quasiparticle counting function \eqref{eq:crossbos:disjoint-counting} describes the evolution of their mutual information and logarithmic negativity.

An example is shown in Fig.~\ref{fig:crossbos:non_maximally_antipodal_regions}, where the intervals have an initial antipodal overlap of $\ell/3$.
The dynamics exhibits a qualitatively different behavior from that of fully antipodal intervals.
In particular, an initial plateau can appear, resulting from the competition between quasiparticle pairs that cease to be shared between the two intervals and pairs that enter a configuration in which one member belongs to each region.
These two contributions can initially compensate each other, leaving the mutual information and logarithmic negativity approximately constant.

As the initial antipodal overlap is reduced, the balance between incoming and outgoing quasiparticle pairs changes, and the plateau can extend over a longer time interval before the correlations begin to increase.
The resulting dynamics therefore interpolates continuously between the initial decay characteristic of fully antipodal intervals and the correlation buildup observed when the two regions are initially uncorrelated.
Also in this case, the quasiparticle picture reproduces the numerical results very accurately.

\paragraph{Intervals with no antipodal overlap.}
Finally, we investigate configurations in which the two intervals share no antipodally entangled pairs at $t=0$.
In the ideal antipodal description, both the mutual information and logarithmic negativity therefore vanish initially.
However, correlations can subsequently develop as entangled quasiparticles propagate between the two regions.

\begin{figure}[t]
    \centering
    \includegraphics[width=0.92\linewidth]{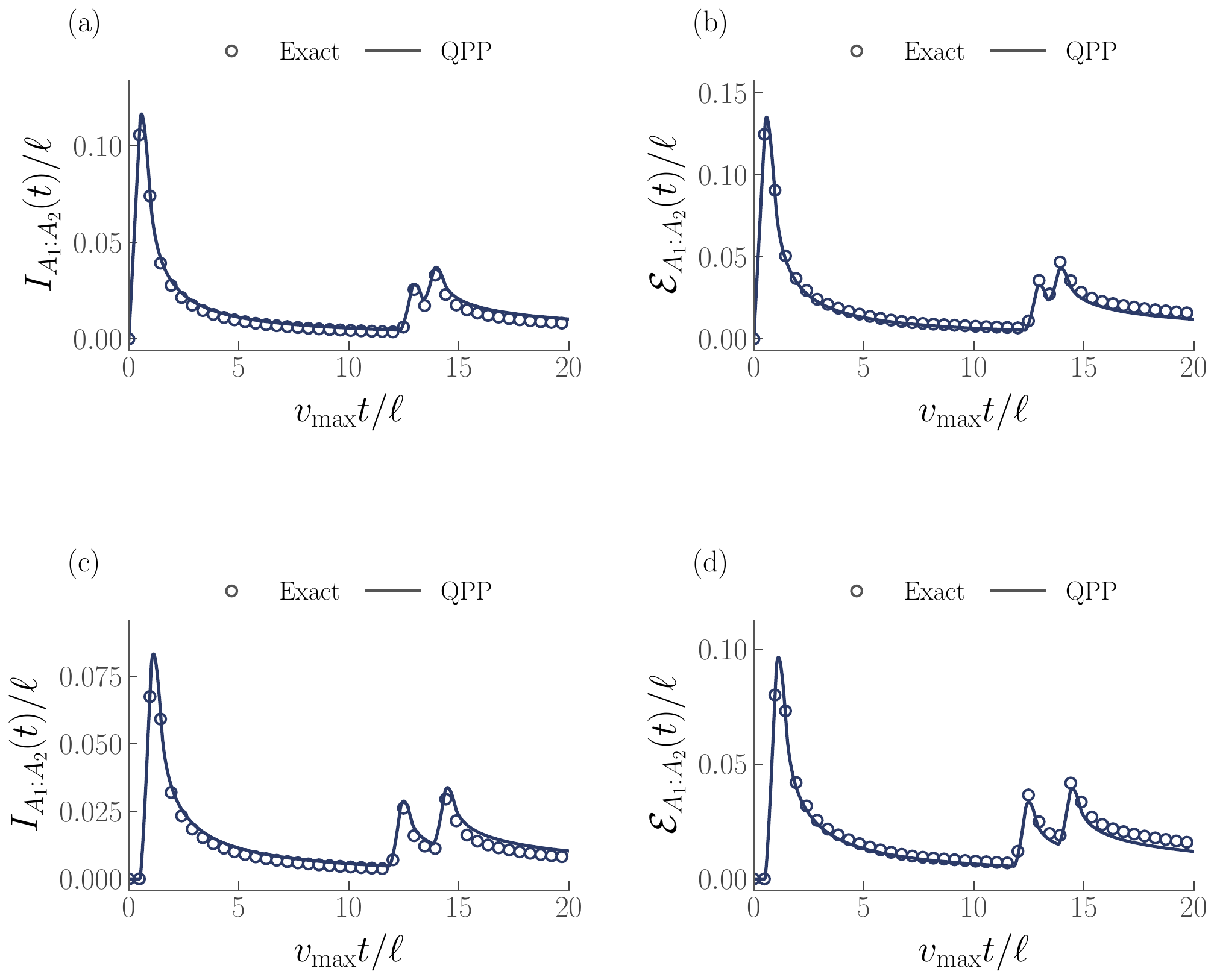}
    \caption{               Top: Dynamics of $I_{A_1:A_2}(t)/\ell$ and $\mathcal{E}(t)_{A_1:A_2}/\ell$ for $\gamma=0.2$, $\mathcal{L}=2L=1280$, $\ell=48$ and $d=\mathcal{L}/2$, with no initially shared antipodal pairs. The exact and quasiparticle picture results show very good match. Bottom: Dynamics of $I_{A_1:A_2}$ and $\mathcal{E}_{A_1:A_2}$ for the aforementioned parameters and $d=\mathcal{L}/2+\ell$, for which $A_2$ and the antipodal image of $A_1$ are separated by a gap of length $\ell$. The exact and quasiparticle picture results show very good match.
    The harmonic-chain parameters are  $\omega_0=8$ and $\kappa=m=1$. Both quantities are plotted  as functions of the rescaled time $v_{\rm max}t/\ell$.}
\label{fig:crossbos:non_overlaping_antipodes}
\end{figure}

Two distinct situations arise, depending on the separation $d$.
For $d=\mathcal{L}/2$, the antipodal image of $A_1$ is adjacent to $A_2$, so that the quasiparticles can immediately begin to establish correlations between the intervals.
Consequently, both the mutual information and logarithmic negativity increase from zero without an initial plateau, as shown in the upper panels of Fig.~\ref{fig:crossbos:non_overlaping_antipodes}.

By contrast, for $d>\mathcal{L}/2$, a finite gap separates $A_2$ from the antipodal image of $A_1$.
The quasiparticles must propagate across this gap before
they can be shared between the two intervals.
This produces an initial plateau at zero, whose duration increases with the separation, as illustrated in the lower panels of Fig.~\ref{fig:crossbos:non_overlaping_antipodes}.
Once the quasiparticles bridge the gap, correlations develop, reach a maximum, and subsequently decrease.
At later times, partial revivals and oscillations appear, similarly to the other geometrical configurations.
The quasiparticle predictions again agree remarkably well
with the exact numerical results.

These three configurations demonstrate how the same antipodal quasiparticle mechanism can produce qualitatively different correlation dynamics.
Depending on the initial geometry, mutual information and logarithmic negativity may decrease immediately, remain approximately constant for an initial period, or develop only after a finite delay.
The counting function \eqref{eq:crossbos:disjoint-counting}
captures all these behaviors within a unified framework, even when the reduced density matrix of $A_1\cup A_2$ is mixed.
In particular, the agreement between the quasiparticle predictions and the exact results shows that, in the strongly massive regime, the spreading of both total and quantum correlations is governed by the initial antipodal entanglement structure and the ballistic propagation of its quasiparticles.

\section{Time-averaged entanglement measures}
\label{sec:TA}

In this section, we investigate the time-averaged values of the entanglement entropy, mutual information, and logarithmic negativity.
As we shall see, these quantities admit simple analytical expressions within the antipodal quasiparticle picture, providing further insight into the role of the initial correlation structure.
For the time-average of each of these quantities we follow the general definition 
\begin{equation}
\label{eq:crossbos:time_avgd_entropy}
\bar{O}
=
\lim_{T\to\infty}
\frac{1}{T}\int_0^T \mathrm{d}t\,O(t).
\end{equation}

\subsection{Time-averaged entanglement entropy}

In a finite system, the entanglement entropy does not generally approach a stationary value but instead exhibits persistent oscillations and partial revivals associated with the repeated propagation of quasiparticles around the ring.
Its long-time behavior can therefore be conveniently characterized by the time average
\begin{equation}
\label{eq:crossbos:time_avgd_entropy}
\bar{S}_A
=
\lim_{T\to\infty}
\frac{1}{T}\int_0^T \mathrm{d}t\,S_A(t).
\end{equation}
Such time-averaged quantities provide a useful characterization of finite-size non-equilibrium dynamics \cite{ef-16,calabrese_2018_physica_A}.
Having established the validity of the quasiparticle picture for the dynamics of $S_A(t)$, we now investigate its long-time average.
To probe the analytical predictions numerically, we evaluate the corresponding time averages over a window comprising several quasiparticle revival periods. Specifically, we consider the interval $[T_{\rm fast},5T_{\rm fast}]$, where $T_{\rm fast}=\mathcal{L}/(2v_{\rm max})$, and perform the numerical integration.
We find very good agreement with the corresponding quasiparticle predictions.
We note that, at finite system sizes, the exact dynamics develops increasingly irregular oscillations at sufficiently late times, which are not captured by the quasiparticle picture. Our numerical investigations indicate that these oscillations are progressively suppressed upon increasing the system size, with their onset shifting towards later rescaled times. Moreover, finite-size deviations can become more pronounced for strongly squeezed initial states. These observations highlight the importance of the interplay between the thermodynamic and long-time limits when assessing the validity of the quasiparticle predictions.
Similar behavior is observed for the mutual information $I_{A_1:A_2}(t)$ and logarithmic negativity $\mathcal{E}_{A_1:A_2}(t)$.

\begin{figure}
    \centering
\includegraphics[width=0.65\linewidth]{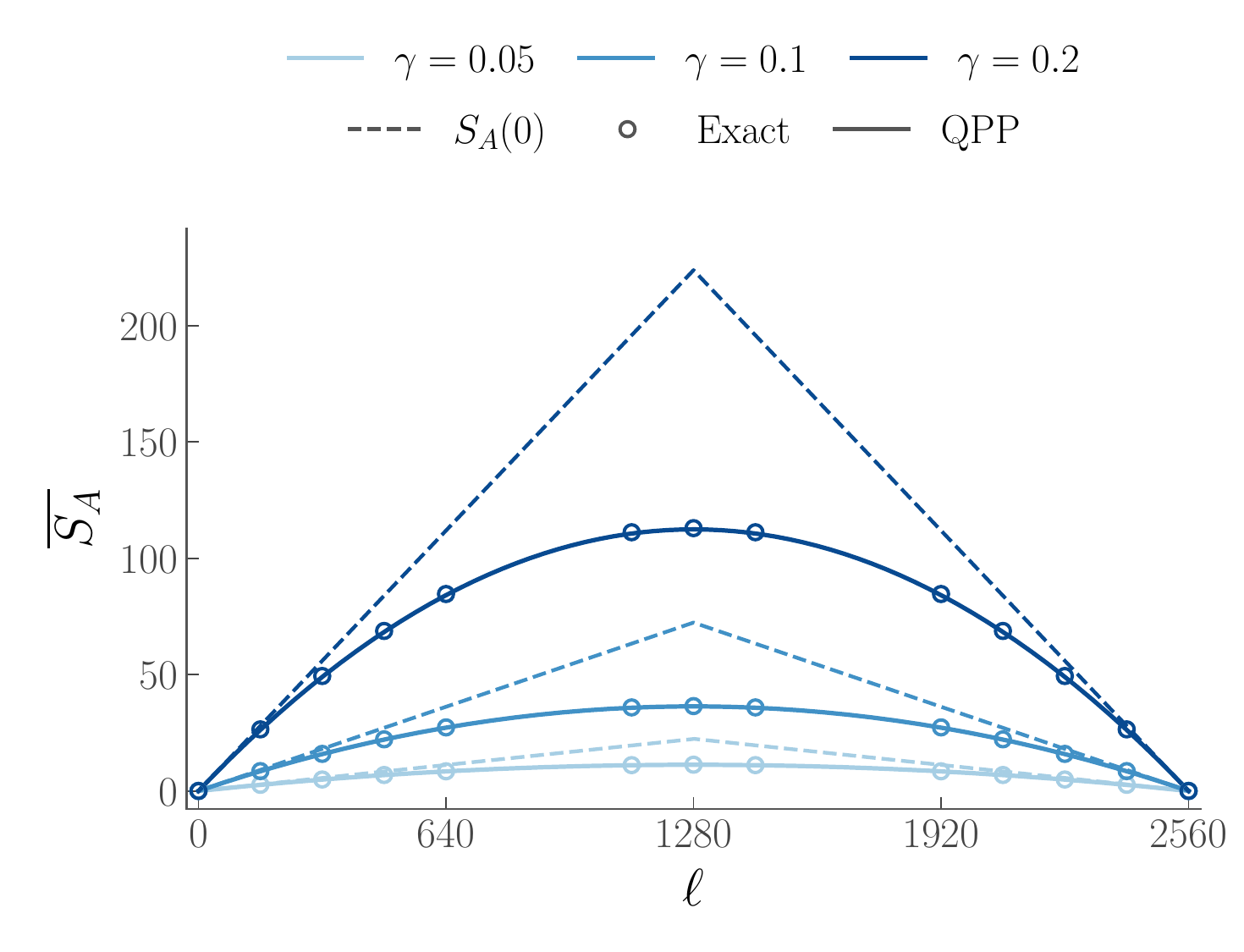}
    \caption{Time-averaged entanglement entropy $\overline{S_A}$ as a 
function of subsystem size $\ell$ for a periodic chain 
of length $\mathcal{L}=2560$, with squeezing parameters 
$\gamma=0.05,\,0.1,\,0.2$ and harmonic-chain parameters 
$\omega_0=8$ and $\kappa=m=1$.
Open circles denote the exact covariance-matrix results, 
solid lines represent the quasiparticle-picture predictions, 
and dashed lines show the initial entanglement entropy.
Time averages are evaluated over $[T_{\rm fast},5T_{\rm fast}]$, 
where $T_{\rm fast}=\mathcal{L}/(2v_{\rm max})$ is the 
period of the fastest quasiparticle pairs. Numerical 
time averages are obtained using the trapezoidal rule 
with 31 equally spaced time points, while the 
quasiparticle predictions are integrated analytically.}
    \label{fig:crossbos:time_avgd_entropy}
\end{figure}

The obtained numerical results, shown in Fig.~\ref{fig:crossbos:time_avgd_entropy}, reveal a characteristic parabolic dependence on the subsystem size $\ell$, closely resembling the behavior previously found for fermionic crosscap quenches \cite{chalas2024quenchdynamicsentanglementcrosscap}.
This similarity is naturally explained within the antipodal quasiparticle picture, since the geometric counting function entering Eq.~\eqref{eq:crossbos:crosscap-boson-qpp} is the same in the bosonic and fermionic cases.
The only difference lies in the entanglement contribution carried by each pair, which is given by $s_b(\gamma)$ for bosons, rather than the  fermionic contribution $\log 2$ of the maximally entangled crosscap state.

Indeed, performing the long-time average of the quasiparticle counting function and subsequently integrating over momentum, we obtain
\begin{equation}
\label{eq:crossbos:time_avged_qpp}
\bar{S}_A^{\mathrm{QPP}}
=
\frac{\ell(\mathcal{L}-\ell)}{\mathcal{L}}
s_b(\gamma).
\end{equation}
The resulting parabolic profile is entirely determined by the geometry of the bipartition, while its overall amplitude is controlled by the squeezing parameter.
Remarkably, the dependence on the quasiparticle velocities disappears upon time averaging, so that the result is independent of the detailed dispersion relation within the quasiparticle approximation.

The analytical prediction is shown by solid lines in Fig.~\ref{fig:crossbos:time_avgd_entropy} and agrees remarkably well with the exact numerical results in the strongly massive regime.
As $\gamma$ approaches unity, deviations become more pronounced at finite system sizes, consistently with the finite-size effects already observed in the real-time entanglement dynamics.

\subsection{Time-averaged  mutual information and logarithmic negativity}
\label{subsec:crossbos:time_avg_mutinfo_logneg}

We now turn to the time-averaged correlations between two disjoint intervals $A_1$ and $A_2$. As for the entanglement entropy, their long-time behavior can be understood within the antipodal quasiparticle picture, which yields particularly simple analytical expressions.

We first consider the mutual information, whose time average is defined as
\begin{equation}
\label{eq:crossbos:time_avgd_mutinfo}
\bar{I}^{QPP}_{A_1:A_2}
=
\lim_{T\to\infty}
\frac{1}{T}\int_0^T \mathrm{d}t\,
I^{QPP}_{A_1:A_2}(t)
=
2s_b(\gamma)\frac{\ell^2}{\mathcal{L}}.
\end{equation}
The second equality follows from the long-time average of the quasiparticle counting function and admits a simple geometric interpretation. Over long times, the relative positions of the entangled quasiparticles effectively explore the entire ring, so that the average number of pairs shared between $A_1$ and $A_2$ is proportional to the product of their lengths, divided by the total system size. Since each shared pair contributes $2s_b(\gamma)$ to the mutual information, we recover Eq.~\eqref{eq:crossbos:time_avgd_mutinfo}.
For intervals of unequal lengths $\ell_1$ and $\ell_2$, the factor $\ell^2$ is replaced by $\ell_1\ell_2$.

The same reasoning applies to the logarithmic negativity, with the only difference being the contribution carried by each entangled quasiparticle pair. We obtain
\begin{equation}
\label{eq:crossbos:time_avgd_logneg}
\bar{\mathcal{E}}^{QPP}_{A_1:A_2}
=
\lim_{T\to\infty}
\frac{1}{T}\int_0^T \mathrm{d}t\,
\mathcal{E}^{QPP}_{A_1:A_2}(t)
=
2\operatorname{arctanh}(\gamma)
\frac{\ell^2}{\mathcal{L}}.
\end{equation}
Again, the result generalizes to intervals of unequal lengths through the replacement $\ell^2\to\ell_1\ell_2$.

An important consequence of these expressions is that the long-time averages are independent of the separation $d$ between the two intervals, in sharp contrast with their initial correlations, which depend sensitively on their relative antipodal geometry.
Within the quasiparticle picture, this independence reflects the fact that the relative positions of the entangled quasiparticles become effectively uniformly distributed around the ring upon time averaging, washing out the dependence on the initial relative positions of the intervals.
The resulting time-averaged correlations depend only on the subsystem sizes and the squeezing parameter $\gamma$, rather than on their spatial arrangement.

\begin{figure}
    \centering   \includegraphics[width=0.95\linewidth]{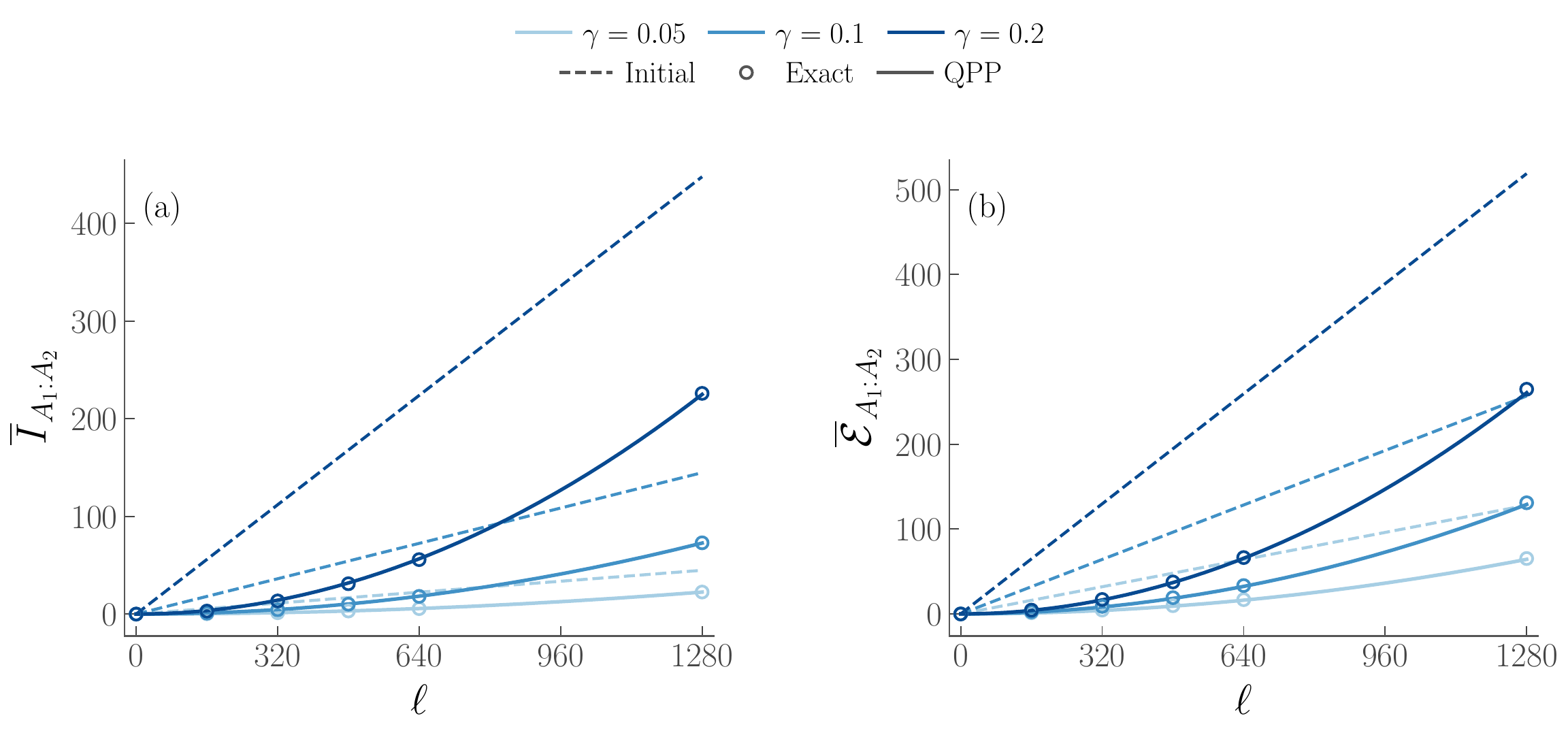}
    \caption{Time-averaged mutual information $\bar{I}_{A_1:A_2}$ 
(left) and logarithmic negativity $\bar{\mathcal{E}}_{A_1:A_2}$ 
(right) as functions of the subsystem size $\ell$ for two 
antipodal intervals separated by $d=\mathcal{L}/2-\ell$ 
in a periodic chain of length $\mathcal{L}=2560$.
The squeezing parameters are $\gamma=0.05,\,0.1,\,0.2$, 
and the harmonic-chain parameters are $\omega_0=8$ 
and $\kappa=m=1$.
Open circles denote the exact covariance-matrix results, 
solid lines represent the quasiparticle-picture predictions, 
and dashed lines show the corresponding initial-state values.
Time averages are evaluated over $[T_{\rm fast},5T_{\rm fast}]$, 
where $T_{\rm fast}=\mathcal{L}/(2v_{\rm max})$.
Numerical time averages are obtained using the trapezoidal 
rule with 31 equally spaced time points, while the 
quasiparticle predictions are integrated analytically.
    }\label{fig:crossbos:time_avged_mutinfo_logneg}
\end{figure}

For intervals of equal length, both time-averaged quantities exhibit a parabolic dependence on $\ell$, as predicted by the analytical expressions. Unlike the time-averaged entanglement entropy, whose parabolic profile opens downward, the mutual information and logarithmic negativity display upward-opening parabolas, reflecting their proportionality to $\ell^2$.
These predictions are compared with the exact numerical results in Fig.~\ref{fig:crossbos:time_avged_mutinfo_logneg}, where we consider the initially antipodal configuration (the numerical time averages are computed using the same procedure as that employed for the entanglement entropy).
The agreement is very good, with residual finite-size deviations that become less pronounced for larger systems.
Although the numerical comparison focuses on antipodal intervals, the quasiparticle expressions predict the same time-averaged values for arbitrary separations $d$.

\section{Conclusions and outlook}
\label{sec4:crossbos:conclusions}

In this work, we have investigated the entanglement dynamics following quantum quenches from bosonic crosscap states, extending the study of highly entangled initial states to systems with an unbounded local Hilbert space. We have introduced a family of Gaussian squeezed states characterized by long-range antipodal correlations and analyzed their evolution in the harmonic chain. A distinctive feature of the bosonic construction is that the spatial entanglement structure depends on the choice of local degrees of freedom. While the states consist of independent antipodally entangled pairs in the $b_j$ basis, these modes are generally nonlocal combinations of the physical canonical variables. In the strongly massive regime, however, this transformation becomes approximately local, and the physical entanglement approaches the simple antipodal pair-counting description. Unlike their fermionic counterparts, bosonic crosscap states can support arbitrarily large entanglement as the squeezing parameter approaches unity.

We have shown that the dynamics of these states is accurately described by an antipodal quasiparticle picture, extending the framework developed for fermionic and field-theoretical crosscap quenches~\cite{chalas2024quenchdynamicsentanglementcrosscap,bai2025spatially,chen2025exact}. The essential ingredients are quasiparticle pairs initially located at antipodal positions and subsequently propagating with opposite velocities. Their entanglement content is determined by the bosonic occupation function~\cite{alba2017entanglement}, while their trajectories follow from the harmonic-chain dispersion relation. This separation between entanglement content and quasiparticle propagation leads to analytical predictions that agree remarkably well with exact covariance-matrix calculations. In particular, the entanglement entropy initially remains at its volume-law value before decreasing and exhibiting partial revivals, despite the absence of an upper bound on the entanglement supported by bosonic degrees of freedom. We also find that the agreement with the quasiparticle picture becomes more sensitive to finite-size effects as the squeezing parameter increases.

Going beyond the entanglement entropy of a single interval, we have investigated the dynamics of mutual information and logarithmic negativity between disjoint subsystems. By combining the appropriate bosonic quasiparticle weights~\cite{alba2019quantum,alba2019scrambling} with a geometrical counting function that incorporates the initial antipodal separation, we have obtained a unified description of their evolution for arbitrary interval positions. Depending on the initial geometry, correlations may decrease immediately, remain approximately constant over a finite time interval, or develop only after an initial period in which the two regions are uncorrelated. Remarkably, the same quasiparticle construction accounts for all these qualitatively different behaviors, including the subsequent oscillations and partial revivals. This extends previous investigations of exactly antipodal intervals to configurations in which the union of the two subsystems is initially in a mixed state, demonstrating that the antipodal quasiparticle picture remains effective in substantially more general geometries.

The quasiparticle description also provides simple analytical expressions for the long-time averages of all the entanglement measures considered. The time-averaged entanglement entropy exhibits a parabolic dependence on the subsystem length, proportional to $\ell(\mathcal{L}-\ell)/\mathcal{L}$, whereas the time-averaged mutual information and logarithmic negativity between two intervals are proportional to the product of their lengths divided by the system size. In particular, the latter become independent of the relative separation between the intervals, despite the strong geometrical dependence of their initial values and time evolution. These results highlight how the long-time redistribution of entangled quasiparticle pairs washes out the memory of their initial spatial arrangement at the level of time-averaged correlations, while their entanglement content continues to be encoded in the squeezing parameter.

Our results suggest several directions for further investigation. A first natural question concerns the extension beyond the strongly massive regime, where the distinction between the physical spatial bipartition and that defined by the $b_j$ modes becomes increasingly important. Understanding how the definition of bosonic crosscap states and the antipodal quasiparticle picture must be generalized in this regime, and whether a more comprehensive framework can account for the nonlocal structure of the initial correlations, remain important open challenges.
It would also be interesting to explore more general squeezed initial states, for example with momentum-dependent squeezing amplitudes, in which different quasiparticle modes carry different amounts of entanglement.

Another promising direction is the construction of bosonic analogues of entangled multipodal states~\cite{chalas2025entanglementevolutionentangledmultipodal}, involving correlations between more than two spatially separated regions. More generally, one could consider initial states combining short-range and antipodal entanglement, thereby introducing competing quasiparticle contributions with different spatial structures and propagation patterns. Such states could give rise to richer entanglement dynamics and provide a useful setting for investigating the interplay between different mechanisms of correlation spreading. Finally, extending these ideas to interacting integrable bosonic systems (such as the Lieb-Liniger model \cite{LiebLiniger1963_Part1}) would be particularly interesting. Although the Gaussian description would no longer apply, it would be worth investigating whether the initial long-range entanglement can still be incorporated into an appropriately generalized quasiparticle picture, and to what extent the unusual correlation dynamics found here survives the presence of interactions.

\subsection*{Acknowledgments}
We thank Colin Rylands for fruitful discussions and work on related topics. KC and PC acknowledge support from the ERC Advanced Grant MOSE, No. 101199196. KC acknowledges the hospitality of the University of Crete where this work was initiated. \\
\textbf{AI statement}:
ChatGPT 5.6 has been used for text polishing and proofreading of parts of the manuscript, including suggestions for improving clarity and grammar. The authors reviewed and verified all generated content and remain fully responsible for the accuracy, interpretation, and presentation of the results.

\appendix 

\section{Time-dependent correlation matrices}
\label{AppA}

In this appendix we report the time-dependent correlation matrix \eqref{eq:crossbos:sec2:bosonic-crosscap-corrmatr-eq} following the quench from the bosonic crosscap state. 
Since the initial state is Gaussian and the
post-quench Hamiltonian is quadratic, the evolved state
remains Gaussian and is completely characterized by its
time-dependent covariance matrix. 
The initial-state normal and anomalous correlations of the bosonic modes are
\begin{equation}
\langle b_k^\dagger b_q\rangle
=\frac{\gamma^2}{1-\gamma^2}\delta_{k,q},
\qquad
\langle b_k b_q\rangle
=\frac{\gamma e^{ikL}}{1-\gamma^2}\delta_{k,-q}.
\end{equation}
Under the harmonic-chain evolution, the normal correlations
remain unchanged, whereas the anomalous correlations acquire
a time-dependent phase,
\begin{equation}
\langle b_k(t)b_q(t)\rangle
=\frac{\gamma e^{ikL-2i\epsilon(k)t}}
{1-\gamma^2}\delta_{k,-q}.
\end{equation}
Using the relation between the momentum-space bosonic
operators and the canonical variables in Eq.~(2.10),
we obtain the following exact expressions for the
time-dependent covariance-matrix elements:
\begin{align}
Q_{xy}(t)
&=
\frac{1}{2m\mathcal L(1-\gamma^2)}
\sum_k\frac{e^{ik(x-y)}}{\epsilon(k)}
\left[
1+\gamma^2+
2\gamma e^{ikL}\cos(2\epsilon(k)t)
\right],
\\
P_{xy}(t)
&=
\frac{m}{2\mathcal L(1-\gamma^2)}
\sum_k e^{ik(x-y)}\epsilon(k)
\left[
1+\gamma^2-
2\gamma e^{ikL}\cos(2\epsilon(k)t)
\right],
\\
R_{xy}(t)
&=
-\frac{\gamma}{\mathcal L(1-\gamma^2)}
\sum_k e^{ik(x-y+L)}
\sin(2\epsilon(k)t).
\end{align}
Here $\mathcal L=2L$ is the total number of sites and
$e^{ikL}=(-1)^n$ for the allowed momenta
$k=2\pi n/\mathcal L$.
These expressions hold for arbitrary parameters of the
harmonic chain and explicitly encode the evolution of
the initially antipodal correlations.
Restricting the covariance matrix to the sites of a
subsystem then allows us to compute the entanglement
entropy and, for disjoint intervals, the mutual
information and logarithmic negativity.

\section{Negativity for a bosonic Gaussian state}
\label{AppB}

The Gaussian formalism also allows us to compute the logarithmic
negativity between two disjoint subsystems $A_1$ and $A_2$
\cite{coser2014entanglement,neg_harm_chain_eisert_2002}.
To this end, we consider their union $A=A_1\cup A_2$,
containing $N_A=|A_1|+|A_2|$ sites, and restrict the
time-dependent covariance matrix to $A$,
\begin{equation}
C_A(t)=
\begin{pmatrix}
Q_A(t) & R_A(t)\\
R_A^T(t) & P_A(t)
\end{pmatrix}.
\end{equation}
For bosonic Gaussian states, partial transposition with
respect to $A_2$ is equivalent to reversing the sign of
the momentum operators associated with the sites in $A_2$,
while leaving all position operators unchanged.
We therefore introduce the diagonal matrix
\begin{equation}
T_{A_2}=\operatorname{diag}(\sigma_1,\ldots,\sigma_{N_A}),
\qquad
\sigma_j=
\begin{cases}
+1, & j\in A_1,\\
-1, & j\in A_2,
\end{cases}
\end{equation}
and the corresponding transformation
\begin{equation}
\mathcal{T}_{A_2}=
\begin{pmatrix}
I_{N_A} & 0\\
0 & T_{A_2}
\end{pmatrix}.
\end{equation}
The covariance matrix associated with the partially
transposed reduced density matrix is then
\begin{equation}
\label{eq:crossbos:partial_transposed_covariance}
C_A^{T_2}(t)
=\mathcal{T}_{A_2}C_A(t)\mathcal{T}_{A_2}=
\begin{pmatrix}
Q_A(t) & R_A(t)T_{A_2}\\
T_{A_2}R_A^T(t) & T_{A_2}P_A(t)T_{A_2}
\end{pmatrix}.
\end{equation}
We next consider the eigenvalues of
$i\Omega_A C_A^{T_2}(t)$, where
\begin{equation}
\Omega_A=
\begin{pmatrix}
0&I_{N_A}\\
-I_{N_A}&0
\end{pmatrix}.
\end{equation}
They occur in pairs
$\{\pm\widetilde{\nu}_j(t)\}_{j=1}^{N_A}$,
with $\widetilde{\nu}_j(t)>0$.
The logarithmic negativity can be expressed directly
in terms of these eigenvalues as
\begin{equation}
\label{eq:crossbos:logneg_covariance}
\mathcal{E}_{A_1:A_2}(t)
=
\sum_{j=1}^{N_A}
\max\left\{
0,-\log\left[2\widetilde{\nu}_j(t)\right]
\right\}.
\end{equation}
Thus, only the symplectic eigenvalues satisfying
$\widetilde{\nu}_j(t)<1/2$ contribute to the
logarithmic negativity.
This procedure is exact for any bosonic Gaussian state
and allows us to obtain the time-dependent logarithmic
negativity directly from the covariance matrices
$Q(t)$, $P(t)$, and $R(t)$ derived above.

\bibliographystyle{ytphys}
\bibliography{mybib-thesis}

@article{mestyan2025crosscapstatestunableentanglement,
doi = {10.1088/1751-8121/ade380},
url = {https://doi.org/10.1088/1751-8121/ade380},
year = {2025},
publisher = {IOP Publishing},
volume = {58},
number = {26},
pages = {265001},
author = {Mestyán, Márton and Pozsgay, Balázs},
title = {Crosscap states with tunable entanglement as exact eigenstates of local spin chain {H}amiltonians},
journal = {J. Phys. A}}

@Article{chalas2024quenchdynamicsentanglementcrosscap,
	title={{Quench dynamics of entanglement from crosscap states}},
	author={Konstantinos Chalas and Pasquale Calabrese and Colin Rylands},
	journal={SciPost Phys.},
	volume={19},
	pages={132},
	year={2025},
	publisher={SciPost},
	doi={10.21468/SciPostPhys.19.5.132},
	url={https://scipost.org/10.21468/SciPostPhys.19.5.132},
}

@article{wei2025crosscapquenchesentanglementevolution,
  title   = {Crosscap Quenches and Entanglement Evolution},
  author  = {Wei, Zixia and Yoneta, Yasushi},
  journal = {JHEP},
  volume  = {05},
  number  = {5},
  pages   = {230},
  year    = {2026},
  doi     = {10.1007/JHEP05(2026)230},
  url     = {https://doi.org/10.1007/JHEP05(2026)230}
}

@article{bai2025spatially,
  title   = {Spatially Structured Entanglement from Nonequilibrium Thermal Pure States},
  author  = {Bai, Chen and Tan, Mao Tian and Lapierre, Bastien and Ryu, Shinsei},
  journal = {Phys. Rev. B},
  volume  = {113},
  pages   = {064311},
  year    = {2026},
  doi     = {10.1103/sg51-1c1s},
  url     = {https://doi.org/10.1103/sg51-1c1s}
}

@article{chen2025exact,
  title   = {Exact Quench Dynamics from Thermal Pure Quantum States},
  author  = {Chen, Hui-Huang},
  journal = {Phys. Rev. B},
  volume  = {114},
  pages   = {L020302},
  year    = {2026},
  doi     = {10.1103/899k-yxpj},
  url     = {https://doi.org/10.1103/899k-yxpj}
}

@article{elben2020,
  title = {Mixed-State Entanglement from Local Randomized Measurements},
  author = {Elben, Andreas and Kueng, Richard and Huang, Hsin-Yuan (Robert) and van Bijnen, Rick and Kokail, Christian and Dalmonte, Marcello and Calabrese, Pasquale and Kraus, Barbara and Preskill, John and Zoller, Peter and Vermersch, Beno{\^{\i}}t},
  journal = {Phys. Rev. Lett.},
  volume = {125},
  issue = {20},
  pages = {200501},
  numpages = {6},
  year = {2020},
  publisher = {American Physical Society},
  doi = {10.1103/PhysRevLett.125.200501},
  url = {https://link.aps.org/doi/10.1103/PhysRevLett.125.200501}
}

@article{rottoli2024entanglement,
   title={Entanglement {H}amiltonians and the quasiparticle picture},
   volume={111},
   ISSN={2469-9969},
   url={http://dx.doi.org/10.1103/PhysRevB.111.L140302},
   DOI={10.1103/physrevb.111.l140302},
   number={14},
    pages={L140302},
   journal={Phys. Rev. B},
   publisher={American Physical Society (APS)},
   author={Rottoli, Federico and Rylands, Colin and Calabrese, Pasquale},
   year={2025}}

@article{caetano2022crosscap,
   title={Crosscap States in Integrable Field Theories and Spin Chains},
   volume={187},
   ISSN={1572-9613},
   url={http://dx.doi.org/10.1007/s10955-022-02914-6},
   DOI={10.1007/s10955-022-02914-6},
   number={3},
    pages={30},
   journal={J. Stat. Phys.},
   publisher={Springer Science and Business Media LLC},
   author={Caetano, João and Komatsu, Shota},
   year={2022} }

@article{he2023integrable,
   title={{Integrable crosscap states: from spin chains to 1D Bose gas}},
   ISSN={1029-8479},
   url={http://dx.doi.org/10.1007/JHEP08(2023)079},
   DOI={10.1007/jhep08(2023)079},
   volume={08},
pages={079},
   journal={JHEP},
   publisher={Springer Science and Business Media LLC},
   author={He, Miao and Jiang, Yunfeng},
   year={2023}}

@article{gombor2022integrables2,
    author = "Gombor, Tamas",
    title = "{Integrable crosscaps in classical sigma models}",
    primaryClass = "hep-th",
    doi = "10.1007/JHEP03(2023)146",
    journal = "JHEP",
    volume = "03",
    pages = "146",
    year = "2023"
}

@article{zhang2024crosscap,
  title = {Crosscap states and duality of {I}sing field theory in two dimensions},
  author = {Zhang, Yueshui and Wu, Ying-Hai and Wang, Lei and Tu, Hong-Hao},
  journal = {Phys. Rev. B},
  volume = {113},
  issue = {6},
  pages = {L060412},
  numpages = {7},
  year = {2026},
  publisher = {American Physical Society},
  doi = {10.1103/41qh-vws4},
  url = {https://link.aps.org/doi/10.1103/41qh-vws4}
}

@article{tan2024extracting,
  title = {Extracting the {L}uttinger Parameter from a Single Wave Function},
  author = {Tan, Bi-Yang and Zhang, Yueshui and Zhang, Hua-Chen and Tang, Wei and Wang, Lei and Tu, Hong-Hao and Wu, Ying-Hai},
  journal = {Phys. Rev. Lett.},
  volume = {134},
  issue = {7},
  pages = {076501},
  numpages = {7},
  year = {2025},
  publisher = {American Physical Society},
  doi = {10.1103/PhysRevLett.134.076501},
  url = {https://link.aps.org/doi/10.1103/PhysRevLett.134.076501}
}

@article{Caceffo_2023,
   title={Negative tripartite mutual information after quantum quenches in integrable systems},
   volume={108},
   ISSN={2469-9969},
   url={http://dx.doi.org/10.1103/PhysRevB.108.134434},
   DOI={10.1103/physrevb.108.134434},
   number={13},
   journal={Phys. Rev. B},
    pages={134434},
   publisher={American Physical Society (APS)},
   author={Caceffo, Fabio and Alba, Vincenzo},
   year={2023} }

@article{rath2023entnaglement,
   title={Entanglement Barrier and its Symmetry Resolution: Theory and Experimental Observation},
   volume={4},
   ISSN={2691-3399},
   url={http://dx.doi.org/10.1103/PRXQuantum.4.010318},
   DOI={10.1103/prxquantum.4.010318},
   pages={010318},
   journal={PRX Quantum},
   publisher={American Physical Society (APS)},
   author={Rath, Aniket and Vitale, Vittorio and Murciano, Sara and Votto, Matteo and Dubail, Jérôme and Kueng, Richard and Branciard, Cyril and Calabrese, Pasquale and Vermersch, Benoît},
   year={2023}}

@article{sierra_exotic_correlation_spread_2022,
   title={Exotic correlation spread in free-fermionic states with initial patterns},
   volume={105},
   ISSN={2469-9969},
   url={http://dx.doi.org/10.1103/PhysRevB.105.214306},
    pages={214306},
   DOI={10.1103/physrevb.105.214306},
   number={21},
   journal={Phys. Rev. B},
   publisher={American Physical Society (APS)},
   author={Singha Roy, Sudipto and Ramírez, Giovanni and Santalla, Silvia N. and Sierra, Germán and Rodríguez-Laguna, Javier},
   year={2022}}

@InProceedings{sierra2018_book_breakingarealawrainbow,
  author = {Ram{\'i}rez, Giovanni
            and Rodr{\'i}guez-Laguna, Javier
            and Sierra, Germ{\'a}n},
  editor = {Ferraz, Alvaro
            and Gupta, Kumar S.
            and Semenoff, Gordon Walter
            and Sodano, Pasquale},
  title = {Breaking the Area Law: The Rainbow State},
  booktitle = {\href{https://doi.org/10.1007/978-3-030-35473-2}{Strongly Coupled Field Theories for Condensed Matter and Quantum Information Theory}},
  year = {2020},
  publisher = {Springer International Publishing},
  address = {Cham},
  pages = {395--405},
  isbn = {978-3-030-35473-2}
}

@article{ge-16,
  author = {Gogolin, C. and Eisert, J.},
  title = {Equilibration, thermalisation, and the emergence of statistical mechanics in closed quantum systems},
  journal = {Rep. Prog. Phys.},
  volume = {79},
  pages = {056001},
  year = {2016},
  doi = {10.1088/0034-4885/79/5/056001}
}

@article{cem-16,
  author = {Calabrese, P. and Essler, F. H. L. and Mussardo, G.},
  title = {Introduction to quantum integrability in out of equilibrium systems},
  journal = {J. Stat. Mech.},
  pages = {064001},
  year = {2016},
  doi = {10.1088/1742-5468/2016/06/064001}
}

@article{ef-16,
  author = {Essler, F. H. L. and Fagotti, M.},
  title = {Quench dynamics and relaxation in isolated integrable quantum spin chains},
  journal = {J. Stat. Mech.},
  year = {2016},
  pages = {064002},
  doi = {10.1088/1742-5468/2016/06/064002}
}

@article{SREE17_vitale_sree_det,
  author = {Neven, A. and Carrasco, J. and Vitale, V. and Kokail, C. and Elben, A. and Dalmonte, M. and Calabrese, P. and Zoller, P. and Vermersch, B. and Kueng, R. and Kraus, B.},
  title = {Symmetry-resolved entanglement detection using partial transpose moments},
  journal = {npj Quantum Info.},
  volume = {7},
  pages = {152},
  number={152},
  year = {2021},
  doi = {https://doi.org/10.1038/s41534-021-00487-y}
}

@article{vidal_werner_2002,
  title = {Computable measure of entanglement},
  author = {Vidal, G. and Werner, R. F.},
  journal = {Phys. Rev. A},
  volume = {65},
  issue = {3},
  pages = {032314},
  numpages = {11},
  year = {2002},
  publisher = {American Physical Society},
  doi = {10.1103/PhysRevA.65.032314},
  url = {https://link.aps.org/doi/10.1103/PhysRevA.65.032314}
}

@article{ivanov_2025_scar_PRL,
  title = {Volume-Entangled Exact Scar States in the {PXP} and Related Models in Any Dimension},
  author = {Ivanov, Andrew N. and Motrunich, Olexei I.},
  journal = {Phys. Rev. Lett.},
  volume = {134},
  issue = {5},
  pages = {050403},
  numpages = {6},
  year = {2025},
  publisher = {American Physical Society},
  doi = {10.1103/PhysRevLett.134.050403},
  url = {https://link.aps.org/doi/10.1103/PhysRevLett.134.050403}
}

@article{yoneta_eap_PhysRevLett.133.170404,
  title = {Exact Thermal Eigenstates of Nonintegrable Spin Chains at Infinite Temperature},
  author = {Chiba, Yuuya and Yoneta, Yasushi},
  journal = {Phys. Rev. Lett.},
  volume = {133},
  issue = {17},
  pages = {170404},
  numpages = {6},
  year = {2024},
  publisher = {American Physical Society},
  doi = {10.1103/PhysRevLett.133.170404},
  url = {https://link.aps.org/doi/10.1103/PhysRevLett.133.170404}
}

@article{yoneta_eap_PhysRevResearch.6.L042062,
  title = {Thermal pure states for systems with antiunitary symmetries and their tensor network representations},
  author = {Yoneta, Yasushi},
  journal = {Phys. Rev. Res.},
  volume = {6},
  issue = {4},
  pages = {L042062},
  numpages = {7},
  year = {2024},
  publisher = {American Physical Society},
  doi = {10.1103/PhysRevResearch.6.L042062},
  url = {https://link.aps.org/doi/10.1103/PhysRevResearch.6.L042062}
}

@article{polkovnikov2011nonequilibirum,
  title = {Colloquium: Nonequilibrium dynamics of closed interacting quantum systems},
  author = {Polkovnikov, Anatoli and Sengupta, Krishnendu and Silva, Alessandro and Vengalattore, Mukund},
  journal = {Rev. Mod. Phys.},
  volume = {83},
  issue = {3},
  pages = {863},
  numpages = {0},
  year = {2011},
  publisher = {American Physical Society},
  doi = {10.1103/RevModPhys.83.863},
  url = {https://link.aps.org/doi/10.1103/RevModPhys.83.863}
}

@article{ce-13,
  title = {Time Evolution of Local Observables After Quenching to an Integrable Model},
  author = {Caux, Jean-S{\'e}bastien and Essler, Fabian H. L.},
  journal = {Phys. Rev. Lett.},
  volume = {110},
  issue = {25},
  pages = {257203},
  numpages = {5},
  year = {2013},
  doi = {10.1103/PhysRevLett.110.257203},
  url = {https://link.aps.org/doi/10.1103/PhysRevLett.110.257203}
}

@article{amico2008entanglement,
  title = {Entanglement in many-body systems},
  author = {Amico, Luigi and Fazio, Rosario and Osterloh, Andreas and Vedral, Vlatko},
  journal = {Rev. Mod. Phys.},
  volume = {80},
  issue = {2},
  pages = {517},
  numpages = {0},
  year = {2008},
  publisher = {American Physical Society},
  doi = {10.1103/RevModPhys.80.517},
  url = {https://link.aps.org/doi/10.1103/RevModPhys.80.517}
}

@article{bertini2022growth,
  title = {Growth of {R}\'enyi Entropies in Interacting Integrable Models and the Breakdown of the Quasiparticle Picture},
  author = {Bertini, Bruno and Klobas, Katja and Alba, Vincenzo and Lagnese, Gianluca and Calabrese, Pasquale},
  journal = {Phys. Rev. X},
  volume = {12},
  issue = {3},
  pages = {031016},
  numpages = {20},
  year = {2022},
 
  publisher = {American Physical Society},
  doi = {10.1103/PhysRevX.12.031016},
  url = {https://link.aps.org/doi/10.1103/PhysRevX.12.031016}
}

@article{calabrese2005evolution,
   title={Evolution of entanglement entropy in one-dimensional systems},
   ISSN={1742-5468},
   url={http://dx.doi.org/10.1088/1742-5468/2005/04/P04010},
   DOI={10.1088/1742-5468/2005/04/p04010},
   number={04},
   journal={J. Stat. Mech.},
   publisher={IOP Publishing},
   author={Calabrese, Pasquale and Cardy, John},
   year={2005},
    pages={P04010} }

@article{alba2017entanglement,
   title={Entanglement and thermodynamics after a quantum quench in integrable systems},
   volume={114},
   ISSN={1091-6490},
   url={http://dx.doi.org/10.1073/pnas.1703516114},
   DOI={10.1073/pnas.1703516114},
   number={30},
   journal={PNAS},
   publisher={Proceedings of the National Academy of Sciences},
   author={Alba, Vincenzo and Calabrese, Pasquale},
   year={2017},
 pages={7947} }

@article{coser2014entanglement,
   title={Entanglement negativity after a global quantum quench},

   ISSN={1742-5468},
   url={http://dx.doi.org/10.1088/1742-5468/2014/12/P12017},
   DOI={10.1088/1742-5468/2014/12/p12017},
   number={12},
   journal={J. Stat. Mech.},
   publisher={IOP Publishing},
   author={Coser, Andrea and Tonni, Erik and Calabrese, Pasquale},
   year={2014},
   pages={P12017} }

@article{alba2019quantum,
   title={Quantum information dynamics in multipartite integrable systems},
   volume={126},
   ISSN={1286-4854},
   url={http://dx.doi.org/10.1209/0295-5075/126/60001},
   DOI={10.1209/0295-5075/126/60001},
   number={6},
   journal={EPL},
   publisher={IOP Publishing},
   author={Alba, Vincenzo and Calabrese, Pasquale},
   year={2019},
    pages={60001} }

@article{alba2019scrambling,
  title = {Quantum information scrambling after a quantum quench},
  author = {Alba, Vincenzo and Calabrese, Pasquale},
  journal = {Phys. Rev. B},
  volume = {100},
  issue = {11},
  pages = {115150},
  numpages = {7},
  year = {2019},
  publisher = {American Physical Society},
  doi = {10.1103/PhysRevB.100.115150},
  url = {https://link.aps.org/doi/10.1103/PhysRevB.100.115150}
}

@article{modak2020entanglement,
   title={Entanglement revivals as a probe of scrambling in finite quantum systems},
   ISSN={1742-5468},
   url={http://dx.doi.org/10.1088/1742-5468/aba9d9},
   DOI={10.1088/1742-5468/aba9d9},
   number={8},
   journal={J. Stat. Mech.},
   publisher={IOP Publishing},
   author={Modak, Ranjan and Alba, Vincenzo and Calabrese, Pasquale},
   year={2020},
    pages={083110} }

@article{ishibashi1988crosscap,
    author = "Ishibashi, Nobuyuki",
    title = {The Boundary and Crosscap States in Conformal Field Theories},
    doi = "10.1142/S0217732389000320",
    journal = "Mod. Phys. Lett. A",
    volume = "4",
    pages = "251",
    year = "1989"
}

@article{chen2027,
      title={Scrambling {Mpemba} Effect}, 
      author={Hui-Huang Chen},
      year={2026},
      eprint={2611.37135},
      archivePrefix={arXiv},
      primaryClass={quant-ph}
}

@article{piroli2017integrable,
   title={What is an integrable quench?},
   volume={925},
   ISSN={0550-3213},
   url={http://dx.doi.org/10.1016/j.nuclphysb.2017.10.012},
   DOI={10.1016/j.nuclphysb.2017.10.012},
   journal={Nucl. Phys. B},
   publisher={Elsevier BV},
   author={Piroli, Lorenzo and Pozsgay, Balazs and Vernier, Eric},
   year={2017},
    pages={362} }

@article{Lagnese_2022,
doi = {10.1088/1751-8121/ac646b},
url = {https://dx.doi.org/10.1088/1751-8121/ac646b},
year = {2022},

publisher = {IOP Publishing},
volume = {55},
number = {21},
pages = {214003},
author = {Gianluca Lagnese and Pasquale Calabrese and Lorenzo Piroli},
title = {Entanglement dynamics of thermofield double states in integrable models},
journal = {J. Phys. A}
}

@article{Weedbrook,
  title = {Gaussian quantum information},
  author = {Weedbrook, Christian and Pirandola, Stefano and Garc{\'{\i}}a-Patr{\'o}n, Ra{\'u}l and Cerf, Nicolas J. and Ralph, Timothy C. and Shapiro, Jeffrey H. and Lloyd, Seth},
  journal = {Rev. Mod. Phys.},
  volume = {84},
  issue = {2},
  pages = {621},
  numpages = {0},
  year = {2012},
  publisher = {American Physical Society},
  doi = {10.1103/RevModPhys.84.621},
  url = {https://link.aps.org/doi/10.1103/RevModPhys.84.621}
}

@article{Kim_2013,
   title={Ballistic Spreading of Entanglement in a Diffusive Nonintegrable System},
   volume={111},
   ISSN={1079-7114},
   url={http://dx.doi.org/10.1103/PhysRevLett.111.127205},
   DOI={10.1103/physrevlett.111.127205},
   number={12},
   journal={Phys. Rev. Lett.},
   publisher={American Physical Society (APS)},
   author={Kim, Hyungwon and Huse, David A.},
   year={2013},
   pages={127205}}

@article{Piroli_2020,
  title = {Exact dynamics in dual-unitary quantum circuits},
  author = {Piroli, Lorenzo and Bertini, Bruno and Cirac, J. Ignacio and Prosen, Toma{\ifmmode \check{z}\else \v{z}\fi{}}},
  journal = {Phys. Rev. B},
  volume = {101},
  issue = {9},
  pages = {094304},
  numpages = {16},
  year = {2020},
  publisher = {American Physical Society},
  doi = {10.1103/PhysRevB.101.094304},
  url = {https://link.aps.org/doi/10.1103/PhysRevB.101.094304}
}

@article{Plenio_2004,
   title={Dynamics and manipulation of entanglement in coupled harmonic systems with many degrees of freedom},
   volume={6},
   ISSN={1367-2630},
   url={http://dx.doi.org/10.1088/1367-2630/6/1/036},
   DOI={10.1088/1367-2630/6/1/036},
   journal={New J. Phys.},
   publisher={IOP Publishing},
   author={Plenio, M B and Hartley, J and Eisert, J},
   year={2004},
   pages={36} }

@article{peschel2003calculation,
doi = {10.1088/0305-4470/36/14/101},
url = {https://doi.org/10.1088/0305-4470/36/14/101},
year = {2003},
publisher = {},
volume = {36},
number = {14},
pages = {L205},
author = {Ingo Peschel},
title = {Calculation of reduced density matrices from correlation functions},
journal = {J. Phys. A}
}

@article{fagotti2008evolution,
  title = {{Evolution of entanglement entropy following a quantum quench: Analytic results for the {XY} chain in a transverse magnetic field}},
  author = {Fagotti, Maurizio and Calabrese, Pasquale},
  journal = {Phys. Rev. A},
  volume = {78},
  issue = {1},
  pages = {010306},
  numpages = {4},
  year = {2008},
  publisher = {American Physical Society},
  doi = {10.1103/PhysRevA.78.010306},
  url = {https://link.aps.org/doi/10.1103/PhysRevA.78.010306}
}

@article{bucciantini2014quantum,
doi = {10.1088/1751-8113/47/17/175002},
url = {https://dx.doi.org/10.1088/1751-8113/47/17/175002},
year = {2014},
publisher = {IOP Publishing},
volume = {47},
number = {17},
pages = {175002},
author = {Leda Bucciantini and Márton Kormos and Pasquale Calabrese},
title = {Quantum quenches from excited states in the {I}sing chain},
journal = {J. Phys. A}
}

@article{kormos2014stationary,
doi = {10.1209/0295-5075/107/40002},
url = {https://dx.doi.org/10.1209/0295-5075/107/40002},
year = {2014},
publisher = {EDP Sciences, IOP Publishing and Società Italiana di Fisica},
volume = {107},
number = {4},
pages = {40002},
author = {Márton Kormos and Leda Bucciantini and Pasquale Calabrese},
title = {{Stationary entropies after a quench from excited states in the {I}sing chain}},
journal = {EPL}
}

@Article{alba2018entanglement,
	title={{Entanglement dynamics after quantum quenches in generic integrable systems}},
	author={Vincenzo Alba and Pasquale Calabrese},
	journal={SciPost Phys.},
	volume={4},
	pages={017},
	year={2018},
	publisher={SciPost},
	doi={10.21468/SciPostPhys.4.3.017},
	url={https://scipost.org/10.21468/SciPostPhys.4.3.017},
}

@Article{calabrese2020entanglement,
	title={{Entanglement spreading in non-equilibrium integrable systems}},
	author={Pasquale Calabrese},
	journal={SciPost Phys. Lect. Notes},
	pages={20},
	year={2020},
	publisher={SciPost},
	doi={10.21468/SciPostPhysLectNotes.20},
	url={https://scipost.org/10.21468/SciPostPhysLectNotes.20},
}

@article{santalla2023entanglement,
  title = {Entanglement links and the quasiparticle picture},
  author = {Santalla, Silvia N. and Ram\'{\i}rez, Giovanni and Roy, Sudipto Singha and Sierra, Germ\'an and Rodr\'{\i}guez-Laguna, Javier},
  journal = {Phys. Rev. B},
  volume = {107},
  issue = {12},
  pages = {L121114},
  numpages = {6},
  year = {2023},
  publisher = {American Physical Society},
  doi = {10.1103/PhysRevB.107.L121114},
  url = {https://link.aps.org/doi/10.1103/PhysRevB.107.L121114}
}

@article{gombor2022integrable1,
    author = "Gombor, Tamas",
    title = "{Integrable crosscap states in $ \mathfrak{gl} $(N) spin chains}",
    doi = "10.1007/JHEP10(2022)096",
    journal = "JHEP",
    volume = "10",
    pages = "096",
    year = "2022"
}

@article{ekman2022crosscap,
    author = "Ekman, Christopher",
    title = "{Crosscap states in the {XXX} spin-1/2 spin chain}",
    eprint = "2207.12354",
    archivePrefix = "arXiv",
    year = "2022"
}

@article{tang2018klein,
    author = "Tang, Wei and Xie, X. C. and Wang, Lei and Tu, Hong-Hao",
    title = "{Klein bottle entropy of compactified boson conformal field theory}",
    doi = "10.1103/PhysRevB.99.115105",
    journal = "Phys. Rev. B",
    volume = "99",
    number = "11",
    pages = "115105",
    year = "2019"
}

@article{tang2017universal,
    author = "Tang, Wei and Chen, Lei and Li, Wei and Xie, X. C. and Tu, Hong-Hao and Wang, Lei",
    title = {Universal Boundary Entropies in Conformal Field Theory: A Quantum {M}onte {C}arlo Study},
    doi = "10.1103/PhysRevB.96.115136",
    journal = "Phys. Rev. B",
    volume = "96",
    pages = "115136",
    year = "2017"
}

@article{fioravanti199sewing,
    author = "Fioravanti, D. and Pradisi, G. and Sagnotti, A.",
    title = "{Sewing constraints and nonorientable open strings}",
    doi = "10.1016/0370-2693(94)90255-0",
    journal = "Phys. Lett. B",
    volume = "321",
    pages = "349",
    year = "1994"
}

@article{gombor2021exact,
    author = "Gombor, Tam\'as",
    title = "{On exact overlaps for gl(N) symmetric spin chains}",
    doi = "10.1016/j.nuclphysb.2022.115909",
    journal = "Nucl. Phys. B",
    volume = "983",
    pages = "115909",
    year = "2022"
}

@article{zhang2022universal,
    author = "Zhang, Yueshui and Hulsch, Anton and Zhang, Hua-Chen and Tang, Wei and Wang, Lei and Tu, Hong-Hao",
    title = {Universal Scaling of {Klein} Bottle Entropy near Conformal Critical Points},
    doi = "10.1103/PhysRevLett.130.151602",
    journal = "Phys. Rev. Lett.",
    volume = "130",
    number = "15",
    pages = "151602",
    year = "2023"
}

@article{kaufman_therm_2016,
   title={Quantum thermalization through entanglement in an isolated many-body system},
   volume={353},
   ISSN={1095-9203},
   url={http://dx.doi.org/10.1126/science.aaf6725},
   DOI={10.1126/science.aaf6725},
   number={6301},
   journal={Science},
   publisher={American Association for the Advancement of Science (AAAS)},
   author={Kaufman, Adam M. and Tai, M. Eric and Lukin, Alexander and Rispoli, Matthew and Schittko, Robert and Preiss, Philipp M. and Greiner, Markus},
   year={2016},
   pages={794} 
}

@article{mougdalya_volume_law_2025,
 title = {Exact Volume-Law Entangled Zero-Energy Eigenstates in a Large Class of Spin Models},
  author = {Mohapatra, Sashikanta and Moudgalya, Sanjay and Balram, Ajit C.},
  journal = {Phys. Rev. Lett.},
  volume = {134},
  issue = {21},
  pages = {210403},
  numpages = {7},
  year = {2025},
  publisher = {American Physical Society},
  doi = {10.1103/PhysRevLett.134.210403},
  url = {https://link.aps.org/doi/10.1103/PhysRevLett.134.210403}}

@article{Caux_quench_action_2016,
   title={The {Q}uench {A}ction},
   year={2016},
   ISSN={1742-5468},
   url={http://dx.doi.org/10.1088/1742-5468/2016/06/064006},
   DOI={10.1088/1742-5468/2016/06/064006},
   number={6},
   journal={J. Stat. Mech.},
   publisher={IOP Publishing},
   author={Caux, Jean-Sébastien},
   pages={064006} }

@article{chalas2025entanglementevolutionentangledmultipodal,
      title={Entanglement evolution from entangled multipodal states}, 
      author={Konstantinos Chalas and Pasquale Calabrese and Colin Rylands},
      year={2025},
      eprint={2512.03032},
      archivePrefix={arXiv}, 
}

@article{neg_harm_chain_eisert_2002,
  title = {Entanglement properties of the harmonic chain},
  author = {Audenaert, K. and Eisert, J. and Plenio, M. B. and Werner, R. F.},
  journal = {Phys. Rev. A},
  volume = {66},
  issue = {4},
  pages = {042327},
  numpages = {14},
  year = {2002},
  publisher = {American Physical Society},
  doi = {10.1103/PhysRevA.66.042327},
  url = {https://link.aps.org/doi/10.1103/PhysRevA.66.042327}
}

@article{neg_harm_ch_eisert_cramer_plenio_2006,
  title = {Entanglement-area law for general bosonic harmonic lattice systems},
  author = {Cramer, M. and Eisert, J. and Plenio, M. B. and Drei\ss{}ig, J.},
  journal = {Phys. Rev. A},
  volume = {73},
  issue = {1},
  pages = {012309},
  numpages = {14},
  year = {2006},
  publisher = {American Physical Society},
  doi = {10.1103/PhysRevA.73.012309},
  url = {https://link.aps.org/doi/10.1103/PhysRevA.73.012309}
}

@article{neg_harm_ch_eisler_zimboras_2014,
   title={Entanglement negativity in the harmonic chain out of equilibrium},
   volume={16},
   ISSN={1367-2630},
   url={http://dx.doi.org/10.1088/1367-2630/16/12/123020},
   DOI={10.1088/1367-2630/16/12/123020},
   number={12},
   journal={New J. Phys.},
   publisher={IOP Publishing},
   author={Eisler, Viktor and Zimborás, Zoltán},
   year={2014},
    pages={123020} }

@article{neg_ft_ryu_2015,
  title = {Entanglement negativity after a local quantum quench in conformal field theories},
  author = {Wen, Xueda and Chang, Po-Yao and Ryu, Shinsei},
  journal = {Phys. Rev. B},
  volume = {92},
  issue = {7},
  pages = {075109},
  numpages = {16},
  year = {2015},
  publisher = {American Physical Society},
  doi = {10.1103/PhysRevB.92.075109},
  url = {https://link.aps.org/doi/10.1103/PhysRevB.92.075109}
}

@article{neg_ff_eisler_2023,
  title = {Entanglement negativity in a nonequilibrium steady state},
  author = {Eisler, Viktor},
  journal = {Phys. Rev. B},
  volume = {107},
  issue = {7},
  pages = {075157},
  numpages = {15},
  year = {2023},
  publisher = {American Physical Society},
  doi = {10.1103/PhysRevB.107.075157},
  url = {https://link.aps.org/doi/10.1103/PhysRevB.107.075157}
}

@incollection{neg_qpp_murciano_2022,
  title     = {Quench Dynamics of {R}{\'e}nyi Negativities and the Quasiparticle Picture},
  author    = {Murciano, Sara and Alba, Vincenzo and Calabrese, Pasquale},
  booktitle = {\href{https://doi.org/10.1007/978-3-031-03998-0_14}{Entanglement in Spin Chains}},
  publisher = {Springer International Publishing},
  year      = {2022},
  pages     = {397--424},
  isbn      = {9783031039980}
}

@article{neg_hamilt_travaglino_2025,
   title={Quench dynamics of negativity {H}amiltonians},
   year={2025},
   ISSN={1742-5468},
   url={http://dx.doi.org/10.1088/1742-5468/adfe58},
   DOI={10.1088/1742-5468/adfe58},
   number={9},
   journal={J. Stat. Mech.},
   publisher={IOP Publishing},
   author={Travaglino, Riccardo and Rylands, Colin and Calabrese, Pasquale},

    pages={093103} }

@article{neg_chains_ruggiero_2022,
  title = {Quantum information spreading in random spin chains},
  author = {Ruggiero, Paola and Turkeshi, Xhek},
  journal = {Phys. Rev. B},
  volume = {106},
  issue = {13},
  pages = {134205},
  numpages = {14},
  year = {2022},
  publisher = {American Physical Society},
  doi = {10.1103/PhysRevB.106.134205},
  url = {https://link.aps.org/doi/10.1103/PhysRevB.106.134205}
}

@article{neg_ft_cotler_2016,
   title={Entanglement growth after a global quench in free scalar field theory},

   ISSN={1029-8479},
   url={http://dx.doi.org/10.1007/JHEP11(2016)166},
   DOI={10.1007/jhep11(2016)166},
   volume={11},
   journal={JHEP},
   publisher={Springer Science and Business Media LLC},
   author={Cotler, Jordan S. and Hertzberg, Mark P. and Mezei, Márk and Mueller, Mark T.},
   year={2016},
   pages={166}}

@article{neg_ft_caputa_2017,
   title={Quantum quench and scaling of entanglement entropy},
   volume={772},
   ISSN={0370-2693},
   url={http://dx.doi.org/10.1016/j.physletb.2017.06.017},
   DOI={10.1016/j.physletb.2017.06.017},
   journal={Phys. Lett. B},
   publisher={Elsevier BV},
   author={Caputa, Paweł and Das, Sumit R. and Nozaki, Masahiro and Tomiya, Akio},
   year={2017},
    pages={53} }

@incollection{blumenhagen2012introduction,
  title     = {Introduction to conformal field theory},
  author    = {Blumenhagen, Ralph and L{\"u}st, Dieter and Theisen, Stefan},
  booktitle = {Basic Concepts of String Theory},
  pages     = {63},
  year      = {2012},
  publisher = {Springer},
  doi       = {10.1007/978-3-642-29497-6_4}
}

@article{Yamashika_2025,
   title={Quenching from superfluid to free bosons in two dimensions: Entanglement, symmetries, and the quantum {M}pemba effect},
   volume={111},
   ISSN={2469-9934},
   url={http://dx.doi.org/10.1103/PhysRevA.111.043304},
   DOI={10.1103/physreva.111.043304},
   number={4},
   journal={Phys. Rev. A},
   publisher={American Physical Society (APS)},
   author={Yamashika, Shion and Calabrese, Pasquale and Ares, Filiberto},
   pages={043304},
   year={2025}}

@article{calabrese_2018_physica_A,
  author  = {Calabrese, Pasquale},
  title   = {Entanglement and Thermodynamics in Non-Equilibrium Isolated Quantum Systems},
  journal = {Physica A},
  volume  = {504},
  pages   = {31},
  year    = {2018},
  doi     = {10.1016/j.physa.2017.10.011},
  url     = {https://doi.org/10.1016/j.physa.2017.10.011}
}

@article{bombelli_86,
  title = {Quantum source of entropy for black holes},
  author = {Bombelli, Luca and Koul, Rabinder K. and Lee, Joohan and Sorkin, Rafael D.},
  journal = {Phys. Rev. D},
  volume = {34},
  issue = {2},
  pages = {373},
  numpages = {0},
  year = {1986},
  publisher = {American Physical Society},
  doi = {10.1103/PhysRevD.34.373},
  url = {https://link.aps.org/doi/10.1103/PhysRevD.34.373}
}

@article{Calabrese_2009_1,
  author  = {Calabrese, Pasquale and Cardy, John and Doyon, Benjamin},
  title   = {Entanglement entropy in extended quantum systems},
  journal = {J. Phys. A},
  volume  = {42},
  number  = {50},
  pages   = {500301},
  year    = {2009},
  doi     = {10.1088/1751-8121/42/50/500301},
  url     = {https://doi.org/10.1088/1751-8121/42/50/500301}
}

@article{Chapman_2019,
   title={Complexity and entanglement for thermofield double states},
   volume={6},
   ISSN={2542-4653},
   url={http://dx.doi.org/10.21468/SciPostPhys.6.3.034},
   DOI={10.21468/scipostphys.6.3.034},
   number={3},
   journal={SciPost Phys.},
   publisher={Stichting SciPost},
   author={Chapman, Shira and Eisert, Jens and Hackl, Lucas and Heller, Michal P. and Jefferson, Ro and Marrochio, Hugo and Myers, Robert},
   year={2019},
   pages={034}}

@article{Joshi2026,
  author        = {Yang, Jia-Nan and Joshi, Lata Kh and Ares, Filiberto and Han, Yihang and Zhang, Pengfei and Calabrese, Pasquale},
  title         = {Probing Entanglement and Symmetries in Random States Using a Superconducting Quantum Processor},
  year          = {2026},
  eprint        = {2601.22224},
  archivePrefix = {arXiv}
}

@article{Laflorencie_2016,
  author  = {Laflorencie, Nicolas},
  title   = {Quantum entanglement in condensed matter systems},
  journal = {Phys. Rep.},
  volume  = {646},
  pages   = {1},
  year    = {2016},
  doi     = {10.1016/j.physrep.2016.06.008},
  url     = {https://doi.org/10.1016/j.physrep.2016.06.008}
}

@article{arealaws,
  author    = {Eisert, Jens and Cramer, Marcus and Plenio, Martin B.},
  title     = {Colloquium: Area laws for the entanglement entropy},
  journal   = {Rev. Mod. Phys.},
  volume    = {82},
  number    = {1},
  pages     = {277},
  year      = {2010},
  publisher = {American Physical Society},
  doi       = {10.1103/RevModPhys.82.277},
  url       = {https://doi.org/10.1103/RevModPhys.82.277}
}

@article{LiebLiniger1963_Part1,
  title = {Exact Analysis of an Interacting {Bose} Gas. {I}. {The} General Method and the Ground State},
  author = {Lieb, Elliott H. and Liniger, Werner},
  journal = {Phys. Rev.},
  volume = {130},
  issue = {4},
  pages = {1605},
  numpages = {0},
  year = {1963},
  publisher = {American Physical Society},
  doi = {10.1103/PhysRev.130.1605},
  url = {https://aps.org}
}

@article{Brydges_renyi_entropy_randomized_meas_science_2019,
   title={Probing {R{\'e}nyi} entanglement entropy via randomized measurements},
   volume={364},
   ISSN={1095-9203},
   url={http://dx.doi.org/10.1126/science.aau4963},
   DOI={10.1126/science.aau4963},
   number={6437},
   journal={Science},
   publisher={American Association for the Advancement of Science (AAAS)},
   author={Brydges, Tiff and Elben, Andreas and Jurcevic, Petar and Vermersch, Benoît and Maier, Christine and Lanyon, Ben P. and Zoller, Peter and Blatt, Rainer and Roos, Christian F.},
   year={2019},
   pages={260} }

@article{aimet2026,
      title={How compactness curbs entanglement growth in bosonic systems}, 
      author={Stefan Aimet and Philipp Schmoll and Jens Eisert and Jörg Schmiedmayer and Spyros Sotiriadis},
      year={2026},
      eprint={2603.16775},
      archivePrefix={arXiv}
}

@article{bastianello_bertini_doyon_vasseur_2022,
doi = {10.1088/1742-5468/ac3e6a},
url = {https://doi.org/10.1088/1742-5468/ac3e6a},
year = {2022},
publisher = {IOP Publishing and SISSA},
number = {1},
pages = {014001},
author = {Bastianello, Alvise and Bertini, Bruno and Doyon, Benjamin and Vasseur, Romain},
title = {Introduction to the Special Issue on Emergent Hydrodynamics in Integrable Many-Body Systems},
journal = {J. Stat. Mech.}}

@article{Caceffo_2026,
   title={Fate of entanglement in quadratic Markovian dissipative systems},
   volume={113},
   ISSN={2469-9934},
   url={http://dx.doi.org/10.1103/f6q2-vkyv},
   DOI={10.1103/f6q2-vkyv},
   number={4},
   journal={Phys. Rev. A},
   author={Caceffo, Fabio and Alba, Vincenzo},
   year={2026},
   pages={042436}}

@article{Murciano_2023,
   title={Symmetry-resolved entanglement in fermionic systems with dissipation},
   ISSN={1742-5468},
   url={http://dx.doi.org/10.1088/1742-5468/ad0224},
   DOI={10.1088/1742-5468/ad0224},
   number={11},
   journal={J. Stat. Mech.},
   author={Murciano, Sara and Calabrese, Pasquale and Alba, Vincenzo},
   year={2023},
  pages={113102} }

@article{sabadini2026,
      title={Going beyond the standard quasiparticle picture: Entanglement spreading after quenching from highly entangled states}, 
      author={Elisa Sabadini and Vincenzo Alba},
      year={2026},
      eprint={2611.15409},
      archivePrefix={arXiv},
      primaryClass={cond-mat.stat-mech},
}

@article{Bertini_2022,
   title={Entanglement Negativity and Mutual Information after a Quantum Quench: Exact Link from Space-Time Duality},
   volume={129},
   ISSN={1079-7114},
   url={http://dx.doi.org/10.1103/PhysRevLett.129.140503},
   DOI={10.1103/physrevlett.129.140503},
   number={14},
   journal={Phys. Rev. Lett.},
   publisher={American Physical Society (APS)},
   author={Bertini, Bruno and Klobas, Katja and Lu, Tsung-Cheng},
   year={2022},
   pages={140503}}

@article{Parez_2022,
doi = {10.1088/1742-5468/ac666c},
url = {https://doi.org/10.1088/1742-5468/ac666c},
year = {2022},
pages = {053103},
author = {Parez, Gilles and Bonsignori, Riccarda and Calabrese, Pasquale},
title = {Dynamics of charge-imbalance-resolved entanglement negativity after a quench in a free-fermion model},
journal = {J. Stat. Mech.}
}

@article{HOOGEVEEN201578,
title = {Entanglement negativity and entropy in non-equilibrium conformal field theory},
journal = {Nucl. Phys. B},
volume = {898},
pages = {78},
year = {2015},
issn = {0550-3213},
doi = {https://doi.org/10.1016/j.nuclphysb.2015.06.021},
url = {https://www.sciencedirect.com/science/article/pii/S0550321315002242},
author = {Marianne Hoogeveen and Benjamin Doyon}
}

@article{Alba_2023,
   title={Logarithmic negativity in out-of-equilibrium open free-fermion chains: An exactly solvable case},
   volume={15},
   ISSN={2542-4653},
   url={http://dx.doi.org/10.21468/SciPostPhys.15.3.124},
   DOI={10.21468/scipostphys.15.3.124},
   number={3},
   journal={SciPost Phys.},
   author={Alba, Vincenzo and Carollo, Federico},
   year={2023},
   pages={124}}

@article{chalas2026nonlocalcorrelationslocalsymmetry,
      title={From nonlocal correlations to local symmetry breaking: Asymmetry dynamics of crosscap states}, 
      author={Konstantinos Chalas and Pasquale Calabrese and Colin Rylands},
      year={2026},
      eprint={2611.23224},
      archivePrefix={arXiv},
}

@article{zhou_2020,
  title = {Entanglement Membrane in Chaotic Many-Body Systems},
  author = {Zhou, Tianci and Nahum, Adam},
  journal = {Phys. Rev. X},
  volume = {10},
  issue = {3},
  pages = {031066},
  numpages = {37},
  year = {2020},
  doi = {10.1103/PhysRevX.10.031066},
  url = {https://link.aps.org/doi/10.1103/PhysRevX.10.031066}
}

@article{nahum_2017,
  title = {Quantum Entanglement Growth under Random Unitary Dynamics},
  author = {Nahum, Adam and Ruhman, Jonathan and Vijay, Sagar and Haah, Jeongwan},
  journal = {Phys. Rev. X},
  volume = {7},
  issue = {3},
  pages = {031016},
  numpages = {30},
  year = {2017},
  publisher = {American Physical Society},
  doi = {10.1103/PhysRevX.7.031016},
  url = {https://link.aps.org/doi/10.1103/PhysRevX.7.031016}
}

@article{Mezei_2017,
   title={On entanglement spreading in chaotic systems},
   volume={05},
   ISSN={1029-8479},
   url={http://dx.doi.org/10.1007/JHEP05(2017)065},
   DOI={10.1007/jhep05(2017)065},
   number={5},
   journal={JHEP},
   author={Mezei, Márk and Stanford, Douglas},
   year={2017},
   pages={065}}

@article{senese2026,
      title={Dynamics of {R\'enyi} entanglement entropies and Eigenstate Thermalization}, 
      author={Riccardo Senese and Pasquale Calabrese},
      year={2026},
      eprint={2611.13141},
      archivePrefix={arXiv},
}

@article{hokkyo2026exactthermalstabilizereigenstates,
      title={Exact Thermal Stabilizer Eigenstates at Infinite Temperature}, 
      author={Akihiro Hokkyo},
      year={2026},
      eprint={2601.16177},
      archivePrefix={arXiv},
      primaryClass={quant-ph}
}

\end{document}